\documentclass[11pt]{article}

\usepackage[a4paper,margin=0.8in]{geometry}
\usepackage{setspace}
\usepackage[T1]{fontenc}
\usepackage{lmodern}
\usepackage{amsmath,amssymb,amsfonts,amsthm}
\usepackage{mathtools}
\usepackage{mathrsfs}
\usepackage{bm}

\usepackage{graphicx}
\usepackage{float}
\usepackage{subcaption}
\usepackage{booktabs}
\usepackage{array}
\usepackage{enumitem}
\usepackage{xcolor}
\usepackage{cite}

\numberwithin{equation}{section}

\theoremstyle{plain}
\newtheorem{thmL}{Theorem}

\newtheorem{lemma}{Lemma}[section]
\newtheorem{proposition}[lemma]{Proposition}
\newtheorem{corollary}[lemma]{Corollary}

\theoremstyle{definition}
\newtheorem{defn}[lemma]{Definition}
\newtheorem{Assumption}[lemma]{Assumption}
\newtheorem{Example}[lemma]{Example}

\theoremstyle{remark}
\newtheorem{rem}[lemma]{Remark}

\newcommand{\R}{\mathbb{R}}
\newcommand{\N}{\mathbb{N}}

\newcommand{\E}{\mathbb{E}}
\newcommand{\Prob}{\mathbb{P}}
\newcommand{\F}{\mathcal{F}}
\newcommand{\Filt}{\mathbb{F}}
\newcommand{\Var}{\operatorname{Var}}
\newcommand{\Cov}{\operatorname{Cov}}
\newcommand{\Wh}{\widehat{W}}
\DeclareMathOperator{\sgn}{sign}

\newcommand{\one}{\mathbf{1}}
\newcommand{\bmm}{\bm{m}}
\newcommand{\bmx}{\bm{x}}
\newcommand{\bmX}{\bm{X}}
\newcommand{\bmpi}{\bm{\pi}}
\newcommand{\bmd}{\bm{d}}
\newcommand{\bmDel}{\bm{\Delta}}

\newcommand{\lamM}{\lambda^{M}}
\newcommand{\lamV}{\lambda^{V}}
\newcommand{\barlamM}{\bar{\lambda}^{M}}
\newcommand{\barlamV}{\bar{\lambda}^{V}}

\newcommand{\Wel}{\mathcal{W}}
\newcommand{\Aop}{\mathcal{A}}

\usepackage[linkcolor=blue, urlcolor=blue, citecolor=blue,
 colorlinks, bookmarks]{hyperref}
\begin{document}

\title{Inefficiency and Redistribution in a Partial-Information\\
Relative-Performance Portfolio Game}

\author{Aditya Chouhan\thanks{Department of Economic Sciences, Indian Institute of Technology Kanpur. Email: \texttt{adiityaa1106@gmail.com}}
\and Thirumulanathan D.\thanks{Department of Economic Sciences, Indian Institute of Technology Kanpur. Email: \texttt{nathan@iitk.ac.in}}}
\date{}
\maketitle

\begin{abstract}
This paper considers a fund of funds that delegates its capital to finitely
many managers.  As in Huang and Sun (2026), the managers perform
mean--variance portfolio selection under relative performance criteria, and
they learn the unobserved expected return of the stock from prices.  We first
show that their equilibrium is inefficient: when a manager weighs the peer
average differently in the mean and in the variance of her criterion, her
trading affects the other managers' criteria, an effect she ignores.  The
fund of funds cannot trade for the managers, but it can share their terminal
wealth through budget-balanced linear contracts. Equilibrium induced by any such contract keeps the Huang--Sun form and is unique in a class; a contract only acts through the share of manager's own wealth which she keeps, and the best contract has a closed form. Learning enters only through
one number $s$, which is the ratio of the mean and the variance of the gain from the
equilibrium trading, and it multiplies the target of the contract.  We show
that $s\le1$ by proving a general fact about Gaussian channels, that is, when the
signal is bounded and independent of the noise, the relative entropy of the
noise with respect to the output is at most the reverse one.  By lowering the
target, learning can reverse how the contract treats a manager, and the
contract that would be best with nothing to learn can then be worse than no
contract.  Because $s$ changes as the managers learn, the best contract is also a
commitment.  Both the effects appear in a calibrated market.

\end{abstract}

\section{Introduction}

A fund manager's performance is judged in comparison to her peers. Her pay, the new investment she
attracts and how her risk-taking is assessed often depend on how her fund
does relative to a peer group. A large literature studies how managers who care about their relative performance choose their portfolios
\cite{EspinosaTouzi2015,LackerZariphopoulou2019}. Managers also do not know
the expected return in the market or the underlying regime (for example, bearish or bullish), so they observe prices and learn from them. Huang and Sun~\cite{HuangSun2026} (HS hereafter) study managers who do both and construct an equilibrium in which they trade.

Usually, these fund managers report to a sponsor, a fund family or a fund of funds, who delegates their capital to them~\cite{Sharpe1981,vanBinsbergenBrandtKoijen2008}. This party rarely tells
its managers how to conduct their trades.  What it does control is how rewards are shared. It moves capital, bonuses and fees between the managers according to their
results, within a fixed budget. Our paper asks three questions: Does such a party have a reason to intervene?  What can it achieve
by redistribution alone?  And how do the answers change when the managers
must learn about the underlying regime?

\paragraph{The setting.}  We work in the partial-information game of HS.  A
single stock has an expected return, the \emph{regime}. The regime is either fixed or switches as a Markov chain, and it takes one of two values. The
managers do not observe it and thus have to infer it from prices.  Each of $N$ managers
maximises a mean--variance criterion of her terminal wealth, in which the peer average enters the mean with weight $\lamM_i$ and the
variance with weight $\lamV_i$. This criterion is time-inconsistent, so each manager plays an equilibrium with her own future selves and with the other
managers simultaneously~\cite{BasakChabakauri2010,BjorkKhapkoMurgoci2017}. HS construct such
an equilibrium, explicitly under full information and semi-explicitly under
partial information, through the solution of a degenerate Cauchy problem.  We
take their equilibrium as given.

We place an \emph{allocator} to whom the managers report to.  She cannot trade for the
managers, but she can redistribute their terminal wealth through budget-balanced \emph{sharing contracts}, in which each manager receives a fixed
fraction from every manager's terminal wealth, plus a fixed payment on the side, which sum to zero.  The managers anticipate the transfer, so a payment at
$T$ changes how they trade at every period before that.  The allocator judges an
outcome by the sum of the managers' criteria.  This is the natural yardstick
for a party that pays from a fixed pool, since a gain in the sum can be shared so
that every manager is better off, and without such a gain no budget-balanced
payment can achieve this (Section~\ref{sec:ineff}).

\paragraph{Main results.}  First, the HS equilibrium is inefficient, for two
reasons (Theorem~\ref{thm:ineff}).  The first concerns the interaction between
the managers.  Write $\Delta_i:=\lamV_i-\lamM_i$ for how much more manager $i$
weighs the peer average in the variance than in the mean.  We show that if $\Delta_i\neq0$ for some $i$, the managers'
total criterion can be raised by coordinated change of holdings for a short amount of time. The gain entirely comes from an externality, which is effect of each manager's
trading on the other managers' criteria, which no manager has a reason to take into account.
Moreover, the gain has a rate which is an explicit concave quadratic function
of the change of holdings (Lemma~\ref{lem:ell}). If every $\Delta_i=0$, this effect
vanishes, and no short coordinated change helps.  The second reason has nothing to do with interaction; even if every $\Delta_i=0$, the equilibrium loses the value
of commitment (Theorem~\ref{thm:ineff}(ii)(b) and Proposition~\ref{prop:full-ineff}).

Second, equilibrium induced by any contract keeps the HS form, where each manager's relative exposure is a multiple $\kappa_i^M$  of one common trading strategy $\phi$. We find that this induced equilibria is unique among those whose holdings are bounded and are locally  H\"older continuous functions of time and the belief (Proposition~\ref{prop:eq-sharing}). The proof rests on a bound on the value
of a bounded flow, which holds uniformly up to the boundary of the belief space
(Lemma~\ref{lem:flow}). Moreover, if $\Delta_i\neq0$, a contract acts through rescaling each manager's trading, as it changes $\kappa_i^M$ only
through the share of manager $i$'s own wealth which she keeps (Proposition~\ref{prop:lever}), thus sharing contract only acts through one number per manager.  
The contract's overall value is the summation of several individual manager-level quadratic terms, all of which aim at the common target $\hat\rho$ (Theorem~\ref{thm:sharing}). Thus, when one manager with $\Delta_i\neq0$ is away from the target, it gives The allocator a reason to intervene. The best contract has a simple closed-form representation (bonus-and-levy contract, Theorem~\ref{thm:best-sharing}) and the gain can be distributed such that it is preferred by every manager (Corollary~\ref{cor:pareto}).

Third, learning enters only through one number, and this number is at most
one.  Let $s$ be the ratio of the mean to the variance of the gain from the
common trading strategy $\phi$.  Learning affects the choice of contract only
through $s$, which multiplies the target: $\hat\rho=s\bar\rho$, where $\bar\rho$
is the target under full information.  We show that $s$ is the ratio of two
relative entropies between the risk-neutral and the true law of the price
path (Proposition~\ref{prop:s}), and we prove that $s\le1$ for all parameters,
in both regimes and from every state (Corollary~\ref{cor:s-le-1}).  The
inequality is strict in the fixed regime and, in the switching regime,
whenever $\max_j(\mu_j-r)^2(T-t)<\sigma^2$.  So, judged at time $0$, a
time-consistent mean--variance investor who learns trades too much: among
rescalings of her trading, her time-$0$ self would scale it down by the factor
$s$.  The proof rests on a result about Gaussian channels that does not
involve the game (Theorem~\ref{thm:KL}).  Let a bounded signal, independent of
the noise, be observed in Brownian noise, and let $\mathsf W$ and $\mathsf P$ be
the laws of the noise and of the observation.  Then $\mathrm{KL}(\mathsf W\|\mathsf P)\le\mathrm{KL}(\mathsf P\|\mathsf W)$. We prove it with the extension of Caffarelli's
contraction theorem to sources that need not be log-concave \cite{Valdimarsson2007,ChewiPooladian2023}. To the best of our knowledge, we have not found this result in the literature on Gaussian channels or on optimal transport.

Fourth, learning changes the contract and makes it a commitment.  We compare
the allocator's contract with the \emph{full-information contract}, the one
she would choose for the same managers if there were nothing to learn.  The
distance between a manager and the target has two parts, one from her peer
weights and one, $(1-s)\bar\rho$, from learning
(Proposition~\ref{prop:wedges}).  The second part can change how the allocator treats a manager. Consider a manager with $\Delta_i>0$.  Letting her keep less of her own wealth makes her take more risk and vice-versa.  With nothing to learn, the allocator may want more risk from such a manager and let her keep
less of her own wealth; with learning the target is lower, so the allocator
may instead want less risk from her and give her a bonus (Proposition~\ref{prop:wedges}(ii) gives the exact condition).  For a manager
with $\Delta_i<0$ the reverse can happen.  An allocator who ignored learning
would then push such a manager the wrong way, and if this happens to every
manager with $\Delta_i\neq0$, she would do worse than with no contract at all.  Moreover, $s$ changes as the managers learn, so the allocator would later
want to revise her contract (Remark~\ref{rem:time-consistency}): under
learning, the best contract is a commitment.

Finally, we illustrate the results in two calibrated markets, one with
business-cycle regimes and one with a fixed regime
(Section~\ref{sec:quant}).  There $s$ is $0.92$ and $0.87$ at time $0$, and it
is below one at every state we compute and in a sweep that covers all
markets.  In the fixed regime learning reverses the treatment of one manager:
the best contract gives her a bonus where the full-information contract pools
her, and the full-information contract, used under learning, is worth less
than no contract.  Keeping the time-$0$ contract gives up at most $13\%$ of the
gain still available at later states in the business cycle, and up to $89\%$
in the fixed regime.

\paragraph{Related literature.}
\emph{Relative performance.}  Portfolio games with relative performance
criteria, with $N$ players or in the mean-field limit, are studied by
Espinosa and Touzi~\cite{EspinosaTouzi2015} and Lacker and
Zariphopoulou~\cite{LackerZariphopoulou2019}; Deng, Su and
Zhou~\cite{DengSuZhou2024} and HS~\cite{HuangSun2026} add partial
information.  The filtering theory is classical \cite{LiptserShiryaev2013},
as is portfolio choice with an unobserved or switching drift
\cite{Honda2003,SassHaussmann2004,BjorkDavisLanden2010}.  Anthropelos, Geng
and Zariphopoulou~\cite{AnthropelosGengZariphopoulou2022} study competition
in fund management with forward relative performance criteria.  These papers
study the managers.  We study a party above them, who redistributes their
wealth and judges the outcome.

\emph{Time-inconsistent mean--variance problems.}  The equilibrium notion
goes back to Basak and Chabakauri~\cite{BasakChabakauri2010} and Bj\"ork,
Murgoci and Zhou~\cite{BjorkMurgociZhou2014}, with the extended HJB system
of Bj\"ork, Khapko and Murgoci~\cite{BjorkKhapkoMurgoci2017}.  Hu, Jin and
Zhou~\cite{HuJinZhou2017} and He and Jiang~\cite{HeJiang2021} study the
definition and uniqueness of equilibria for a single agent, and Possama\"i
and Rossato~\cite{PossamaiRossato2025} study games with many players.  Under
partial information, equilibrium strategies are derived by Li, Qiao, Wang and
Zhang~\cite{LiQiaoWangZhang2015} for an unobservable drift and by Liang and
Song~\cite{LiangSong2015} for an insurer facing an unobservable
regime-switching drift. We ask instead what learning does to the time-$0$
value of the equilibrium trading.  The precommitment solution is that of Zhou
and Li~\cite{ZhouLi2000} and Li and Ng~\cite{LiNg2000}; whether the gap
between the two solutions is a loss is debated
\cite{CuiLiWangZhu2012,Vigna2014}.  We find that, when the managers learn,
the allocator's own choice of contract inherits the time-inconsistency of the
criterion.

\emph{Principals and many agents.}  In continuous-time contracting
\cite{HolmstromMilgrom1987,CvitanicPossamaiTouzi2018} the principal pays to
induce hidden effort.  In our game, nothing is hidden, and the problem is to steer or induce an
equilibrium by payments, as done in Monderer and
Tennenholtz~\cite{MondererTennenholtz2003}.  We measure the efficiency of
equilibria as in \cite{KoutsoupiasPapadimitriou1999,AnshelevichEtAl2008}.
The Budget balancing in contracts mechanism links the problem to Holmstr\"om's teams~\cite{Holmstrom1982},
and the effect of a proportional transfer on risk-taking of a manager links to Domar
and Musgrave~\cite{DomarMusgrave1944}.

\emph{A mediator with limited resources.}  The closest work to ours is
Zhang~\cite{Zhang2026}, who adds a mediator in a general non-cooperative static or stochastic game, and he investigates how much can she raise the efficiency in the game's equilibria, which she facilitates through either rewards from an outside budget or a redistribution from a levied tax.  He shows that the set of
equilibria can change abruptly, and thus a small budget or tax can be worth a lot. Our allocator is a mediator of the second kind in one particular game, and her
payments are linear in the terminal wealths and balance.  Also, the induced equilibrium in our game is unique in a natural class and moves smoothly
with the contract, so a small intervention buys only a small gain. Another difference is, the players/managers in our game and the allocator's choice of contract under learning are time-inconsistent.

\emph{Delegated portfolio management.}  In a single-manager setting, contracts can help in identifying skilled managers and motivate effort \cite{BhattacharyaPfleiderer1985}, while market benchmarks limit the excessive risk-taking encouraged by fund flows \cite{BasakPavlovaShapiro2008}.
In case of several managers, a chief investment
officer can use market benchmarks to correct the costs of decentralisation
\cite{vanBinsbergenBrandtKoijen2008}.  In practice, sponsors divide assets
among managers, and transfer capital and pay according to relative performance
\cite{BarryStarks1984,BlakeEtAl2013,SirriTufano1998,BerkGreen2004,ChevalierEllison1997,GasparMassaMatos2006,KempfRuenzi2008}.
Our sharing contract is a simple version of this reallocation that is linear
in outcomes, like the linear sharing rules of syndicates \cite{Wilson1968}. 

\paragraph{Organisation.}  Section~\ref{sec:prelim} sets up the market, the
managers' information and their game, and recalls the HS equilibrium.
Section~\ref{sec:ineff} shows that this equilibrium is inefficient
(Theorem~\ref{thm:ineff}).  Section~\ref{sec:allocator} places the allocator preceding the managers' game, derives the mathematical results. Section~\ref{sec:quant} illustrates the results in two
calibrated markets, and Section~\ref{sec:conclusion} concludes.  The proofs
are in Appendix~\ref{app:ineff} (Section~\ref{sec:ineff}) and
Appendix~\ref{app:sharing} (Section~\ref{sec:allocator}), and
Appendix~\ref{app:numerics} documents the numerical methods.

\section{Model and preliminaries}\label{sec:prelim}

This section describes the market and the managers' information and sets up the game they play. The allocator and her transfer rules are introduced in Section~\ref{sec:allocator}.

\subsection{General notation}\label{sec:notation}

Denote the probability space $(\Omega,\F,\Prob)$.
Vectors in $\R^N$ are written in bold, $\one=(1,\dots,1)^\top$ is the
vector of ones, and for $\bm z\in\R^N$ we write
$\bar z:=\frac1N\sum_{j=1}^N z_j$ for the average of its entries.  The
transpose is $^\top$, and the norm of a matrix is the operator norm
induced by the Euclidean norm.  For a stochastic process started at
time $t$ in state $(\bmx,p)$, we write $\E_{t,\bmx,p}$ and
$\Var_{t,\bmx,p}$ for expectation and variance conditional on that
starting point.  Further notation is introduced where it is first
needed.

\subsection{The market and the regime}\label{sec:market}

There is a risk-free asset with constant rate $r\ge0$ and one stock with dynamics
\begin{equation}\label{eq:stock}
dS(u)=\mu(u)\,S(u)\,du+\sigma S(u)\,dW(u),\qquad S(0)=S_0>0,
\end{equation}
where $W$ is a standard Brownian motion and $\sigma>0$.  The expected
return $\mu(u) \in \{\mu_1,\mu_2\}$ is called the \emph{regime} and is independent of $W$. We assume
$\mu_1>\mu_2$ and consider two cases.

\begin{itemize}
\item \emph{Fixed regime.}  $\mu(t)\equiv\mu$ for all $t\in[0,T]$, where $\mu$ is
drawn once at time $0$ with prior probability $\Prob(\mu=\mu_1)=p_0\in(0,1)$.
\item \emph{Switching regime.}  $\mu(\cdot)$ is a continuous-time Markov
chain on $\{\mu_1,\mu_2\}$ that moves from $\mu_1$ to $\mu_2$ at rate
$q_1>0$ and from $\mu_2$ to $\mu_1$ at rate $q_2>0$, with
$\Prob(\mu(0)=\mu_1)=p_0$.
\end{itemize}

Information in the economy is captured by two filtrations.  The price filtration $\mathcal{F}^S = \{\mathcal{F}^S_t\}_{t \ge 0}$ is generated by the stock price $S$ and augmented by the null sets, and represents the information available to the managers; the full filtration $\mathcal{F}^{\mu, S} = \{\mathcal{F}^{\mu, S}_t\}_{t \ge 0}$ is generated by both $\mu(\cdot)$ and $S$, again augmented.

\subsection{The managers' information and beliefs}\label{sec:filter}
As the managers observe prices and not the regime, their trading decisions depend on their belief about the current regime. Let $P_t$ denote the conditional probability of the high regime given the price history:
\begin{equation}\label{eq:filter-sde}
    P_t := \mathbb{P}\big(\mu(t) = \mu_1 \mid \mathcal{F}^S_t\big), \quad P_0 = p_0.
\end{equation}
Write
\begin{equation}\label{eq:theta-beta}
\hat\mu(p):=(\mu_1-\mu_2)p+\mu_2,\qquad \psi(p):=\hat\mu(p)-r,\qquad
\beta(p):=\Theta\,p(1-p),\qquad \Theta:=\frac{\mu_1-\mu_2}{\sigma},
\end{equation}
for the conditional expected return, the conditional excess return, the volatility of the belief and the signal-to-noise ratio, and
\begin{equation}\label{eq:eta}
\eta(p):=0\ \ \text{(fixed regime)},\qquad \eta(p):=q_2-(q_1+q_2)p\ \ \text{(switching regime)}.
\end{equation}

\begin{lemma}[Filtering~\cite{LiptserShiryaev2013,HuangSun2026}]\label{lem:filter}
In the fixed and in the switching regime, the process
\[
\Wh(t):=\frac1\sigma\int_0^t\Big[\frac{dS(u)}{S(u)}-\hat\mu(P_u)\,du\Big]
\]
is a standard $\Filt^S$-Brownian motion (the \emph{innovation}), and the belief $P$ is the unique strong solution of
\begin{equation} \label{eq:belief_dynamics}
    dP_t = \eta(P_t)\, dt + \beta(P_t)\, d\Wh(t),\qquad P_0=p_0,
\end{equation}
with $P_t\in(0,1)$ for all $t\ge0$, almost surely.  In particular $dS(t)=\hat\mu(P_t)S(t)\,dt+\sigma S(t)\,d\Wh(t)$.
\end{lemma}

In the fixed regime the belief is a bounded martingale; in the switching regime the drift $\eta$ pulls it towards $q_2/(q_1+q_2)$, the long-run fraction of time spent in the high regime.  Since $P_T\in(0,1)$ almost surely, the event $\{\mu(T)=\mu_1\}$ is not $\F^{S}_T$-measurable, so $\F^{S}_T$ is strictly smaller than $\F^{\mu,S}_T$: the managers never learn the regime with certainty.

\subsection{Wealth dynamics and peer comparison}\label{sec:wealth}
Consider $N\ge2$ managers.  Manager $i$ chooses a portfolio strategy
$\pi_i(t)$, the amount of money held in the stock at time $t$; the rest of
her wealth is held in the risk-free asset.  A strategy $\pi_i$ is
\emph{admissible} if it is $\F^S$-progressively measurable and
$\E\big[\int_0^T|\pi_i(t)|^2dt\big]<\infty$, and a profile
$\bmpi=(\pi_1,\dots,\pi_N)$ is admissible if every $\pi_i$ is.  Writing the
stock dynamics in terms of the innovation $\Wh$ (Lemma~\ref{lem:filter}),
manager $i$'s wealth $X_i$ evolves as
\begin{equation}\label{eq:wealth}
    dX_i(t) = \big[r X_i(t) + \pi_i(t)\psi(P_t)\big] dt + \pi_i(t)\sigma\, d\Wh(t), \quad X_i(0) = x_i.
\end{equation}
We write $\bmX=(X_1,\dots,X_N)$ for the vector of wealths.  For every
admissible profile, the terminal wealth vector $\bmX(T)$ is
$\F^S_T$-measurable, because every coefficient in \eqref{eq:wealth} is
$\Filt^{S}$-adapted: the constants $r,\sigma,\mu_1,\mu_2$; the belief $P$ and
the innovation $\Wh$, by Lemma~\ref{lem:filter}; and the holdings, by
admissibility.

The equilibria discussed later are described by
\emph{feedback functions}. These are the rules that set a manager's holding from the
current state (from the time, the wealths of all managers and the
belief).  A feedback function of manager $i$ is a Borel function $\xi_i:[0,T]\times\R^N\times(0,1)\to\R$, and it produces the holding
$\pi_i(u)=\xi_i(u,\bmX(u),P_u)$.  Since the holdings in turn move the wealths, the wealths are found by solving \eqref{eq:wealth} with
$\pi_i(u)$ replaced by $\xi_i(u,\bmX(u),P_u)$; we call this the
\emph{closed-loop wealth equation}.  A profile of feedback functions
$\bm\xi=(\xi_1,\dots,\xi_N)$ is \emph{Markov admissible} if, from every
starting state $(t,\bmx,p)$, its closed-loop wealth equation has a unique
strong solution and the holdings it produces are admissible.  If the feedback functions do not depend on wealth, the closed-loop equation is linear with coefficients that do not involve $\bmX$, so it always has a
unique strong solution; if they are also bounded, the profile is Markov
admissible.  We use the same letter for a feedback function and the
holdings it produces, and write, for instance, $\pi_i(u,\bmx,p)$.

For two profiles $\bmpi,\bmpi'$
and $0\le t<t+h\le T$, we write $\bmpi\otimes_{t+h}\bmpi'$ for the profile
that uses $\bmpi$ on $[t,t+h)$ and $\bmpi'$ on $[t+h,T]$.
The equilibrium notions we will see below test a profile $\tilde\bmpi$ by changing it
for a short time $[t,t+h)$ and then returning to it.

\begin{defn}[Admissible deviations]\label{def:adm-dev}
Let $\tilde\bmpi$ be a Markov admissible profile and $(t,\bmx,p)$ a state.
\begin{enumerate}[label=(\alph*)]
\item A profile of feedback functions $\bmpi$ is an \emph{admissible
deviation from $\tilde\bmpi$ at $(t,\bmx,p)$} if, for every $h\in(0,T-t)$,
the closed-loop wealth equation of $\bmpi\otimes_{t+h}\tilde\bmpi$, started
at $(t,\bmx,p)$, has a unique strong solution and the holdings it produces
are admissible.
\item A feedback function $\pi_i$ of manager $i$ is an \emph{admissible
deviation of manager $i$ from $\tilde\bmpi$ at $(t,\bmx,p)$} if the profile
$(\tilde\bmpi_{-i},\pi_i)$, in which manager $i$ uses $\pi_i$ and every other
manager keeps her feedback function from $\tilde\bmpi$, is an admissible
deviation from $\tilde\bmpi$ at $(t,\bmx,p)$ in the sense of~(a).
\end{enumerate}
\end{defn}
\begin{rem}\label{rem:adm-dev}
(a) Note that in Definition~\ref{def:adm-dev}(b)  the requirement is on the combined profile, not on $\pi_i$ alone. 

(b) If $\tilde\bmpi$ and $\bmpi$ both have bounded holdings that do not
depend on wealth, for instance if $\bmpi$ is constant, then $\bmpi$ is an
admissible deviation from $\tilde\bmpi$ at every state, because the
closed-loop equation is linear with exogenous coefficients.  All deviations
that our proofs construct are of this kind.
\end{rem}

Managers evaluate their terminal wealth using a mean--variance criterion that punishes deviations from the peer average $\bar{X}(T) := \frac{1}{N}\sum_{j=1}^N X_j(T)$. Following \cite{HuangSun2026}, different managers can choose different weights for how much the peer average matters in the mean part and in the variance part of their payoff. For $\bmx \in \mathbb{R}^N$, we define the linear functionals
\begin{equation} \label{eq:FH}
    F_i(\bmx) = f_i^\top \bmx:= x_i - \lambda^M_i \bar{x}, \quad H_i(\bmx) = h_i^\top \bmx := x_i - \lambda^V_i \bar{x},
\end{equation}
so that
 $f_{ij}=\one_{\{i=j\}}-\frac{\lamM_i}{N}$ and $h_{ij}=\one_{\{i=j\}}-\frac{\lamV_i}{N}$, where $\lambda^M_i, \lambda^V_i \in [0,1)$ represent the sensitivities to relative performance in the mean and variance part respectively. Let $H$ be the matrix whose $i$-th row is $h_i^\top$. Since $H=I-\frac1N\lamV\one^\top$, the matrix determinant lemma gives
$\det H=1-\frac1N\one^\top\lamV=1-\barlamV$, which lies in $(0,1]$ because each
$\lamV_i\in[0,1)$; so $H$ is invertible.
Given a profile $\bmpi$ and starting from a state $(t,\bmx,p)$, manager $i$'s criterion (without any allocator transfer) is
\begin{equation} \label{eq:Ji}
    J_i(t,\bmx,p; \bmpi) := \E_{t,\bmx,p}\big[F_i(\bmX(T))\big] - \frac{\gamma_i}{2}\Var_{t,\bmx,p}\big[H_i(\bmX(T))\big],
\end{equation}
where $\gamma_i > 0$ represents her risk aversion coefficient.

\subsection{The managers' equilibrium}
Because the variance term in \eqref{eq:Ji} makes the optimisation problem time-inconsistent, managers cannot simply commit to an optimal strategy at time $0$. Instead, following \cite{BasakChabakauri2010, BjorkKhapkoMurgoci2017}, behaviour is modelled as an intra-personal and inter-personal Nash equilibrium.

\begin{defn}[Equilibrium] \label{def:equilibrium}
A Markov admissible profile $\bmpi^*$ is an equilibrium if, for every manager $i$, every starting state $(t,\bmx,p) \in [0,T) \times \mathbb{R}^N \times (0,1)$, and every admissible deviation $\pi_i$ of manager $i$ from $\bmpi^*$ at
$(t,\bmx,p)$ (Definition~\ref{def:adm-dev}),
\begin{equation}\label{eq:equilibrium}
    \liminf_{h \downarrow 0} \frac{J_i\big(t,\bmx,p; \bmpi^*\big) - J_i\big(t,\bmx,p; (\bmpi^*_{-i}, \pi_i \otimes_{t+h} \pi^*_i)\big)}{h} \ge 0,
\end{equation}
where $\pi_i \otimes_{t+h} \pi^*_i$ denotes the strategy that uses $\pi_i$ on $[t, t+h)$ and $\pi^*_i$ thereafter.
\end{defn}
The definition combines two kinds of equilibrium: an \emph{intra-personal}
one, in which each manager is in equilibrium with her own future selves
(which handles time-inconsistency), and an \emph{inter-personal} one, in
which she is in equilibrium with the other managers (which handles their
interaction).
Intra-personally this is the \emph{weak} notion of equilibrium in the
terminology of Huang and Zhou~\cite{HuangZhou2021}, and Huang and Sun call
the combined notion a \emph{soft} inter-personal equilibrium: the other
managers keep their feedback functions, not their realised holdings, when
one manager deviates.  Huang and Sun~\cite[Theorems~2 and~4]{HuangSun2026} construct such an
equilibrium semi-explicitly, for both the fixed and the switching
regime.

\begin{rem}\label{rem:selection}
(a) Proposition~\ref{prop:eq-sharing} shows that under partial information the HS
equilibrium is unique among equilibria whose holdings are functions of only time and
the belief, bounded, and locally H\"older continuous on
$[0,T)\times(0,1)$, and, under full information, among bounded continuous
functions of time.  We
do not exclude other equilibria: equilibria whose holdings depend on wealth,
or whose holdings are functions of time and the belief that are unbounded
or not locally H\"older continuous. Uniqueness results for time-inconsistent mean--variance problems
concern mainly a single agent \cite{HuJinZhou2017,HeJiang2021}; Possama\"i and
Rossato~\cite{PossamaiRossato2025} extend the equilibrium notion to games
with many players.  Every
welfare statement below is about the HS equilibrium and, under a contract, about the equilibrium
of the same form constructed in Proposition~\ref{prop:eq-sharing}: we assume
that the managers coordinate on playing this equilibrium, even if there are other possible ones. If the game had other equilibria, the
value $\Phi$ of a contract, the best contract of Theorem~\ref{thm:best-sharing}
and Corollary~\ref{cor:pareto} would refer to this selection.  We call it
\emph{the HS equilibrium}, and throughout ``the equilibrium'' means
this one.

(b) The equilibria used here satisfy a uniform version of
Definition~\ref{def:equilibrium} (Remark~\ref{rem:uniform-eq} in
Appendix~\ref{app:ineff}).
\end{rem}

\subsection{Standing assumptions}
To ensure the game is well-posed, we maintain the following assumptions throughout 
\cite{HuangSun2026}:
\begin{Assumption} \label{ass:standing}
(1) $N \ge 2$; (2) $\gamma_i > 0$, $\lambda^M_i, \lambda^V_i \in [0,1)$ for all $i$; (3) $\sigma > 0$, $\mu_1 > \mu_2$, $r \ge 0$, $p_0 \in (0,1)$, $T > 0$; and (4) in the switching regime, $q_1, q_2 > 0$.
\end{Assumption}

\subsection{The benchmark equilibrium of Huang and Sun}
\label{sec:HS-eq}
We restate some key elements and the partial-information equilibrium of \cite{HuangSun2026}, which serves as the benchmark for our inefficiency analysis and the allocator's intervention. The construction relies on three objects.  The first is manager $i$'s \emph{effective risk tolerance}
\begin{equation} \label{eq:kappa}
    \kappa_i := \frac{1}{\gamma_i} \frac{1 - \lambda^M_i/N}{1 - \lambda^V_i/N},
\end{equation}
which is her native risk tolerance $1/\gamma_i$, adjusted for the weights she puts on the peer average in the mean and variance components of her criterion. By Assumption \ref{ass:standing}, $\kappa_i > 0$ is well-defined.

The second object is a change of measure. Define the probability measure $\mathbb{Q}$ on $\mathcal{F}^S_T$ by the Radon--Nikodym derivative
\begin{equation} \label{eq:Q-def}
    \frac{d\mathbb{Q}}{d\mathbb{P}} := \exp\left(-\int_0^T \frac{\psi(P_u)}{\sigma} d\hat{W}(u) - \frac{1}{2}\int_0^T \frac{\psi(P_u)^2}{\sigma^2} du\right).
\end{equation}
Since $\psi$ is bounded, $\mathbb{Q}$ is well-defined. Using Girsanov's theorem, the belief process under $\mathbb{Q}$ satisfies
\begin{equation} \label{eq:P-Q}
    dP_u = \left[\eta(P_u) - \beta(P_u)\frac{\psi(P_u)}{\sigma}\right] du + \beta(P_u) dW^{\mathbb{Q}}(u),
\end{equation}
where $W^{\mathbb{Q}}$ is a standard $\mathbb{Q}$-Brownian motion.

The third object is a function $c_i^0(t,p)$ that captures how manager $i$ hedges against changes in her own belief:
\begin{equation} \label{eq:c0}
    c_i^0(t,p) := \kappa_i \mathbb{E}^{\mathbb{Q}}_{t,p}\left[\int_t^T \frac{\psi(P_u)^2}{\sigma^2} du\right],
\end{equation}
where $\mathbb E^{\mathbb Q}_{t,p}$ is the expectation when the belief starts
at $P_t=p$ and $\mathbb Q$ is defined by \eqref{eq:Q-def} with the integrals
taken over $[t,T]$.
By \cite{HuangSun2026}, $c_i^0$ is a classical solution to the degenerate Cauchy problem
\begin{equation} \label{eq:cauchy-c0}
    \partial_t c + \left[\eta - \beta\frac{\psi}{\sigma}\right]\partial_p c + \frac{\beta^2}{2}\partial_{pp} c + \kappa_i\frac{\psi^2}{\sigma^2} = 0, \quad c(T,p) = 0,
\end{equation}
and $\beta\,\partial_p c_i^0$ is bounded on $[0,T)\times(0,1)$ (Lemma~\ref{lem:logodds}).
With these objects in place, the benchmark behavior of the managers is characterised as follows.

\begin{proposition}[The Nash profile \cite{HuangSun2026}] \label{prop:HS-eq}
Let Assumption \ref{ass:standing} hold. In both the fixed and the switching regime, the profile
\begin{equation} \label{eq:HS-pi}
    \bmpi^{N}(t,p) := e^{-r(T-t)} H^{-1} \bmd^0(t,p), \quad \text{where} \quad d^0_i(t,p) := \frac{\psi(p)}{\sigma^2}\kappa_i - \frac{\beta(p)}{\sigma}\partial_p c_i^0(t,p),
\end{equation}
with $H$ given by \eqref{eq:FH}, is an equilibrium in the sense of Definition \ref{def:equilibrium}.
\end{proposition}
We refer to $\bmpi^{N}$ as the \emph{Nash profile}.  Each holding depends on time and the belief process only, and is independent of the managers' wealth levels.  The term $d^0_i$ decomposes into two distinct economic demands: a \emph{speculative} demand proportional to the current excess return $\psi(p)$ and the effective risk tolerance $\kappa_i$, and a \emph{hedging} demand through which the manager protects herself against fluctuations in her own belief process. The matrix $H^{-1}$ couples the managers together, indicating that each manager's holding depends on every other manager's $d_j^0$ because they track the peer average.

\begin{rem}[Full information] \label{rem:full-info}
Several results in the sequel are proved first, or exclusively, in the setting where the expected return is a known constant $\mu$. In this full-information case, there is nothing to filter: the belief process plays no role, $\psi \equiv \mu - r$, the hedging demand vanishes ($\partial_p c_i^0 \equiv 0$), and \eqref{eq:HS-pi} reduces to the purely deterministic profile
\begin{equation} \label{eq:HS-full}
    \bmpi^{N}(t) = e^{-r(T-t)} \frac{\mu - r}{\sigma^2} H^{-1} \bm\kappa, \quad \text{where } \bm\kappa := (\kappa_1, \dots, \kappa_N)^\top.
\end{equation}
This corresponds exactly to the equilibrium 
of~\cite[Theorem~1]{HuangSun2026}.
\end{rem}

\section{The equilibrium is inefficient}\label{sec:ineff}

Section~\ref{sec:allocator} places a party above the managers: a fund
family, a fund-of-funds or a sponsor that pays its managers from a fixed
pool and can decide how their terminal wealth is shared.  Before describing
what she can do, we fix how she judges an outcome, and ask whether the
managers' equilibrium already does as well as possible by that standard.
If it does, she has no reason to intervene.

\paragraph{The yardstick.}  We judge a profile $\bmpi$ by the managers'
total criterion,
\begin{equation}\label{eq:W-own}
\Wel(t,\bmx,p;\bmpi):=\sum_{i=1}^{N}J_i(t,\bmx,p;\bmpi),
\end{equation}
in which each manager's criterion enters as she herself evaluates it, with
her own risk aversion $\gamma_i$ and her own peer-comparison weights.  It is
the right yardstick for such a party, for three reasons.
\begin{enumerate}[label=(\alph*)]
\item \emph{It is measured in money that can be shared.}  Each $J_i$ is in
units of terminal wealth.  A fixed payment vector $\bm\delta$ at $T$ with
$\one^\top\bm\delta=0$ raises $F_i(\bmX(T))$ by $f_i^\top\bm\delta=\delta_i$ and
leaves the variance in $J_i$ unchanged, so it raises $J_i$ by exactly
$\delta_i$ and leaves $\Wel$ unchanged, thus it moves value from one manager to
another one for one.
\item \emph{Raising it is exactly what makes everyone better off possible.}
Let a profile $\bmpi$ that the managers can be brought to play have
$\Wel(0,\bmx,p_0;\bmpi)=\Wel(0,\bmx,p_0;\bmpi^N)+G$ with $G>0$.  Adding the
fixed payments $\delta_i:=J_i(0,\bmx,p_0;\bmpi^N)-J_i(0,\bmx,p_0;\bmpi)+G/N$,
which sum to zero, gives every manager $J_i(0,\bmx,p_0;\bmpi^N)+G/N$, so every
manager prefers the change.  Conversely, if $G\le0$, no budget-balanced payment
leaves every manager at least as well off and one strictly better off,
because the payments do not change the total.  Corollary~\ref{cor:pareto}
makes this precise for the contracts of Section~\ref{sec:allocator}.  A party
that must keep every manager at least at the value she obtains without
intervention, and pays from a fixed pool, can therefore make exactly the
changes that raise $\Wel$.
\item \emph{It takes the managers' preferences as they are.}  The
peer-comparison terms are part of the managers' preferences, so $\Wel$ is
their utilitarian welfare.  Counting these terms in welfare is a normative
choice, as in the literature on relative
consumption~\cite{LjungqvistUhlig2000,Abel2005}, and $\Wel$ is the criterion
behind the standard measures of the efficiency of
equilibria~\cite{KoutsoupiasPapadimitriou1999,AnshelevichEtAl2008}.
\end{enumerate}
A principal who owns the capital and cares only about the aggregate
portfolio would use a different criterion, which we do not treat here.
An allocator who weighs risk by a risk aversion of her own is treated in
Remark~\ref{rem:gamma0}. The question of this section is therefore whether the HS equilibrium maximises $\Wel$.  If it does not, the managers as a group
leave value unused, and a party above them has a reason to intervene.
% Theorem~\ref{thm:ineff} shows that it does not, and identifies why.
\paragraph{Profiles used in the comparison.}  A \emph{constant profile}
is a vector $\bar{\bmpi}\in\R^N$, and is read as the profile in which manager
$i$ holds the fixed amount $\bar\pi_i$ in the stock at every time,
whatever the wealths and the belief. It is Markov admissible. 

Like each $J_i$, $\Wel$ is time-inconsistent, so ``can be improved'' can
be read in two ways.  The first reading uses the same kind of test that
the managers apply to themselves in Definition~\ref{def:equilibrium}.

\begin{defn}[Planner's equilibrium]\label{def:planner}
A Markov admissible profile $\bmpi^P$ is a \emph{planner's equilibrium}
if for every starting point $(t,\bmx,p)\in[0,T)\times\R^N\times(0,1)$
and every admissible deviation $\bmpi$ from $\bmpi^P$ at $(t,\bmx,p)$
(Definition~\ref{def:adm-dev}),
\begin{equation}\label{eq:planner-eq}
\liminf_{h\downarrow0}
\frac{\Wel\big(t,\bmx,p;\bmpi^P\big)
-\Wel\big(t,\bmx,p;\bmpi\otimes_{t+h}\bmpi^P\big)}{h}\;\ge\;0 .
\end{equation}
\end{defn}

\noindent The second reading asks what the managers could achieve together if they could commit at time $0$ to a whole profile:
\begin{equation}\label{eq:W-opt}
\Wel^{\mathrm{opt}}:=\sup_{\bmpi}\Wel(0,\bmx,p_0;\bmpi),
\end{equation}
the supremum being over all admissible profiles, including profiles
that depend on wealth.  A profile is \emph{optimal} if it attains
$\Wel^{\mathrm{opt}}$.

\paragraph{The planner's local gain.}  For a state $(t,\bmx,p)$ and a
constant profile $\bar{\bmpi}$, let
\begin{equation}\label{eq:local-gain}
\mathcal B_{t,p}(\bar{\bmpi}):=\lim_{h\downarrow0}\frac{
\Wel\big(t,\bmx,p;\bar{\bmpi}\otimes_{t+h}\bmpi^N\big)
-\Wel\big(t,\bmx,p;\bmpi^N\big)}{h}
\end{equation}
be the rate at which $\Wel$ changes when all managers hold
$\bar{\bmpi}$ for a short time and then return to the Nash profile.
The limit exists, does not depend on $\bmx$, and
$\bar{\bmpi}\mapsto\mathcal B_{t,p}(\bar{\bmpi})$ is a concave quadratic
function (Appendix~\ref{app:ineff}).  Its gradient at the Nash holdings,
\[
\bm g(t,p):=\nabla_{\bar{\bmpi}}\,\mathcal B_{t,p}(\bar{\bmpi})
\Big|_{\bar{\bmpi}=\bmpi^N(t,p)},
\]
has as its $k$-th entry the rate at which the planner gains when
manager $k$'s holding alone is raised slightly above her Nash holding. Under full information, where the expected return is a known constant
$\mu$, there is no belief: the state is $(t,\bmx)$, the Nash profile is
\eqref{eq:HS-full}, admissible profiles are progressively measurable
with respect to the filtration of $W$, and $\Wel^{\mathrm{opt}}$,
$\mathcal B_t$ and $\bm g(t)$ are defined in the same way.

As we will see, what decides the answer is how each manager
weighs the peer average in the two parts of her criterion:
\begin{equation}\label{eq:Delta-def}
\Delta_i:=\lamV_i-\lamM_i,\qquad \bmDel:=(\Delta_1,\dots,\Delta_N),
\qquad E_i:=\frac{\Delta_i}{1-\lamV_i/N}.
\end{equation}
$\Delta_i$ measures how much more manager $i$ cares about the peer
average in the variance than in the mean. Since $1-\lamV_i/N>0$, $E_i$
has the same sign as $\Delta_i$.
Why should the two weights differ?  The mean of a manager's criterion
reflects how she is paid, and the variance reflects how her risk is checked.
Pay and new money often follow how a fund ranks against its peers
\cite{SirriTufano1998,ChevalierEllison1997,BerkGreen2004}; a manager paid
this way has a large $\lamM_i$.  Risk is often checked as tracking error,
that is, by how far her return strays from a peer-group portfolio
\cite{Roll1992,BasakShapiroTepla2006}; a manager checked this way has a large
$\lamV_i$.  So $\Delta_i>0$ describes a manager who is paid on her own return
but whose risk is judged against her peers, and $\Delta_i<0$ one who is paid
for beating her peers but whose risk is judged on its own.  When
$\Delta_i=0$, both are measured against the same reference, and
Theorem~\ref{thm:ineff}(ii) shows that the managers' interaction then costs
nothing.

\begin{thmL}[The Nash equilibrium is not optimal]\label{thm:ineff}
Let Assumption~\ref{ass:standing} hold, with any $N\ge2$ and $r\ge0$.
\begin{enumerate}[label=(\roman*)]
\item \emph{(Different weights.)}  Under partial information, in the
fixed or the switching regime:
\begin{enumerate}[label=(\alph*)]
\item at every state $(t,\bmx,p)$,
\begin{equation}\label{eq:A4-grad}
g_k(t,p)=e^{r(T-t)}\,\frac{\psi(p)}{N}\sum_{i\neq k}E_i,\qquad
k=1,\dots,N,
\end{equation}
and at a state with $\psi(p)\neq0$, $\bm g(t,p)=0$ if and only if
$\bmDel=0$;
\item if $\bmDel\neq0$, the Nash profile is not a planner's equilibrium:
at every state with $\psi(p)\neq0$ there is a constant profile
$\bar{\bmpi}$ such that holding $\bar{\bmpi}$ on $[t,t+h)$ and returning
to $\bmpi^N$ strictly raises $\Wel$ for all sufficiently small $h>0$.
\end{enumerate}
Under full information with a known constant expected return
$\mu\neq r$, (a)--(b) hold with $\psi(p)$ replaced by $\mu-r$ and the
belief omitted from the state.
\item \emph{(Equal weights.)}  Let $\bmDel=0$.
\begin{enumerate}[label=(\alph*)]
\item Under partial information, in either regime, and under full
information, the Nash profile is a planner's equilibrium.
\item Under full information with a known constant expected return
$\mu$ and $\vartheta:=(\mu-r)/\sigma\neq0$, the Nash profile is not
optimal:
\begin{equation}\label{eq:commit-gap}
\Wel^{\mathrm{opt}}-\Wel(0,\bmx;\bmpi^N)
=\sum_{i=1}^N\frac{1}{2\gamma_i}\big(e^{\vartheta^2T}-1-\vartheta^2T\big)>0 .
\end{equation}
\end{enumerate}
\end{enumerate}
\end{thmL}

The proof is in Appendix~\ref{app:ineff}.  The condition $\psi(p)\neq0$ in
part~(i)(b) excludes at most one belief, since $\psi$ vanishes at most at one
point.  Applied at the initial state, part~(i)(b) gives $\Wel(0,\bmx,p_0;\bmpi^N)<\Wel^{\mathrm{opt}}$ whenever
$\bmDel\neq0$ and $\psi(p_0)\neq0$.  The theorem separates two sources of
loss.  Part~(i) is a \emph{between-manager} effect: each manager ignores the
effect of her trading on the others' peer comparison, and when the weights
differ a short coordinated change of holdings collects a gain that no
manager collects alone.  Part~(ii) is a \emph{within-manager} effect, and it
is classical: with equal weights the game decouples into $N$
single-investor problems, (a) is the equilibrium of Basak and
Chabakauri~\cite{BasakChabakauri2010} for each manager, and
\eqref{eq:commit-gap} is the gap between its value and the precommitment
value of Zhou and Li~\cite{ZhouLi2000}, whose optimal holding depends on
wealth while the equilibrium holding does not.
Proposition~\ref{prop:full-ineff} computes the whole gap
$\Wel^{\mathrm{opt}}-\Wel(0,\bmx,p_0;\bmpi^N)$ for any weights.

\begin{rem}[The between-manager loss is an externality]\label{rem:externality}
Let $\ell_i(\bm d)$ be the rate at which manager $i$'s criterion changes
when the holdings are moved from the Nash holdings by $\bm d\in\R^N$ for a
short time (Lemma~\ref{lem:ell} in Appendix~\ref{app:ineff} gives it
explicitly).  The $k$-th entry of $\bm g$ is $\sum_i\partial\ell_i/\partial d_k$
at $\bm d=0$, and
\[
\frac{\partial\ell_i}{\partial d_k}\Big|_{\bm d=0}
=e^{r(T-t)}\psi(p)\Big(f_{ik}-\frac{f_{ii}}{h_{ii}}h_{ik}\Big)
=\begin{cases}0,& i=k,\\[2pt] e^{r(T-t)}\psi(p)\,E_i/N,& i\neq k.\end{cases}
\]
A small change in manager $k$'s holding, away from the Nash holding,
therefore leaves her own criterion unchanged at first order (this is
her equilibrium condition) and changes the criterion of each other
manager $i$ at the rate $e^{r(T-t)}\psi(p)E_i/N$.  The planner's gain in
Theorem~\ref{thm:ineff}(i) consists entirely of these effects on the
other managers.  No manager takes them into account and none gains by
acting alone, so the gain needs a coordinated change.  When $\bmDel=0$
every $E_i=0$ and the effects vanish, and thus part~(ii) finds no
between-manager loss.  The other managers' trading still moves manager
$i$'s relative wealth, but with $f_i=h_i$ her local criterion depends on a
deviation $\bm d$ only through $h_i^\top\bm d$, and its derivative in $h_i^\top\bm d$
vanishes at her own optimum. 
\end{rem}

\paragraph{The commitment strategy.}  The within-manager loss has a
simple form.  Let $\bmDel=0$, under full information with $r=0$, and write
$Y:=h_i^\top\bmX$ for manager $i$'s relative wealth and $\gamma=\gamma_i$.  If
the managers could commit at time $0$, at the optimum manager $i$ would hold,
in units of relative wealth,
\begin{equation}\label{eq:uPC}
u^{PC}_t=\frac{\mu}{\sigma^2}\big(\mathcal T-Y_t\big),\qquad
\mathcal T:=Y_0+\frac{e^{\vartheta^2T}}{\gamma},
\end{equation}
the classical commitment solution~\cite{ZhouLi2000,LiNg2000}: a large
initial position, reduced as wealth approaches the target $\mathcal T$
(proof of Theorem~\ref{thm:ineff}(ii)(b)).  The equilibrium position
\eqref{eq:HS-full} does not depend on wealth. 

The between-manager loss can be removed only by a coordinated change that
no manager will make on her own.  Section~\ref{sec:allocator} asks whether a
party above the managers, who cannot trade for them but can decide how
their wealth is shared, can induce it.

\section{Redistribution by the allocator}\label{sec:allocator}

By Theorem~\ref{thm:ineff} and Remark~\ref{rem:externality}, when
$\bmDel\neq0$ the managers as a group can do better than their equilibrium,
but only through a coordinated change that no manager has a reason to start.
We now place the \emph{allocator} above the
game of Section~\ref{sec:prelim}: a fund of funds, a fund family
or a sponsor that has delegated its capital to the $N$ managers and
judges the outcome by their total criterion $\Wel$ of
\eqref{eq:W-own}, the same yardstick as in Theorem~\ref{thm:ineff}.
The allocator cannot trade for the managers.  What she controls is how
terminal wealth is shared among them, and we restrict her in three
ways: 
\begin{itemize}
\item \emph{She has no money of her own.}  Whatever one manager
receives, the others pay.  Without this restriction she could raise
every manager's criterion by paying all of them, and the question
would be trivial. With this restriction, any gain must come from a change in how the
managers trade.
\item \emph{She pays once, at $T$.}  The managers' criteria depend
only on terminal wealth, so nothing is lost by paying at $T$, and the
managers' wealth equation \eqref{eq:wealth} and their information
$\Filt^S$ are left exactly as in Section~\ref{sec:prelim}.
\item \emph{Her payment is computed from what the managers see.}  The
transfer is a function of the terminal wealths, which are
$\F^S_T$-measurable (Section~\ref{sec:prelim}).  The managers can
therefore compute it, anticipate it, and adjust their trading during
$[0,T)$ to it.  It is through this anticipation that a transfer paid
at $T$ changes trading at all earlier times.
\end{itemize}
Nothing in these restrictions requires an allocator: the managers see
terminal wealths and could in principle agree on such a transfer among
themselves, and by Corollary~\ref{cor:pareto} below every manager would
accept one that raises $\Wel$.  We model the transfer as set by the
allocator because in practice the employer, not the managers, sets and
enforces pay; her role in this section is to commit to the contract and
to enforce it (Remark~\ref{rem:time-consistency} discusses commitment under
partial information).

There can be many such rules, and we discuss the simplest one of this kind, which shares terminal wealth in fixed
proportions.  We call it a \emph{sharing contract} and ask three
questions about it.
\begin{enumerate}[label=(Q\arabic*)]
\item Does the allocator have an incentive to intervene: can a sharing
contract raise $\Wel$ above its equilibrium value, and when?
(Theorem~\ref{thm:sharing}.)
\item Which sharing contract should the allocator choose?
(Theorem~\ref{thm:best-sharing}.)
\item What does learning change in that contract, and would the allocator
keep it?  (Section~\ref{sec:learning-target}.)
\end{enumerate}

\subsection{Sharing contracts}\label{sec:rules}

Throughout this section we write
\begin{equation}\label{eq:ab}
a_i:=1-\frac{\lamM_i}{N},\qquad b_i:=1-\frac{\lamV_i}{N},\qquad
\Pi_\perp:=I-\frac1N\one\one^\top,
\end{equation}
so that $a_i=f_{ii}$, $b_i=h_{ii}$, $\kappa_i=a_i/(\gamma_ib_i)$ by
\eqref{eq:kappa}, $a_i-b_i=\Delta_i/N$, and $(\Pi_\perp\bmx)_i=x_i-\bar x$.
By Assumption~\ref{ass:standing}, $a_i,b_i\in(1-\frac1N,1]$, so
$a_i,b_i>\frac12$.

\begin{defn}[Sharing contract]\label{def:sharing}
Fix $\theta_{\mathrm c}\in(0,1)$ and let
$\bar\theta:=(1-\frac1N)\theta_{\mathrm c}$.  A \emph{sharing contract} is a
pair $(M,\bm\delta)\in\R^{N\times N}\times\R^N$ with
\begin{equation}\label{eq:budget}
\one^\top M=0,\qquad \one^\top\bm\delta=0,\qquad
|M_{ii}|\le\bar\theta\ \ (i=1,\dots,N),\qquad I+M\ \text{invertible}.
\end{equation}
Under $(M,\bm\delta)$, manager $i$ receives at time $T$ the amount
$m_i:=\big(M\bmX(T)+\bm\delta\big)_i$, so that the vector of terminal
wealths after the transfer is
\begin{equation}\label{eq:post-wealth}
\widetilde\bmX(T):=\bmX(T)+\bmm=(I+M)\bmX(T)+\bm\delta .
\end{equation}
The set of sharing contracts is denoted $\mathcal C$; $(0,0)$ is the
\emph{null contract}.
\end{defn}
The leading example is a bonus pool of fixed size divided by relative
performance: netting out the equal share of the pool, the payments sum to
zero across managers, and a linear division rule is a sharing contract.
Reallocating capital at the end of a period has the same budget-balanced
form, although in practice it changes the assets a manager runs in the
next period rather than her current wealth; the contract compresses this
into one period.

Bonuses and levies paid on gains are covered: the rule
$\bmm=M(\bmX(T)-e^{rT}\bmx)$ is the sharing contract $(M,-e^{rT}M\bmx)$, which by
Theorem~\ref{thm:sharing}(ii) and Proposition~\ref{prop:eq-sharing} has the
value of $(M,0)$ and induces the same trading.

The entry $M_{ij}$ is the fraction of manager $j$'s terminal wealth
paid to manager $i$ (paid by $i$ if negative), and $\bm\delta$ is a
vector of fixed side payments.  The conditions $\one^\top M=0$ and
$\one^\top\bm\delta=0$ say that every column of $M$ and the vector
$\bm\delta$ sum to zero, so that $\one^\top\bmm=0$ whatever the
terminal wealths: the contract is budget-balanced.  The diagonal entry
$M_{ii}$, the extra share of her \emph{own} wealth that manager $i$ keeps
or gives up, will turn out to be the only part of a contract that
matters (Theorem~\ref{thm:sharing}(ii)), and the \emph{cap} is the
bound $\bar\theta$ on it: manager $i$ keeps at least the share
$1+M_{ii}\ge1-\bar\theta$ of her own terminal wealth.  We write the cap as
$\bar\theta=(1-\frac1N)\theta_{\mathrm c}$ so that $\theta_{\mathrm c}$ bounds the
rates $c_i$ of the bonus-and-levy contracts of Example~\ref{ex:bonus-levy},
which pay manager $i$ the fraction $c_i$ of her own wealth and have
$M_{ii}=(1-\frac1N)c_i$.  Bonus-and-levy contracts resemble the symmetric
``fulcrum'' incentive fees that US mutual funds must use if they charge
performance fees~\cite{EltonGruberBlake2003}, and $\theta_{\mathrm c}$ plays the
role of the largest fee rate.  The cap cannot reach $1$: under full
pooling every manager would receive the average wealth and $I+M$ would be
singular.  For a bonus-and-levy contract the cap controls positions: by
Lemma~\ref{lem:nondegenerate}(d), $(I+M)^{-1}$, which multiplies the
holdings in Proposition~\ref{prop:eq-sharing}, has norm at most
$1/(1-\theta_{\mathrm c})$, attained by pooling, which shrinks every
deviation from the average by the factor $1-\theta_{\mathrm c}$, so the cap trades the
strength of the contract against the size of the positions it induces.
Under a general contract the cap does not control positions, and it does
not ensure that $I+M$ is invertible, which is why \eqref{eq:budget} requires
it (Remark~\ref{rem:cap-examples}); since a bonus-and-levy contract is
optimal (Theorem~\ref{thm:best-sharing}(i)), an allocator who cares about
the size of positions loses nothing by restricting herself to such
contracts.

\begin{Example}[Bonus-and-levy contracts and pooling contracts]\label{ex:bonus-levy}
For $\bm c\in\R^N$ with $\max_i|c_i|\le\theta_{\mathrm c}$, let
$M=\Pi_\perp\mathrm{diag}(\bm c)$ and $\bm\delta=0$.  Then
\[
m_i=c_iX_i(T)-\frac1N\sum_{j=1}^Nc_jX_j(T):
\]
manager $i$ receives the fraction $c_i$ of her own terminal wealth, and
the total $\sum_jc_jX_j(T)$ of these payments is levied on all managers
in equal parts.  Its diagonal is $M_{ii}=(1-\frac1N)c_i$, so
$|M_{ii}|\le\bar\theta$, and $I+M$ is invertible by
Lemma~\ref{lem:nondegenerate}(d) below; so it is a sharing contract.
As $\bm c$ ranges over $[-\theta_{\mathrm c},\theta_{\mathrm c}]^N$, the
diagonal ranges over all of $[-\bar\theta,\bar\theta]^N$.  
When $c_i=-c$ for every $i$, with
$0<c\le\theta_{\mathrm c}$,
\[
\widetilde X_i(T)=X_i(T)-c\big(X_i(T)-\bar X(T)\big),
\]
and every manager gives up a fraction $c$ of her deviation from the average wealth. Equivalently, her final wealth is a weighted average of her own wealth and the group average: $\widetilde X_i(T)=(1-c)X_i(T) + c\bar X(T)$. We call such a contract a \emph{pooling contract}. 
\end{Example}

Under a contract, manager $i$'s criterion is evaluated at the wealth
after the transfer.  By \eqref{eq:post-wealth},
$F_i(\widetilde\bmX(T))=\tilde f_i^\top\bmX(T)+f_i^\top\bm\delta$ and
$H_i(\widetilde\bmX(T))=\tilde h_i^\top\bmX(T)+h_i^\top\bm\delta$, with
\begin{equation}\label{eq:hat-coeffs}
\tilde f_i^\top:=f_i^\top(I+M),\qquad \tilde h_i^\top:=h_i^\top(I+M).
\end{equation}
Since the columns of $M$ sum to zero, $f_i^\top M=(M_{i1},\dots,M_{iN})$,
so $\tilde f_{ij}=f_{ij}+M_{ij}$ and $\tilde h_{ij}=h_{ij}+M_{ij}$; in
particular $\tilde f_{ii}=a_i+M_{ii}$ and $\tilde h_{ii}=b_i+M_{ii}$.  We
call
\begin{equation}\label{eq:kappaM}
\kappa_i^M:=\frac{\tilde f_{ii}}{\gamma_i\,\tilde h_{ii}}
=\frac1{\gamma_i}\,\frac{a_i+M_{ii}}{b_i+M_{ii}}
\end{equation}
manager $i$'s effective risk tolerance under the contract; at $M=0$
it is $\kappa_i$.  Let $\Aop:=H(I+M)$ be the matrix with rows
$\tilde h_i^\top$.

\begin{lemma}[Non-degeneracy]\label{lem:nondegenerate}
Let $(M,\bm\delta)\in\mathcal C$.  Then:
\begin{enumerate}[label=(\alph*)]
\item $\one^\top(I+M)^{-1}=\one^\top$;
\item $a_i+M_{ii}>0$ and $b_i+M_{ii}>0$ for every $i$, so $\kappa_i^M>0$;
\item $\Aop$ is invertible and $\one^\top\Aop^{-1}=\one^\top/(1-\barlamV)$;
\item \emph{(Bonus-and-levy contracts.)}  Let $M=\Pi_\perp\mathrm{diag}(\bm c)$
with $|c_i|\le\theta_{\mathrm c}$ for every $i$.  Then $I+M$ is invertible
and
\begin{equation}\label{eq:IM-norm}
\sup_{\bm c\in[-\theta_{\mathrm c},\theta_{\mathrm c}]^N}\big\|(I+M)^{-1}\big\|
=\frac1{1-\theta_{\mathrm c}} .
\end{equation}
The supremum is attained by the pooling contract
$\bm c=-\theta_{\mathrm c}\one$, for which
$(I+M)^{-1}=\frac1N\one\one^\top+\Pi_\perp/(1-\theta_{\mathrm c})$.
\end{enumerate}
\end{lemma}

The proof is in Appendix~\ref{app:sharing}.

\subsection{The managers' game under a sharing contract}\label{sec:game-with-rule}

Under a contract $(M,\bm\delta)\in\mathcal C$, announced at time $0$,
manager $i$'s criterion is
\begin{equation}\label{eq:Ji-m}
J_i^{M,\bm\delta}(t,\bmx,p;\bmpi):=\E_{t,\bmx,p}\big[F_i(\widetilde\bmX(T))\big]
-\frac{\gamma_i}{2}\Var_{t,\bmx,p}\big[H_i(\widetilde\bmX(T))\big],
\end{equation}
and an \emph{equilibrium under $(M,\bm\delta)$} is a profile satisfying
Definition~\ref{def:equilibrium} with $J_i$ replaced by $J_i^{M,\bm\delta}$.
To describe it, let
\begin{equation}\label{eq:phi}
\bar c(t,p):=\frac{c_i^0(t,p)}{\kappa_i}
=\E^{\mathbb Q}_{t,p}\Big[\int_t^T\frac{\psi(P_u)^2}{\sigma^2}\,du\Big],
\qquad
\phi(t,p):=\frac{\psi(p)}{\sigma^2}-\frac{\beta(p)}{\sigma}\,\partial_p\bar c(t,p),
\end{equation}
which do not depend on $i$, by \eqref{eq:c0}.  By \eqref{eq:HS-pi},
$d_i^0=\kappa_i\,\phi$: each manager's relative exposure
$e^{r(T-t)}h_i^\top\bmpi^N$ is the trading $\phi$ scaled by her effective risk
tolerance.  By
Lemma~\ref{lem:cbar}(b), $\phi$ is bounded and continuous on
$[0,T)\times(0,1)$.  All results of this section except those on learning
(Lemma~\ref{lem:R-moments}, Proposition~\ref{prop:s}
and Corollary~\ref{cor:s-le-1}) also hold under full information with a known
constant expected return $\mu$ (Remark~\ref{rem:full-info}), with no belief,
$\psi\equiv\mu-r$, $\beta\equiv0$, $\Wh=W$, $\bar c(t)=(\mu-r)^2(T-t)/\sigma^2$
and $\phi\equiv(\mu-r)/\sigma^2$; the proofs in Appendix~\ref{app:sharing} apply
verbatim.

\begin{proposition}[Equilibrium under a sharing contract]\label{prop:eq-sharing}
Let Assumption~\ref{ass:standing} hold, in the fixed or the switching regime or under full information, and let $(M,\bm\delta)\in\mathcal C$.  The profile
\begin{equation}\label{eq:pi-M}
\bmpi^M(t,p):=e^{-r(T-t)}\,(I+M)^{-1}H^{-1}\bmd^M(t,p),\qquad
d_i^M(t,p):=\kappa_i^M\,\phi(t,p),
\end{equation}
is an equilibrium under $(M,\bm\delta)$.  It does not depend on
$\bm\delta$, and $\bmpi^0=\bmpi^N$.  Moreover, it is the only equilibrium of
the following kind.
\begin{enumerate}[label=(\roman*)]
\item \emph{(Partial information.)}  Let $\bmpi=\bmpi(t,p)$ be a profile that
does not depend on wealth and is bounded and locally H\"older continuous on
$[0,T)\times(0,1)$, jointly in $(t,p)$.  If $\bmpi$ is an equilibrium under $(M,\bm\delta)$, then
$\bmpi=\bmpi^M$.
\item \emph{(Full information.)}  If a profile $\bmpi=\bmpi(t)$, continuous
and bounded on $[0,T)$, is an equilibrium under $(M,\bm\delta)$, then
$\bmpi=\bmpi^M$.
\end{enumerate}
\end{proposition}

The proof is in Appendix~\ref{app:sharing}.  The profile $\bmpi^M$ itself
satisfies the conditions of~(i): $\phi$ is bounded (Lemma~\ref{lem:cbar}),
and it is smooth on $[0,T)\times(0,1)$ because $\bar c$ is a classical
solution of a locally uniformly parabolic equation with smooth coefficients
and a smooth source, so interior Schauder estimates~\cite{Friedman1964}
apply.  At $M=0$ the proposition gives the uniqueness claimed in
Remark~\ref{rem:selection}.  The key step of the
proof is a bound on the value of a bounded flow that is uniform up to the
boundary of $(0,1)$ (Lemma~\ref{lem:flow}).  Uniqueness is
relative to the equilibrium notion of Definition~\ref{def:equilibrium}, in
which a deviating manager takes the other managers' feedback functions as
given.  The managers are
assumed to play $\bmpi^M$ under $(M,\bm\delta)$.  The factor
$(I+M)^{-1}$ undoes the mechanical part of the transfer, so that
$e^{r(T-t)}\tilde h_i^\top\bmpi^M=\kappa_i^M\phi$; the change from $\kappa_i$
to $\kappa_i^M$ is a change in incentives, and it has a simple form.

\begin{proposition}\label{prop:lever}
For every $(M,\bm\delta)\in\mathcal C$ and every $i$,
\begin{equation}\label{eq:kappa-diff}
\kappa_i^M-\kappa_i=-\frac{M_{ii}\,\Delta_i}{\gamma_i\,N\,b_i\,(b_i+M_{ii})}.
\end{equation}
Hence $\kappa_i^M=\kappa_i$ for every contract if and only if
$\Delta_i=0$.  If $\Delta_i\neq0$, giving manager $i$ more of her own
wealth ($M_{ii}>0$) lowers her risk tolerance when $\Delta_i>0$ and
raises it when $\Delta_i<0$.
\end{proposition}

\begin{proof}
By \eqref{eq:kappaM} and \eqref{eq:kappa},
$\gamma_i(\kappa_i^M-\kappa_i)=\frac{a_i+M_{ii}}{b_i+M_{ii}}-\frac{a_i}{b_i}
=\frac{M_{ii}(b_i-a_i)}{b_i(b_i+M_{ii})}$, and $b_i-a_i=-\Delta_i/N$.
The denominator is positive by Lemma~\ref{lem:nondegenerate}(b).
\end{proof}

A transfer proportional to a manager's own wealth rescales her wealth but
not the peer average she compares it with, so it shifts the balance between
the two peer-comparison terms of her criterion, and the shift cancels if
$\Delta_i=0$.  This is the observation of Domar and
Musgrave~\cite{DomarMusgrave1944}, that a proportional transfer changes the
willingness to take risk, in a form specific to relative performance: the
allocator's only lever acts through the mismatch that makes the equilibrium
inefficient in Theorem~\ref{thm:ineff}.

\subsection{The allocator's criterion}\label{sec:criterion}

The allocator chooses the contract once, at time $0$, and judges it by
the managers' total criterion after the transfer, in the equilibrium
the contract induces:
\begin{equation}\label{eq:Phi}
\Phi(M,\bm\delta):=\sum_{i=1}^NJ_i^{M,\bm\delta}\big(0,\bmx,p_0;\bmpi^M\big),
\qquad (M,\bm\delta)\in\mathcal C.
\end{equation}
By Proposition~\ref{prop:eq-sharing}, $\Phi(0,0)=\Wel(0,\bmx,p_0;\bmpi^N)$,
so a contract with $\Phi(M,\bm\delta)>\Phi(0,0)$ raises the managers'
total criterion above its equilibrium value.  The allocator has an
\emph{incentive to intervene} if some contract has
$\Phi(M,\bm\delta)>\Phi(0,0)$, if not, she does best to leave the managers
alone.  Two features of
\eqref{eq:Phi} should be noted.  It uses each manager's own risk
aversion, as $\Wel$ does in Theorem~\ref{thm:ineff}, so the gains below
are gains in the same criterion in which the loss was found
(Remark~\ref{rem:gamma0} treats an allocator with a risk aversion of her
own).  And it is evaluated at time $0$: the allocator compares
contracts by the outcome they induce, as a single decision taken
before trading starts, while the managers' own time-inconsistency is
handled by the equilibrium of Proposition~\ref{prop:eq-sharing}.

\noindent The coefficients of the model do not depend on calendar time: $\psi$,
$\beta$ and $\eta$ depend only on the belief, and $r$, $\sigma$,
$\mu_1$, $\mu_2$, $q_1$, $q_2$ are constants.  A trading period that
starts at time $t$ in state $(\bmx,p)$ is therefore the same problem as
one that starts at time $0$ with initial wealth $\bmx$, prior $p$ and
horizon $T-t$, and the initial wealth $\bmx$ enters every value below only
through an additive constant, which is why it does not affect the choice
of contract.  We take the period to start at time $0$ without loss of
generality; every result of this section holds from any initial state,
with $p_0$ replaced by the initial belief and $T$ by the remaining
horizon.

\subsection{What a sharing contract is worth}\label{sec:sharing}

The value of a contract is expressed through one random variable that
the market determines and the contract does not.  Let
\begin{equation}\label{eq:R-def}
R:=\int_0^T\phi(u,P_u)\,\big(\psi(P_u)\,du+\sigma\,d\Wh(u)\big),
\qquad m_R:=\E[R],\qquad v_R:=\Var[R].
\end{equation}
By \eqref{eq:wealth}, $R$ is the terminal gain, in excess of the riskless
return, of an investor whose holding valued forward to $T$ is
$e^{r(T-u)}\pi_u=\phi(u,P_u)$; since $d_i^0=\kappa_i\phi$, this is the Nash
trading per unit of effective risk tolerance, and in the Nash profile
manager $i$'s relative position is $H_i(\bmX(T))=e^{rT}h_i^\top\bmx+\kappa_iR$.  It
is square-integrable because $\phi$ and $\psi$ are bounded, and it
depends on the market and on what the managers learn
($\mu_1,\mu_2,\sigma,r,T,p_0$ and the regime dynamics), but not on the
weights $\lamM_i,\lamV_i$, the risk aversions, $N$, or the contract.

The two moments of $R$ have a simple form, and it is convenient to state
it from an arbitrary state.  For $(t,p)\in[0,T)\times(0,1)$ let
\begin{equation}\label{eq:Rt}
R_t:=\int_t^T\phi(u,P_u)\,\big(\psi(P_u)\,du+\sigma\,d\Wh(u)\big),
\qquad P_t=p,
\end{equation}
so that $R=R_0$ with $P_0=p_0$.

\begin{lemma}[The moments of $R$]\label{lem:R-moments}
Under partial information, in the fixed or the switching regime, for
every $(t,p)\in[0,T)\times(0,1)$,
\begin{equation}\label{eq:R-rep}
R_t=\bar c(t,p)+\int_t^T\frac{\psi(P_u)}{\sigma}\,d\Wh(u)\qquad\text{a.s.}
\end{equation}
Consequently
\begin{equation}\label{eq:R-moments}
\E_{t,p}[R_t]=\E^{\mathbb Q}_{t,p}\Big[\int_t^T\frac{\psi(P_u)^2}{\sigma^2}\,du\Big],
\qquad
\Var_{t,p}[R_t]=\E_{t,p}\Big[\int_t^T\frac{\psi(P_u)^2}{\sigma^2}\,du\Big]>0 .
\end{equation}
In particular $v_R>0$, and
\begin{equation}\label{eq:s-ratio}
\frac{m_R}{v_R}=\frac{\E^{\mathbb Q}\big[\int_0^T\psi(P_u)^2\,du\big]}{\E\big[\int_0^T\psi(P_u)^2\,du\big]} .
\end{equation}
\end{lemma}

The proof is in Appendix~\ref{app:sharing}. 
% The hedging part of $\phi$
% removes exactly the risk that comes from revising the belief: what is
% left of the risk of the Nash trading is the innovation weighted by the
% current Sharpe ratio $\psi(P_u)/\sigma$.
The ratio $m_R/v_R$, denoted
$s$ below, compares the squared
excess return that the belief accumulates under $\mathbb Q$ with what it accumulates under $\Prob$.

\noindent When $v_R>0$ let
\begin{equation}\label{eq:rho-hat}
s:=\frac{m_R}{v_R},\qquad \bar\rho:=\frac{1-\barlamM}{1-\barlamV},\qquad
\hat\rho:=s\,\bar\rho,\qquad
\rho_i(\nu):=\frac{a_i+\nu}{b_i+\nu}\quad(\nu>-b_i).
\end{equation}
By \eqref{eq:kappaM}, $\gamma_i\kappa_i^M=\rho_i(M_{ii})$ and
$\gamma_i\kappa_i=\rho_i(0)=a_i/b_i$.  Finally, for $\bm k\in\R^N$ let
\begin{equation}\label{eq:rescaled}
\bmpi^{[\bm k]}(t,p):=e^{-r(T-t)}H^{-1}\big(k_1\phi(t,p),\dots,k_N\phi(t,p)\big)^\top
\end{equation}
be the \emph{rescaled Nash profile}, in which manager $i$'s part of the
Nash trading is scaled by $k_i$ instead of $\kappa_i$. It is Markov
admissible, and $\bmpi^{[\bm\kappa]}=\bmpi^N$.

\begin{thmL}[What a sharing contract is worth]\label{thm:sharing}
Let Assumption~\ref{ass:standing} hold, with any $N\ge2$ and $r\ge0$,
in the fixed or the switching regime, or under full information with a
known constant expected return $\mu$.
\begin{enumerate}[label=(\roman*)]
\item \emph{(Non-degeneracy.)}  Under partial information, $v_R>0$ and
$s$ is given by \eqref{eq:s-ratio}.  Under full information with a known
constant expected return $\mu\neq r$, $m_R=v_R=(\mu-r)^2T/\sigma^2$ and
$s=1$.
\end{enumerate}
By~(i), $v_R>0$ except under full information with $\mu=r$, which we
exclude from now on.
\begin{enumerate}[label=(\roman*),resume]
\item \emph{(Exact value.)}  For every $(M,\bm\delta)\in\mathcal C$,
\begin{equation}\label{eq:Phi-sharing}
\Phi(M,\bm\delta)=\Phi(0,0)+\frac{v_R}{2}\sum_{i=1}^N\frac1{\gamma_i}
\Big[\big(\rho_i(0)-\hat\rho\big)^2-\big(\rho_i(M_{ii})-\hat\rho\big)^2\Big].
\end{equation}
In particular, $\Phi$ depends on a contract only through the diagonal
$(M_{11},\dots,M_{NN})$, and not on $\bm\delta$ or on the off-diagonal
entries of $M$.
\item \emph{(What a contract can achieve.)}  For every
$(M,\bm\delta)\in\mathcal C$,
$\Phi(M,\bm\delta)=\Wel\big(0,\bmx,p_0;\bmpi^{[\bm\kappa^M]}\big)$, and
consequently
\begin{equation}\label{eq:sharing-bound}
\Phi(M,\bm\delta)\le\sup_{\bm k\in\R^N}\Wel\big(0,\bmx,p_0;\bmpi^{[\bm k]}\big)
=\Phi(0,0)+\frac{v_R}{2}\sum_{i=1}^N\frac{\big(\rho_i(0)-\hat\rho\big)^2}{\gamma_i},
\end{equation}
where the supremum is attained only at $k_i=\hat\rho/\gamma_i$,
$i=1,\dots,N$.
\item \emph{(When a contract helps.)}  There is a contract with
$\Phi(M,\bm\delta)>\Phi(0,0)$ if and only if some manager $i$ has
\[
\Delta_i\neq0\qquad\text{and}\qquad\rho_i(0)\neq\hat\rho .
\]
For such an $i$, let $\varsigma_i:=\sgn\big(\Delta_i(\rho_i(0)-\hat\rho)\big)$; then the bonus-and-levy contract with $c_i=\frac{N}{N-1}\epsilon\varsigma_i$ and
$c_j=0$ for $j\neq i$ raises $\Phi$ for all 
$\epsilon \in (0, \epsilon_i^*)$, where
\[
\epsilon_i^* := \min \left\{ \bar{\theta} , \frac{N b_i^2 |\rho_i(0)-\hat\rho|}{|\Delta_i| + N b_i |\rho_i(0)-\hat\rho|}  \right\}.
\]
\item \emph{(Full information.)}  Under full information with a known
constant expected return $\mu\neq r$,
\begin{equation}\label{eq:rho-full}
\rho_i(0)-\hat\rho=\frac{E_i-\mathcal D}{N},\qquad
\mathcal D:=\frac{\sum_{j=1}^N\Delta_j}{1-\barlamV}.
\end{equation}
If $\bmDel\neq \bm0$, there is a contract with $\Phi(M,\bm\delta)>\Phi(0,0)$,
except in the case in which exactly one manager $i$ compares
herself with her peers, that is, $\lamM_j=\lamV_j=0$ for every $j\neq i$.
\end{enumerate}
\end{thmL}

The proof is in Appendix~\ref{app:sharing}.  Part~(ii) reduces the choice
among matrices to $N$ separate concave problems, all aimed at the target
$\hat\rho$: the ratio $\rho_i(M_{ii})=\gamma_i\kappa_i^M$ of the weights on manager
$i$'s own wealth in the mean and the variance part of her criterion should
be brought to $\hat\rho$. By~(iii), a contract is worth exactly the
rescaling of the Nash trading by $\kappa_i^M$, and the best rescaling gives every manager the risk tolerance $\hat\rho/\gamma_i$. 
A contract reaches it only if $\rho_i(M_{ii})=\hat\rho$ for every $i$, which
the cap on own shares and the sign of $\Delta_i$ can prevent; the bound
\eqref{eq:sharing-bound} is therefore attained only in the case of
Theorem~\ref{thm:best-sharing}(iii), and in general the best contract
reaches part of it.

\begin{rem}[The simplest improving contract]\label{rem:simplest}
Let manager~$1$ satisfy the condition of Theorem~\ref{thm:sharing}(iv),
$\Delta_1\neq0$ and $\rho_1(0)\neq\hat\rho$.  For $i=1$, the contract of
part~(iv) is $\bm\delta=0$ and
\[
M=\epsilon\varsigma_1\begin{pmatrix}
1 & 0 & \cdots & 0\\
-\frac1{N-1} & 0 & \cdots & 0\\
\vdots & \vdots & \ddots & \vdots\\
-\frac1{N-1} & 0 & \cdots & 0
\end{pmatrix},\qquad 0<\epsilon<\epsilon_1^*:
\]
manager~$1$ receives the fraction $\epsilon\varsigma_1$ of her own terminal
wealth, and each of the other $N-1$ managers pays a fraction
$\epsilon\varsigma_1/(N-1)$ of it (if $\varsigma_1=-1$, the payments go the
other way).  No other manager's own share changes.  Thus even a
bonus-and-levy contract in which a single manager's own share is moved
slightly in the right direction is enough to raise $\Phi$.  The threshold
$\epsilon_1^*$, which keeps $\rho_1$ from overshooting the target, is
sufficient, not necessary.
\end{rem}

\begin{rem}[Two single-agent problems]\label{rem:decouple}
Theorems~\ref{thm:ineff}(i) and~\ref{thm:sharing} rest on a decoupling.  Under
a contract, write $Y_i:=H_i(\widetilde\bmX(T))$.  Since the columns of $F$ and
$H$ sum to $1-\barlamM$ and $1-\barlamV$ (Lemma~\ref{lem:B-alg}(a)), the
managers jointly maximise $\sum_i\big(\bar\rho\,\E[Y_i]-\frac{\gamma_i}{2}\Var[Y_i]\big)$.
Manager $i$ alone, since $F_i(\widetilde\bmX(T))=\rho_i(M_{ii})Y_i+\bm w_i^\top\bmX(T)
+\text{const}$ with $\bm w_i:=\tilde f_i-\rho_i(M_{ii})\tilde h_i$ zero in its
$i$-th entry, maximises $\rho_i(M_{ii})\E[Y_i]-\frac{\gamma_i}2\Var[Y_i]$ over her
exposure, which she controls fully because $\tilde h_{ii}>0$, when the other
managers' holdings are functions of $(t,P_t)$ only (Steps~2 and~5 of the proof
of Proposition~\ref{prop:eq-sharing} make this precise).  So she weighs the mean of
her relative position by $\rho_i(M_{ii})$ where the managers jointly would weigh
it by $\bar\rho$, and Theorem~\ref{thm:sharing}(ii) is the joint value
$\bar\rho\,m_Rk_i-\frac{\gamma_i}2v_Rk_i^2$ (Proposition~\ref{prop:value}) at
her exposure $k_i=\kappa_i^M$.  At $M=0$, with $z_i:=e^{r(T-t)}h_i^\top\bm d$,
the planner's local gain \eqref{eq:B-explicit} is
\[
\mathcal B_{t,p}=\sum_{i=1}^N\Big[\big(\bar\rho-\rho_i(0)\big)\psi(p)\,z_i
-\frac{\gamma_i\sigma^2}{2}\,z_i^2\Big],
\]
because $\bar\rho-\rho_i(0)=(\mathcal D-E_i)/N$ (Lemma~\ref{lem:B-alg}(b)) turns
$e^{r(T-t)}\psi(p)H^\top(\bar\rho\one-\bm\rho(0))$, with
$\bm\rho(0):=(\rho_1(0),\dots,\rho_N(0))$, into the gradient \eqref{eq:A4-grad}.
So the local test calls for the ratio $\bar\rho$: at a state with $\psi(p)\neq0$
the gradient vanishes exactly when $\rho_i(0)=\bar\rho$ for every $i$, that is,
by Theorem~\ref{thm:ineff}(i)(a), exactly when $\bmDel=0$.
\end{rem}

\begin{corollary}[Every gain can be shared]\label{cor:pareto}
Let $(M,\bm\delta)\in\mathcal C$ with $G:=\Phi(M,\bm\delta)-\Phi(0,0)>0$, and let
$J_i^{N}:=J_i(0,\bmx,p_0;\bmpi^N)$ and $\bar J_i^{M}:=J_i^{M,0}(0,\bmx,p_0;\bmpi^M)$.
With $\delta_i':=J_i^{N}-\bar J_i^{M}+G/N$, the contract $(M,\bm\delta')$ belongs to
$\mathcal C$ and
\[
J_i^{M,\bm\delta'}(0,\bmx,p_0;\bmpi^M)=J_i^{N}+\frac GN>J_i^{N},\qquad i=1,\dots,N:
\]
every manager strictly prefers $(M,\bm\delta')$ to the null contract.
\end{corollary}

The proof is in Appendix~\ref{app:sharing}. Budget-balanced fixed payments
move criterion value between managers one-for-one and change no one's
trading, so ranking contracts by $\Phi$ needs no interpersonal weights, and any
gain in $\Phi$ can be shared so that every manager gains.

Part~(iv) of Theorem~\ref{thm:sharing} answers (Q1): the allocator has an
incentive to intervene, some contract having $\Phi(M,\bm\delta)>\Phi(0,0)$, if
and only if some manager with $\Delta_i\neq0$ has $\rho_i(0)\neq\hat\rho$, and by
Corollary~\ref{cor:pareto} every manager can then be made to prefer the
contract.  Part~(v) connects this with Theorem~\ref{thm:ineff}.  Under full information, a mismatch
$\bmDel\neq0$ makes the Nash profile inefficient
(Theorem~\ref{thm:ineff}(i)) and, apart from one case, also makes redistribution valuable.  

\subsection{What $s$ is, and why $s\le1$}\label{sec:s}

By Theorem~\ref{thm:sharing}, learning enters the value of a contract only
through the scale $v_R$ and the ratio $s=m_R/v_R$, and it enters the choice
of contract only through $s$, by way of the target $\hat\rho=s\bar\rho$.  Under
full information $s=1$ (Theorem~\ref{thm:sharing}(i)), and the target is
$\bar\rho$.  The ratio has nothing to do with the game.
For a single investor with risk aversion $\gamma$ who learns the regime and
maximises $\E[Y]-\frac\gamma2\Var[Y]$ for her terminal wealth $Y$, the
argument of Proposition~\ref{prop:eq-sharing}, applied to one investor,
gives the equilibrium holding $e^{-r(T-t)}\phi/\gamma$, and the rescaled
holding $e^{-r(T-t)}k\phi$ gives the time-$0$ value $k\,m_R-\frac\gamma2k^2v_R$
up to a constant; among rescalings of her trading, her time-$0$ self would
therefore choose $k=(m_R/v_R)/\gamma$.  We show below that $m_R/v_R\le1$:
judged at time $0$, a time-consistent mean--variance investor who learns
trades too much, and $1-m_R/v_R$ measures the time-$0$ cost of
time-consistency under learning.

For $(t,p)\in[0,T)\times(0,1)$ let
\begin{equation}\label{eq:s-tp}
s(t,p):=\frac{\E_{t,p}[R_t]}{\Var_{t,p}[R_t]}
=\frac{\E^{\mathbb Q}_{t,p}\big[\int_t^T\psi(P_u)^2\,du\big]}
{\E_{t,p}\big[\int_t^T\psi(P_u)^2\,du\big]},
\end{equation}
the second equality by Lemma~\ref{lem:R-moments}, so that $m_R/v_R=s(0,p_0)$.
This number has a direct interpretation.  Let $\mathbb P_{t,p}$ and
$\mathbb Q_{t,p}$ be the laws of the price path on $[t,T]$ under $\Prob$ and
under $\mathbb Q$, from $P_t=p$, and let $\mathrm{KL}$ denote relative entropy.
Under $\mathbb Q$ the stock earns the risk-free rate, so $\mathbb Q_{t,p}$ is the
market with the risk premium removed.  Write $p^*:=(r-\mu_2)/(\mu_1-\mu_2)$
for the value of $p$ at which $\psi$ vanishes.

\begin{proposition}[What $s$ measures]\label{prop:s}
Under partial information, in the fixed or the switching regime, for
$(t,p)\in[0,T)\times(0,1)$:
\begin{enumerate}[label=(\roman*)]
\item \emph{(Relative entropy.)}
\begin{equation}\label{eq:s-KL}
s(t,p)=\frac{\mathrm{KL}(\mathbb Q_{t,p}\,\|\,\mathbb P_{t,p})}{\mathrm{KL}(\mathbb P_{t,p}\,\|\,\mathbb Q_{t,p})} .
\end{equation}
\item \emph{(Invariance.)}  $s(t,p)$ depends on the model only through
$\Theta^2(T-t)$, $p$, $p^*$ and, in the switching regime, $q_1/\Theta^2$ and
$q_2/\Theta^2$.
\item \emph{(Near maturity.)}  For every $\varepsilon_\psi>0$,
\begin{equation}\label{eq:s-near-T}
s(t,p)=1-\Theta^2p(1-p)\,(T-t)+O\big((T-t)^2\big)
\end{equation}
uniformly in $p\in\{q\in(0,1):|\psi(q)|\ge\varepsilon_\psi\}$; the constant in
$O((T-t)^2)$ depends on $\varepsilon_\psi$ and on the model.
\item \emph{(Long horizon, fixed regime.)}  As $T-t\to\infty$,
\begin{equation}\label{eq:s-long}
s(t,p)\;\longrightarrow\;\frac{\min\{(\mu_1-r)^2,(\mu_2-r)^2\}}{p\,(\mu_1-r)^2+(1-p)(\mu_2-r)^2}\;\le1 .
\end{equation}
\end{enumerate}
\end{proposition}

The proof is in Appendix~\ref{app:sharing}.  Part~(i) is a direct Girsanov
computation; the two relative entropies are the classical representations
through filtering errors of Duncan and of Kadota, Zakai and
Ziv~\cite{Duncan1970,KadotaZakaiZiv1971}.  By~(iii), the effect of learning
vanishes near maturity at the rate $\Theta^2p(1-p)$; the restriction
$|\psi|\ge\varepsilon_\psi$ is needed only for uniformity (numerically
$s(t,p^*)\to1$ as well, at a different rate, which we do not prove).
By~(iv), over a long horizon $s$ is the squared Sharpe ratio of the regime
closer to $r$ divided by its prior mean, which is close to $0$ when one
regime earns about the risk-free rate, so $s$ has no positive lower bound.

Its upper bound is one, in both regimes and from every state.  The reason is
a property of Gaussian channels that involves neither the game nor the
regimes, and we state it in that generality.  A \emph{Gaussian channel}
receives a signal $\vartheta$ in Brownian noise $B$, and its output is
$Y_v=\int_0^v\vartheta_w\,dw+B_v$.  Write $\mathsf W$ for the law of the noise
alone, the Wiener measure, and $\mathsf P_\vartheta$ for the law of the output.

\begin{thmL}[Two relative entropies of a Gaussian channel]\label{thm:KL}
\begin{enumerate}[label=(\roman*)]
\item \emph{(Finite dimension.)}  Let $\mathsf G$ be the standard normal law on
$\R^n$, let $\Upsilon:\R^n\to\R$ be smooth and convex with bounded gradient and
$\int e^{\Upsilon}d\mathsf G=1$, and let $\mathsf P:=e^{\Upsilon}\mathsf G$.  Then
\[
\mathrm{KL}(\mathsf G\,\|\,\mathsf P)\le\mathrm{KL}(\mathsf P\,\|\,\mathsf G),
\]
with equality if and only if $\Upsilon$ is affine.  In particular, for every
law $\mathsf A$ on $\R^n$ with bounded support,
$\mathrm{KL}(\mathsf G\|\mathsf G*\mathsf A)\le\mathrm{KL}(\mathsf G*\mathsf A\|\mathsf G)$, with
equality if and only if $\mathsf A$ is a point mass.  Here $\mathsf G*\mathsf A$,
the convolution of $\mathsf G$ and $\mathsf A$, is the law of $X+Z$ with
$X\sim\mathsf G$ and $Z\sim\mathsf A$ independent: a Gaussian location mixture.
\item \emph{(Paths.)}  Let $\tau>0$, let $B$ be a standard Brownian motion on
$[0,\tau]$, and let $\vartheta$ be a jointly measurable process on $[0,\tau]$,
independent of $B$, with $|\vartheta_v|\le K$ for a constant $K$.  With
$\mathsf W$ and $\mathsf P_\vartheta$ the laws on $C([0,\tau])$ of $B$ and of
$Y$, both relative entropies between them are finite, and
\[
\mathrm{KL}(\mathsf W\,\|\,\mathsf P_\vartheta)\le\mathrm{KL}(\mathsf P_\vartheta\,\|\,\mathsf W).
\]
The inequality is strict if the signal does not change over time,
$\vartheta_v=\vartheta_0$ for every $v$, and $\vartheta_0$ is not almost surely
constant.  It is also strict if $K^2\tau<1$ and $\int_0^\tau\vartheta_w\,dw$ is
not almost surely constant.
\end{enumerate}
\end{thmL}

The proof is in Appendix~\ref{app:sharing}.  Part~(ii) follows from
part~(i): seen through finitely many coordinates, the noise is a standard
Gaussian $\mathsf G$ and the output is a Gaussian location mixture
$\mathsf G*\mathsf A$, where $\mathsf A$ is the law of the signal in those
coordinates.  We prove part~(i) with the extension of Caffarelli's
contraction theorem to sources that need not be log-concave
\cite{Valdimarsson2007,ChewiPooladian2023}: the optimal transport map that
pushes $\mathsf G$ to $\mathsf P$ has derivative $\succeq I$, and the
Monge--Amp\`ere equation and Gaussian integration by parts bound the
difference of the two relative entropies below by a non-negative function of
its eigenvalues.  For $n=1$ the argument is elementary
(Remark~\ref{rem:one-dim}).  The second strictness condition in~(ii) comes
from a Gaussian Poincar\'e inequality (Lemma~\ref{lem:gauss-mix-strict}). For the managers, the noise is the price path under $\mathbb Q$ and the
output is the price path under $\Prob$, so the theorem gives $s\le1$.

\begin{corollary}[The ratio $s$ is at most one]\label{cor:s-le-1}
Under partial information, in the fixed or the switching regime,
$s(t,p)\le1$ for all parameters and all $(t,p)\in[0,T)\times(0,1)$.
Equivalently, $\E^{\mathbb Q}_{t,p}\big[\int_t^T\psi(P_u)^2\,du\big]\le
\E_{t,p}\big[\int_t^T\psi(P_u)^2\,du\big]$, and
$\mathrm{KL}(\mathbb Q_{t,p}\|\mathbb P_{t,p})\le\mathrm{KL}(\mathbb P_{t,p}\|\mathbb Q_{t,p})$.
In the fixed regime the inequalities are strict.  In the switching regime
they are strict whenever $\max_j(\mu_j-r)^2(T-t)/\sigma^2<1$.
\end{corollary}

The proof is in Appendix~\ref{app:sharing}.  Measure the log-price from time
$t$ in units of $\sigma$, after removing the risk-free drift:
$Y_v:=\big[\log(S(t+v)/S(t))-(r-\sigma^2/2)v\big]/\sigma$.  Under $\mathbb Q$
the stock earns the risk-free rate, so $Y$ is a Brownian motion: the noise
alone.  Under $\Prob$, $Y$ is the output of a Gaussian channel whose signal
is the Sharpe ratio $(\mu(t+v)-r)/\sigma$ of the current regime, which is
bounded and independent of the noise.  By Proposition~\ref{prop:s}(i),
Theorem~\ref{thm:KL}(ii) is then exactly $s(t,p)\le1$.  In the fixed regime
the signal does not change over time and takes two values, so the first
strictness condition holds.  In the switching regime the integral of the
signal is not constant, because with positive probability the regime stays
in either state until $T$, so the second condition reduces to
$\max_j(\mu_j-r)^2(T-t)/\sigma^2<1$; it holds in the business-cycle market of
Section~\ref{sec:quant}, where $\max_j(\mu_j-r)^2T/\sigma^2=0.5$.

The inequality $s\le1$ does not follow from the representations of the two
relative entropies as integrals of filtering errors
\cite{Duncan1970,KadotaZakaiZiv1971,GuoShamaiVerdu2005,Verdu2010}, because
their integrands cannot be compared time by time: the pointwise inequality
$\E^{\mathbb Q}_{t,p}[\psi(P_u)^2]\le\E_{t,p}[\psi(P_u)^2]$ fails in general
(in the fixed regime with $p^*=0.36$, $p=0.001$ and $\Theta^2(u-t)=100$, the
ratio of the two sides is $1.004$, while $s=0.988$; exact quadrature,
Appendix~\ref{app:numerics}).  So learning never raises the time-$0$ target
$s\bar\rho$ above the full-information target $\bar\rho$, and in the fixed
regime it lowers it strictly.  We now turn to the contract the allocator
chooses.

\subsection{The best sharing contract}\label{sec:best}

Part~(ii) of Theorem~\ref{thm:sharing} makes the allocator's problem
explicit: the allocator chooses each own share $M_{ii}$ in
$[-\bar\theta,\bar\theta]$.  For a manager with $\Delta_i\neq0$ and $(\hat\rho-1)\Delta_i>0$,
let
\begin{equation}\label{eq:m-star}
\nu_i^*:=\frac{a_i-\hat\rho\,b_i}{\hat\rho-1},
\end{equation}
the own share at which $\rho_i(\nu_i^*)=\hat\rho$ (Appendix~\ref{app:sharing}
shows that it exists exactly under this sign condition), and let
\begin{equation}\label{eq:m-opt}
\nu_i^{\mathrm{opt}}:=\begin{cases}
0, & \Delta_i=0,\\[2pt]
\min\{\bar\theta,\max\{-\bar\theta,\,\nu_i^*\}\}, & \Delta_i\neq0,\ (\hat\rho-1)\Delta_i>0,\\[2pt]
\bar\theta, & \Delta_i\neq0,\ (\hat\rho-1)\Delta_i\le0 .
\end{cases}
\end{equation}
A manager with $\Delta_i=0$ is unaffected by her own share
(Proposition~\ref{prop:lever}), so the value $0$ in the first case is a
normalisation; any share in $[-\bar\theta,\bar\theta]$ is equally good.
\begin{thmL}[The best sharing contract]\label{thm:best-sharing}
Let the assumptions of Theorem~\ref{thm:sharing} hold, with $v_R>0$,
and let $\bm c^{\mathrm{opt}}:=\frac{N}{N-1}\bm\nu^{\mathrm{opt}}$.
\begin{enumerate}[label=(\roman*)]
\item \emph{(Optimal contract.)}  The bonus-and-levy contract with
$\bm c=\bm c^{\mathrm{opt}}$ maximises $\Phi$ over $\mathcal C$.
\item \emph{(Only own shares matter.)}  A contract $(M,\bm\delta)\in\mathcal C$
maximises $\Phi$ if and only if $M_{ii}=\nu_i^{\mathrm{opt}}$ for every $i$ with
$\Delta_i\neq0$; the remaining own shares, the off-diagonal entries and
$\bm\delta$ are arbitrary (subject to $(M,\bm\delta)\in\mathcal C$).
\item \emph{(Full recovery.)}  $\Phi(\Pi_\perp\mathrm{diag}(\bm c^{\mathrm{opt}}),0)$ equals the
upper bound \eqref{eq:sharing-bound} if and only if, for every $i$,
either $\rho_i(0)=\hat\rho$, or $\Delta_i\neq0$,
$(\hat\rho-1)\Delta_i>0$ and $|\nu_i^*|\le\bar\theta$.
\item \emph{(Full information.)}  Under full information with a known
constant expected return $\mu\neq r$, with $\mathcal D$ as in
\eqref{eq:rho-full},
\begin{equation}\label{eq:m-star-full}
\hat\rho=1+\frac{\mathcal D}{N},\qquad
(\hat\rho-1)\Delta_i>0\iff\Delta_i\sum_{j}\Delta_j>0,\qquad
\nu_i^*=b_i\Big(\frac{E_i}{\mathcal D}-1\Big).
\end{equation}
The rescaled Nash profiles are exactly the profiles whose holdings valued
forward to $T$, $e^{r(T-t)}\bmpi(t)$, are constant (for $r=0$, the constant
profiles), and the bound \eqref{eq:sharing-bound} is
\begin{equation}\label{eq:gap-closed}
\sup_{\bm k}\Wel\big(0,\bmx;\bmpi^{[\bm k]}\big)-\Wel(0,\bmx;\bmpi^N)
=\frac{(\mu-r)^2T}{2N^2\sigma^2}\sum_{i=1}^N\frac{\big(\mathcal D-E_i\big)^2}{\gamma_i}.
\end{equation}
If $\bmDel\ne0$, no sharing contract attains this bound.  If, moreover,
all the $\Delta_j$ have the same sign, then $\nu_i^{\mathrm{opt}} < 0$ for every $i$ with
$\Delta_i\ne0$, except in the case excluded in Theorem~\ref{thm:sharing}(v).
\item \emph{(Identical weights.)}  Under full information with $\mu\neq r$,
let $\lamM_i=\lamM$ and $\lamV_i=\lamV$ for every $i$, with
$\lamM\neq\lamV$ (the $\gamma_i$ may differ).  Then
$\nu_i^*=-(1-\frac1N)$ for every $i$, which lies outside
$[-\bar\theta,\bar\theta]$, and the optimal bonus-and-levy contract is
the pooling contract $M=-\theta_{\mathrm c}\Pi_\perp$,
\[
\widetilde X_i(T)=X_i(T)-\theta_{\mathrm c}\big(X_i(T)-\bar X(T)\big),
\qquad i=1,\dots,N .
\]
\end{enumerate}
\end{thmL}

The proof is in Appendix~\ref{app:sharing}.

\begin{rem}[An allocator with her own risk aversion]\label{rem:gamma0}
If the allocator weights the variance terms of $\Phi$ by a coefficient
$\gamma_0>0$ of her own instead of $\gamma_i$, then by
Proposition~\ref{prop:value}(d)--(e) and Lemma~\ref{lem:two}(a) her criterion is
a constant plus $\sum_i\big[\bar\rho\,m_R\,\rho_i/\gamma_i-\frac{\gamma_0}{2}v_R\,\rho_i^2/\gamma_i^2\big]$
with $\rho_i:=\rho_i(M_{ii})$, and since $\bar\rho\,m_R=\hat\rho\,v_R$ the $i$-th term is
$\frac{\gamma_0v_R}{2\gamma_i^2}\big[(\hat\rho\gamma_i/\gamma_0)^2-(\rho_i-\hat\rho\gamma_i/\gamma_0)^2\big]$.
This is \eqref{eq:Phi-sharing} with the factor
$\frac1{\gamma_i}$ replaced by $\frac{\gamma_0}{\gamma_i^2}$ and the
common target $\hat\rho$ replaced by the manager-specific target
$\hat\rho\,\gamma_i/\gamma_0$.  Theorems~\ref{thm:sharing}
and~\ref{thm:best-sharing} hold with these replacements, with
Lemma~\ref{lem:oned} applied to each manager's own target, except
Theorem~\ref{thm:sharing}(v) and Theorem~\ref{thm:best-sharing}(iv)--(v),
which use the common target.  In particular, by
Theorem~\ref{thm:sharing}(iv) applied manager by manager, she has an
incentive to intervene, some contract raising her criterion above its value
at the null contract, if and only if some $i$ has $\Delta_i\neq0$ and
$\rho_i(0)\neq\hat\rho\,\gamma_i/\gamma_0$.
\end{rem}

\subsection{What learning changes in the contract}\label{sec:learning-target}

Theorem~\ref{thm:best-sharing} tells the allocator which contract to choose,
and learning enters it only through the target $\hat\rho=s\bar\rho$.  To see
what learning changes, we compare her contract with the one she would choose
for the same managers if there were nothing to learn.

Formulas \eqref{eq:m-star}--\eqref{eq:m-opt} use $\hat\rho$ only as a number,
so for any target $\varkappa\in\R$ we write $\bm\nu^{\mathrm{opt}}(\varkappa)$ for
\eqref{eq:m-opt} with $\hat\rho$ replaced by $\varkappa$.  The allocator aims at
$\hat\rho=s\bar\rho$, so her best own shares are
$\bm\nu^{\mathrm{opt}}=\bm\nu^{\mathrm{opt}}(s\bar\rho)$.  Under full information with a
known constant expected return $\mu\neq r$, $s=1$
(Theorem~\ref{thm:sharing}(i)), so the best own shares are
$\bm\nu^{\mathrm{opt}}(\bar\rho)$ (Theorem~\ref{thm:best-sharing}(iv)), which does not
depend on $\mu$, because $\bar\rho$ depends only on the peer weights.  We call
$\bm\nu^{\mathrm{opt}}(\bar\rho)$ the \emph{full-information contract}: it is the
contract the allocator would choose for the same managers if there were
nothing to learn, or if she ignored learning.  As for the best contract, a
contract in $\mathcal C$ with these own shares exists (Lemma~\ref{lem:box}),
and by Theorem~\ref{thm:sharing}(ii) only the own shares matter.

Learning lowers the target from $\bar\rho$ to $s\bar\rho$.  The reason is that,
seen from time $0$, the Nash trading earns only $s$ times its variance
($m_R=s\,v_R$), so the allocator wants less of it.  By \eqref{eq:value-k}, she
ranks contracts exactly as an allocator with nothing to learn whose risk
aversions are $\gamma_i/s$ instead of $\gamma_i$.

Two things therefore keep a manager away from the allocator's target: her
peer weights, which set $\rho_i(0)$ and $\bar\rho$, and learning, which
multiplies $\bar\rho$ by $s$.

\begin{proposition}[What learning changes]\label{prop:wedges}
Let the assumptions of Theorem~\ref{thm:sharing} hold, with $v_R>0$.
\begin{enumerate}[label=(\roman*)]
\item \emph{(Two parts of the gap.)}  For every $i$, with $E_i$ as in
\eqref{eq:Delta-def} and $\mathcal D$ as in \eqref{eq:rho-full},
\begin{equation}\label{eq:wedges}
\rho_i(0)-\hat\rho=\underbrace{\frac{E_i-\mathcal D}{N}}_{\text{from the peer weights}}
+\underbrace{(1-s)\,\bar\rho}_{\text{from learning}} .
\end{equation}
The first part is the whole gap under full information.  The second is the
same for every manager and vanishes under full information.
\item \emph{(Direction.)}  For every $i$ with $\Delta_i\neq0$,
$\nu_i^{\mathrm{opt}}$ has the sign of $\Delta_i\big(\rho_i(0)-s\bar\rho\big)$,
and $\nu_i^{\mathrm{opt}}=0$ if $\rho_i(0)=s\bar\rho$.  Hence, if $s<1$, the
best contract gives manager $i$ an own share of the opposite sign to the one
the full-information contract gives her if and only if
\begin{equation}\label{eq:flip}
s<\frac{\rho_i(0)}{\bar\rho}<1 .
\end{equation}
In that case a manager with $\Delta_i>0$ moves from pooling
($\nu_i^{\mathrm{opt}}(\bar\rho)<0$) to a bonus ($\nu_i^{\mathrm{opt}}>0$), and a manager
with $\Delta_i<0$ moves from a bonus to pooling.  If all the $\Delta_j$ are
$\le0$, then every $i$ with $\Delta_i\neq0$ has $\nu_i^{\mathrm{opt}}<0$ for every
$s\in(0,1)$.  If all the $\Delta_j$ are $\ge0$, then $\rho_i(0)\le\bar\rho$ for
every $i$, and a manager with $\Delta_i>0$ has $\nu_i^{\mathrm{opt}}<0$ if
$s>\rho_i(0)/\bar\rho$ and $\nu_i^{\mathrm{opt}}>0$ if $s<\rho_i(0)/\bar\rho$.
\item \emph{(Ignoring learning.)}  Let $(M,\bm\delta)\in\mathcal C$ have own
shares $\bm\nu^{\mathrm{opt}}(\bar\rho)$, and let $x_i:=\rho_i(M_{ii})-\rho_i(0)$ and
$z_i:=s\bar\rho-\rho_i(0)$.  Then $\rho_i(M_{ii})$ lies between $\rho_i(0)$ and
$\bar\rho$ for every $i$, and
\[
\Phi(M,\bm\delta)-\Phi(0,0)=\frac{v_R}2\sum_{i=1}^N\frac{x_i\,(2z_i-x_i)}{\gamma_i}.
\]
For every $i$ with $x_i\neq0$, the $i$-th term is positive if
$\rho_i(0)>\bar\rho$; it is negative if $s\bar\rho<\rho_i(0)<\bar\rho$, which is
\eqref{eq:flip}; and if $\rho_i(0)\le s\bar\rho$, it is negative exactly when
$\rho_i(M_{ii})-s\bar\rho>s\bar\rho-\rho_i(0)$.  In particular, if $\bmDel\neq0$
and every $i$ with $\Delta_i\neq0$ satisfies \eqref{eq:flip}, then the
full-information contract is worth less than no contract,
$\Phi(M,\bm\delta)<\Phi(0,0)$, while the best contract is worth more.
\end{enumerate}
\end{proposition}

The proof is in Appendix~\ref{app:sharing}.  Part~(i) splits the distance of
each manager from the target into a part that comes from her peers and a
part that learning adds.  Part~(ii) says when the second part changes the
contract.  Take a manager with $\Delta_i>0$.  Her ratio $\rho_i$ decreases in
her own share (Lemma~\ref{lem:B-alg}(d)), so pooling her ($\nu<0$) raises
$\rho_i$, and with it her risk tolerance $\rho_i/\gamma_i$, while a bonus
($\nu>0$) lowers it.  If $\rho_i(0)<\bar\rho$, the full-information contract
wants more risk from her, and pools her.  Under learning the allocator aims
at the lower target $s\bar\rho$; once $s<\rho_i(0)/\bar\rho$, this target lies
below $\rho_i(0)$, the allocator wants less risk from her, and gives her a
bonus.  For $\Delta_i<0$ everything is the other way round.  If all $\Delta_j\le0$,
both parts of the gap place the target below $\rho_i(0)$, and no reversal
happens.
Part~(iii) shows what a reversal costs an allocator who ignores learning.
For a reversed manager the full-information contract moves $\rho_i$ towards
$\bar\rho$, that is, away from her target $s\bar\rho$, so her term in the value
is negative; if every mismatched manager is reversed, ignoring learning is
worse than doing nothing.

Learning also makes the contract a commitment.  The target $s\bar\rho$ is set
at time $0$, but $s$ moves as the managers learn.

\begin{rem}[Would the allocator keep her contract?]\label{rem:time-consistency}
The allocator commits to her contract at the start of the trading
period.  Suppose that at a later time $t\in(0,T)$, in state
$(\bmX(t),P_t)=(\bmx,p)$, she asked which contract she would choose if
she could start afresh from there, with the managers then playing the
equilibrium of Proposition~\ref{prop:eq-sharing} on $[t,T]$.  By the
normalisation of Section~\ref{sec:criterion}, the answer is given by
Theorems~\ref{thm:sharing} and~\ref{thm:best-sharing} with $R$ replaced by
$R_t$ of \eqref{eq:Rt}, and hence with $\hat\rho$ replaced by
$\hat\rho(t,p):=\bar\rho\,s(t,p)$, with $s(t,p)$ as in \eqref{eq:s-tp}.
The state enters only through $s(t,p)$: wealth does not enter at all,
and $\Var_{t,p}[R_t]$ scales the gain in \eqref{eq:Phi-sharing} without
moving its maximiser.
\begin{enumerate}[label=(\alph*)]
\item \emph{Full information.}  With a known constant expected return
$\mu\neq r$, the computation in the proof of
Theorem~\ref{thm:sharing}(i), applied on $[t,T]$, gives
$\E[R_t]=\Var[R_t]=(\mu-r)^2(T-t)/\sigma^2$, so $s(t,p)=1$ for every
$t<T$.  The full-information contract is therefore optimal from every
later state as well, and the allocator would not change it.
\item \emph{Partial information.}  The number $s(t,P_t)$ moves with time
and with the belief.  Whenever $s(t,P_t)\neq s(0,p_0)$, the target
$\hat\rho(t,P_t)$ differs from the target at time $0$, and then, unless the cap
binds in the same way for both targets, the contract chosen at time $0$ is
not the one she would choose from $(t,P_t)$.  Her own problem inherits the
time-inconsistency of a mean--variance criterion, and the contract of
Theorem~\ref{thm:best-sharing} is a commitment.  We assume that whoever sets
the contract can commit to it, as to a fee schedule fixed in advance;
managers who had agreed the contract among themselves would be tempted to
revise it in the same way.  We do not solve the game without commitment.  An
allocator who re-optimised along the way would make the final payment depend
on the path of $s(t,P_t)$.  That is no longer a sharing contract, and its
analysis would need an equilibrium notion for the allocator as well as for
the managers, which we do not pursue.  Near maturity, by
Proposition~\ref{prop:s}(iii), $s(t,P_t)$ is close to $1$ whenever $|\psi(P_t)|$
is bounded away from $0$, so there her target is close to $\bar\rho$.  Since
$\bm\nu^{\mathrm{opt}}$ depends continuously on the target, the contract chosen at
time~$0$ is revised from such states whenever
$\bm\nu^{\mathrm{opt}}(s(0,p_0)\bar\rho)$ differs from the full-information
contract $\bm\nu^{\mathrm{opt}}(\bar\rho)$: near maturity she would move back
towards the full-information contract.
\end{enumerate}
Section~\ref{sec:q-commit} measures how much keeping the time-$0$ contract
costs in the two markets of Section~\ref{sec:quant}.
\end{rem}

\subsection{What redistribution cannot do}\label{sec:cannot}

\begin{rem}[Limits of sharing contracts]\label{rem:cannot}
\begin{enumerate}[label=(\alph*)]
\item \emph{Shape and wealth.}  By Theorem~\ref{thm:sharing}(iii),
every sharing contract is worth exactly some rescaled Nash profile.  A
contract can rescale each manager's Nash trading, but it cannot change
how the trading depends on time and on the belief, and by
Proposition~\ref{prop:eq-sharing} it never makes holdings depend on
wealth.
\item \emph{Equal weights.}  If $\bmDel=0$, then $\rho_i\equiv1$ for
every $i$ and, by \eqref{eq:Phi-sharing}, every contract is worth
$\Phi(0,0)$.  The within-manager loss of Theorem~\ref{thm:ineff}(ii)(b)
is therefore untouched by redistribution.  This is consistent with (a):
the commitment strategy \eqref{eq:uPC} depends on wealth, and no
sharing contract induces wealth-dependent holdings.
\end{enumerate}
\end{rem}

The rest of this subsection makes these limits quantitative: how far a
capped contract can move each manager, and how large the whole inefficiency
is.

\begin{proposition}[Reach, and what learning adds]\label{prop:reach}
Let the assumptions of Theorem~\ref{thm:sharing} hold, with $v_R>0$.
\begin{enumerate}[label=(\roman*)]
\item \emph{(Reach.)}  For every $(M,\bm\delta)\in\mathcal C$ and every $i$,
\begin{equation}\label{eq:reach}
\big|\rho_i(M_{ii})-\rho_i(0)\big|\le\bar\xi_i:=\frac{\bar\theta\,|\Delta_i|}{N\,b_i\,(b_i-\bar\theta)}
\le\frac{2\,\theta_{\mathrm c}}{N\,(1-\theta_{\mathrm c})} .
\end{equation}
Let $\mathcal V:=\sum_i(\rho_i(0)-\hat\rho)^2/\gamma_i$.  If $\mathcal V>0$,
every $(M,\bm\delta)\in\mathcal C$ recovers at most the fraction
\begin{equation}\label{eq:recovery-bound}
\frac{\Phi(M,\bm\delta)-\Phi(0,0)}{\frac{v_R}{2}\,\mathcal V}
\le2\,\Big(\frac{\sum_i\bar\xi_i^2/\gamma_i}{\mathcal V}\Big)^{1/2}
\end{equation}
of the bound \eqref{eq:sharing-bound}.  If $|\rho_i(0)-\hat\rho|\ge\underline g>0$
for every $i$, the fraction is at most
$4\theta_{\mathrm c}/((1-\theta_{\mathrm c})N\underline g)$; here $\underline g$ may depend on $N$.
\item \emph{(One comparer.)}  Under partial information, let
$\lamM_j=\lamV_j=0$ for every $j\neq i$, and $\Delta_i\neq0$.  Then some
contract has $\Phi(M,\bm\delta)>\Phi(0,0)$ if and only if $s\neq1$.  In
that case the best contracts are those with $M_{ii}=\nu_i^{\mathrm{opt}}$,
and $\nu_i^{\mathrm{opt}}$ has the sign of $\Delta_i(1-s)$.
\end{enumerate}
\end{proposition}

The proofs are in Appendix~\ref{app:sharing}.  A manager's own wealth is
only $1/N$ of the peer average she compares it with, so by \eqref{eq:reach}
no contract moves $\rho_i$ by more than $2\theta_{\mathrm c}/(N(1-\theta_{\mathrm c}))$,
while the gap $\rho_i(0)-\hat\rho$ need not be small.  As the cap approaches
$1$ the bound becomes vacuous, but then positions grow like
$1/(1-\theta_{\mathrm c})$ (for bonus-and-levy contracts,
Lemma~\ref{lem:nondegenerate}(d)).  The rate $1/N$ in the recovery bound
needs the gaps to stay bounded below uniformly in $N$.  This is an
assumption, not a consequence of learning.  By
Proposition~\ref{prop:wedges}(i), the gap has a part $(E_i-\mathcal D)/N$ from the
peer weights, with $E_i=\Delta_i/b_i$, and a part $(1-s)\bar\rho$ from learning,
and for an individual manager the two can offset each other. A sufficient condition, under learning, is
that all $\Delta_j\le0$: then both parts are non-negative, since
$\Delta_i/b_i\ge\Delta_i/(1-\barlamV)\ge\sum_j\Delta_j/(1-\barlamV)$, so every gap
is at least $(1-s)\bar\rho\ge(1-s)(1-\barlamM)$.  Finally, whatever the cap,
$\rho_i(\nu)$ stays on the same side of $1$ as $\rho_i(0)$
(Lemma~\ref{lem:B-alg}(d)), so a manager whose target lies on the other side
of $1$ can never be brought to it.

\emph{What learning creates.}  With equal weights every contract is worth
$\Phi(0,0)$, since $\rho_i\equiv1$; yet $\hat\rho=s$, so by
Theorem~\ref{thm:sharing}(iii) the rescaling of each manager's trading by $s$
gains $\frac{v_R}2(1-s)^2\sum_i1/\gamma_i$, a within-manager loss created by
learning that no sharing contract recovers.  With one comparer, full
information leaves the allocator nothing to do
(Theorem~\ref{thm:sharing}(v)), but with learning a contract on that
manager's own share helps (Proposition~\ref{prop:reach}(ii)); it corrects
the gap $(1-s)\rho_i(0)$ that learning creates, the only thing that
separates her from the target.
This needs $s\neq1$: in the fixed regime $s<1$ always
(Corollary~\ref{cor:s-le-1}), and in the switching regime it is proved for
$\max_j(\mu_j-r)^2(T-t)<\sigma^2$ and found numerically beyond
(Section~\ref{sec:q-market}).

\paragraph{The whole inefficiency.}  The bound \eqref{eq:sharing-bound}
measures the gain from rescaling the Nash trading, not the distance to
$\Wel^{\mathrm{opt}}$, which allows any admissible profile.  That distance
can be computed exactly.  Let
\begin{equation}\label{eq:Z-Lambda}
Z:=\frac{d\mathbb Q}{d\Prob}\Big|_{\F^S_T},\qquad \Lambda:=\Var[Z],
\end{equation}
with $\mathbb Q$ as in \eqref{eq:Q-def}; under full information
$Z=\exp(-\vartheta W(T)-\frac12\vartheta^2T)$ with
$\vartheta=(\mu-r)/\sigma$.  Since the managers trade one stock and observe
its price, every $\F^S_T$-measurable gain of zero cost that is
square-integrable under $\mathbb Q$, with enough integrability under $\Prob$ for
the trading to be admissible, can be produced by trading (Step~4 of the proof of
Proposition~\ref{prop:full-ineff} in Appendix~\ref{app:sharing}), so $\Lambda$ is the largest squared Sharpe ratio
that any trading over $[0,T]$ can attain (the bound
of~\cite{HansenJagannathan1991}).

\begin{proposition}[The whole inefficiency]\label{prop:full-ineff}
Let Assumption~\ref{ass:standing} hold, in the fixed or the switching
regime, or under full information with a known constant expected return
$\mu\neq r$.  Then $s^2v_R<\Lambda<\infty$, and
\begin{equation}\label{eq:full-ineff}
\Wel^{\mathrm{opt}}-\Wel(0,\bmx,p_0;\bmpi^N)
=\underbrace{\frac{v_R}{2}\sum_{i=1}^N\frac{\big(\rho_i(0)-\hat\rho\big)^2}{\gamma_i}}_{\text{rescaling: bound \eqref{eq:sharing-bound}}}
+\underbrace{\frac{\bar\rho^{\,2}}{2}\big(\Lambda-s^2v_R\big)\sum_{i=1}^N\frac1{\gamma_i}}_{\text{beyond rescaling}} .
\end{equation}
The supremum $\Wel^{\mathrm{opt}}$ is attained, and at the optimum manager
$i$'s relative position is
\begin{equation}\label{eq:opt-position}
H_i\big(\bmX(T)\big)=e^{rT}h_i^\top\bmx+\frac{\bar\rho}{\gamma_i}\big(1+\Lambda-Z\big).
\end{equation}
Under full information $\Lambda=e^{\vartheta^2T}-1$, $s=1$ and
$v_R=\vartheta^2T$.
\end{proposition}

The proof is in Appendix~\ref{app:sharing}.  The first term is what
rescaling the Nash trading can gain, the bound \eqref{eq:sharing-bound}.
The second term compares the squared Sharpe ratio $s^2v_R$ of the Nash trading
with the largest one available, $\Lambda$.  It is positive because the Nash
trading does not depend on wealth, while the optimum \eqref{eq:opt-position}
is linear in the state-price density, as in the classical commitment
solution~\cite{ZhouLi2000,LiNg2000}, and because under partial information
the Nash trading has reward-to-risk ratio $s$ instead of $1$.  With $\bmDel=0$,
\eqref{eq:full-ineff} gives Theorem~\ref{thm:ineff}(ii)(b) under full
information and the exact commitment gap under partial information.  At the
optimum every manager has risk tolerance $\bar\rho/\gamma_i$: the target of
full information, $\bar\rho$, not $\hat\rho$.  The second term should not be
read as a loss that the allocator ought to recover.  It is the
precommitment value of a sum of mean--variance criteria, which are not
monotone, and whether a gap to a precommitment optimum is a loss is a
normative choice on which the literature
differs~\cite{BasakChabakauri2010,CuiLiWangZhu2012,Vigna2014}; with $\bmDel=0$
the Nash profile is a planner's equilibrium although the second term is
positive.  We read it as the reach of unrestricted trading under the
managers' own criteria, and no sharing contract reaches it
(Remark~\ref{rem:cannot}(a)).

\section{Numerical illustration}\label{sec:quant}

This section illustrates the results in two calibrated markets.  It shows
the ratio $s$ and how general the inequality $s<1$ is
(Proposition~\ref{prop:s} and Corollary~\ref{cor:s-le-1}), the best contract
in an example, where learning reverses the treatment of a manager
(Proposition~\ref{prop:wedges}), what the contract is worth, which
Proposition~\ref{prop:reach} bounds, and what keeping the time-$0$ contract
costs (Remark~\ref{rem:time-consistency}).The numerical methods are described in Appendix~\ref{app:numerics}.

Each manager's initial wealth is normalised to $1$, and thus 
$\gamma_i$ is absolute risk aversion per unit of initial wealth.  We report
values of $\Phi$ and $\Wel$ in basis points (bp) of a manager's initial
wealth, per manager per year of horizon: a value $V$($\Phi$ or $\Wel$) is reported as
$10^4\,V/(NT)$.  Note that dividing by $T$ is strictly a unit normalization, not an annualization, because variance terms in mean-variance preferences do not scale linearly with $T$.  To give the reported levels a concrete anchor, we write the risk-aversion
vector across managers as $\bm{\gamma} = \bar{\gamma}\,(2,3,4)$ and choose the
positive scale factor $\bar{\gamma}$ in each market so that the average Nash
holding at time $0$ equals initial wealth. As the gain in Theorem~\ref{thm:sharing}
enters through $\sum_i \gamma_i^{-1} (\cdots) = \bar{\gamma}^{-1}\sum_i c_i^{-1}(\cdots)$
(with $c = (2,3,4)$) and scales with $v_R$, for given $s$ all gain levels scale
with $v_R$ and with $1/\bar{\gamma}$. The levels reported in bp are therefore
only as meaningful as the normalisation of $\bar{\gamma}$, whereas the own
shares and the signs of the values do not depend on $\bar{\gamma}$.

Moreover, fixing $\bar{\gamma}$ via the average time-$0$ Nash holding requires the common
trading factor $\phi(0,p_0)$ of~\eqref{eq:phi} to be clearly positive. In the
business cycle, $\phi(0,p_0)$ changes little across horizons ($1.65$, $1.60$,
and $1.57$ for $T=1$, $2$, and $10$). In the fixed regime, however, negative
hedging demand grows with $T$ and offsets the speculative demand
$\psi(p_0)/\sigma^2 = 1.83$, giving $\phi(0,p_0) = 1.53$, $1.27$, $0.67$, and
$-0.001$ for $T=1$, $2$, $5$, and $10$. Because $\phi(0,p_0) \approx 0$ at
$T=10$ in the fixed regime and the position normalisation breaks down there,
we report the ten-year horizon only for the business cycle.

\subsection{Two markets and the ratio $s$}\label{sec:q-market}

We use two markets, with $T=2$.
\begin{itemize}
\item \emph{Business cycle:} $\mu_1=12\%$ and $\mu_2=-4\%$, so that
$\mu_1-r=10\%$ and $\mu_2-r=-6\%$ with $r=2\%$; $\sigma=0.2$, $q_1=0.2$, $q_2=1$
and $p_0=5/6$, the stationary probability.
Expansions last five years on average and recessions one year, close to the
NBER averages of $64$ and $10$ months for 1945--2020 \cite{NBER2023}.  The
prior excess return is $7.3\%$, with Sharpe ratio $0.37$.  The regime is
persistent and the signal is weak, $\Theta=0.8$, the case on which much of
the partial-information literature focuses
\cite{Honda2003,SassHaussmann2004}.
\item \emph{Fixed regime:} the same market without switching, $q_1=q_2=0$
and $p_0=5/6$: the managers learn about a drift that does not change.
\end{itemize}
Table~\ref{tab:markets} reports the moments of $R$ and the risk-aversion
scale.  In both markets $p^*=0.375$.

\begin{table}[t]
\centering
\caption{The two markets, $T=2$.  $\bar\gamma$: scale of risk aversion
($\bm\gamma=\bar\gamma(2,3,4)$) at which the average Nash holding at time $0$
equals initial wealth.  Positions: Nash holdings $\bmpi^N(0,p_0)$ of the
managers of Section~\ref{sec:q-example}, as multiples of initial wealth; they
are the same in both markets because $\bar\gamma$ is chosen so that their
average is $1$, and their ratios do not depend on the market.}
\label{tab:markets}
\small
\begin{tabular}{l cc}
\hline
 & business cycle & fixed regime\\
\hline
$\Theta^2T$ & 1.28 & 1.28\\
$\psi(p_0)$ & 0.073 & 0.073\\
$s(0,p_0)$ & 0.919 & 0.867\\
$v_R$ & 0.274 & 0.285\\
$\bar\gamma$ & 1.13 & 0.90\\
Nash positions & \multicolumn{2}{c}{$(1.39,\,0.99,\,0.63)$ in both markets}\\
\hline
\end{tabular}
\end{table}

\begin{figure}[t]
\centering
\includegraphics[width=0.85\textwidth]{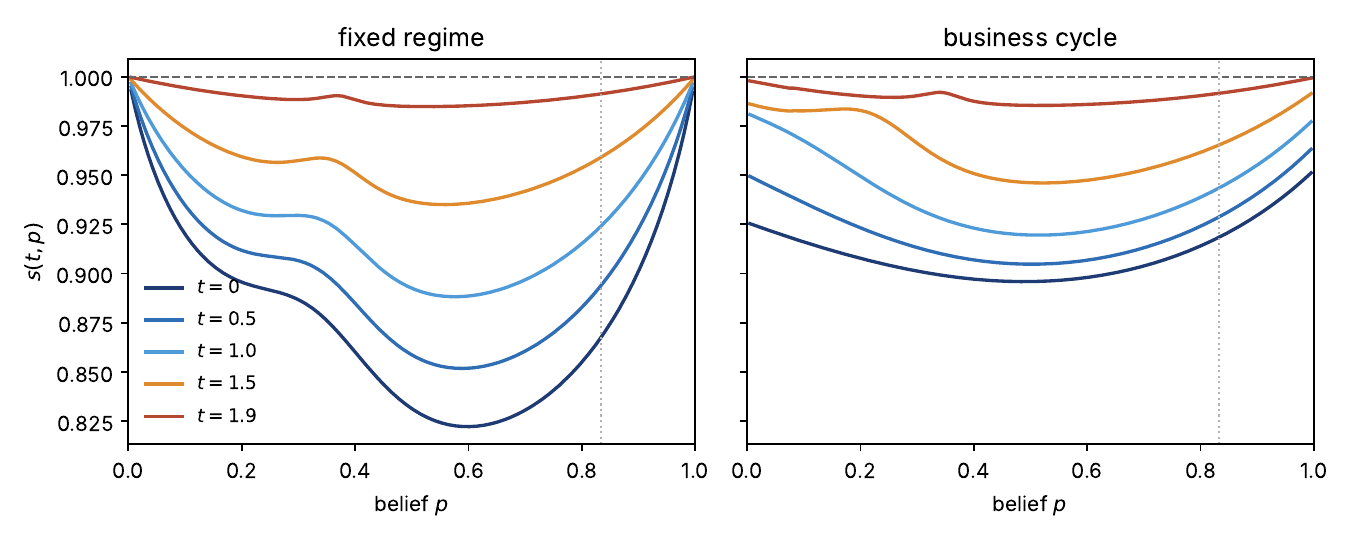}
\caption{The ratio $s(t,p)$ of the Nash trading from a fresh start at
$(t,p)$, for $t=0,0.5,1,1.5,1.9$, in the fixed regime (left) and the
business cycle (right).  The dashed line is the full-information
value $s=1$; the dotted line marks $p_0$.}
\label{fig:s-tp}
\end{figure}

\paragraph{What $s$ is.}  In the business cycle $s=0.919$; learning about a
fixed drift with the same signal gives $s=0.867$.  The moments are computed
by the log-odds solver of Appendix~\ref{app:numerics} and checked against an
exact quadrature formula in the fixed regime and against a Monte Carlo
simulation in both markets.  Figure~\ref{fig:s-tp} shows $s(t,p)$.  It is
below $1$ everywhere.  It is smallest for beliefs near the middle, where the
managers learn most: at $t=0$ its minimum is $0.822$ in the fixed regime and
$0.896$ in the business cycle.  It rises to $1$ as $t\uparrow T$, as
\eqref{eq:s-near-T} predicts.  The local features of the curves are
genuine.  At $p^*$ the leading terms of both moments vanish and the ratio
approaches $1$ at a different rate; this produces the shoulder near
$p\approx0.3$ in the fixed regime and the bump near $p^*$ at $t=1.9$.  In the
business cycle the belief drifts towards its stationary value $5/6$, and at
$t=1.5$ the feature appears at lower beliefs, near $p\approx0.2$, from which
the belief passes near $p^*$ before $T$.

\begin{figure}[t]
\centering
\includegraphics[width=\textwidth]{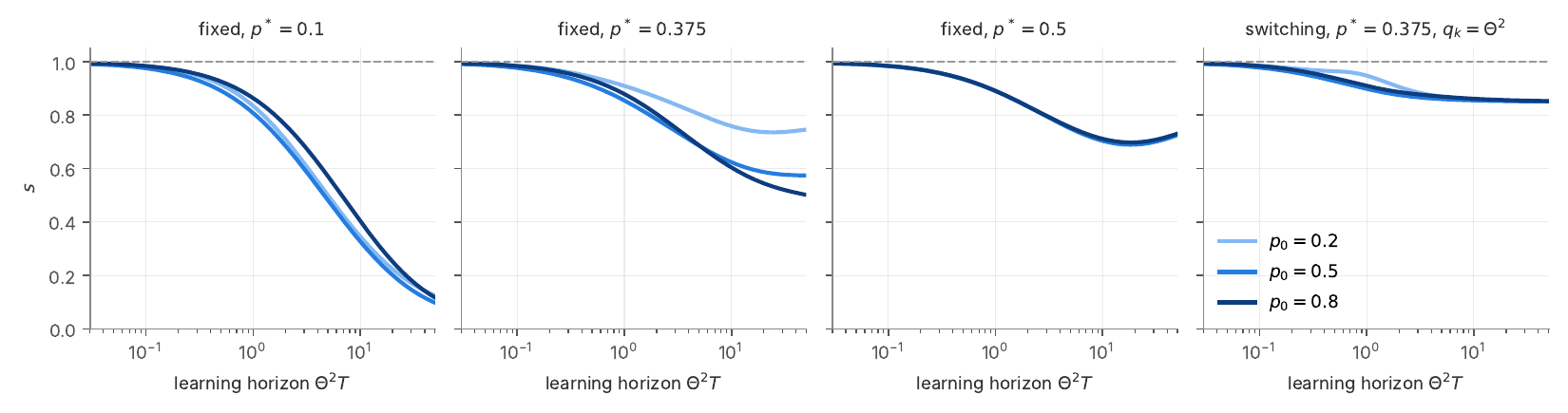}
\caption{$s(0,p_0)$ against the learning horizon $\Theta^2T$, for three
priors $p_0$.  The first three panels are the fixed regime with
$p^*=0.1,\,0.375,\,0.5$; the last is the switching regime with $p^*=0.375$
and $q_1=q_2=\Theta^2$.  The dashed line is the full-information value $1$.
In the third panel the curves for $p_0=0.2$ and $p_0=0.8$ coincide, by
symmetry about $p^*=\frac12$, and the curve for $p_0=0.5$ is within $0.01$ of
them.}
\label{fig:s-sweep}
\end{figure}

\paragraph{How general this is.}  By Proposition~\ref{prop:s}(ii), a sweep
over $(\Theta^2(T-t),p,p^*)$ in the fixed regime, and over
$(\Theta^2(T-t),p,p^*,q_1/\Theta^2,q_2/\Theta^2)$ in the switching regime,
covers every market.  The fixed-regime sweep has $61$ values of
$p^*\in[-1,2]$ and horizons $\Theta^2(T-t)$ from $0.25$ to $100$; the
switching sweep has $525$ combinations of $p^*\in[-0.5,1.5]$ and
$q_1/\Theta^2,q_2/\Theta^2\in\{0.02,0.1,0.5,2,10\}$, with horizons from
$0.25$ to $50$; both use beliefs $p=0.01,\dots,0.99$.  In every case
$s<1$, as Corollary~\ref{cor:s-le-1} requires in the fixed regime and, in
the switching regime, for horizons with $\max_j(\mu_j-r)^2(T-t)<\sigma^2$; for
longer horizons in the switching regime the strict inequality is a
numerical finding on this grid, not a theorem.  The results of
Section~\ref{sec:allocator} use only $s\le1$, which is proved in general,
except where they assume $s<1$ or $s\neq1$ explicitly (the reversal
condition \eqref{eq:flip} and Proposition~\ref{prop:reach}(ii)).  The largest values
of $s$ are $0.998$ in the fixed regime, at the shortest horizon, and
$0.9996$ in the switching regime, at the longest horizon with fast switching
away from a belief near $0$; the smallest are $0.022$ and $0.121$, at the
longest horizons.  Figure~\ref{fig:s-sweep} shows typical shapes:
$s$ first falls as the learning horizon $\Theta^2T$ grows, but need not keep
falling.  Over the sweep, $s$ fails to be monotone in the horizon at $6\%$
of the (case, belief) pairs in the fixed regime and at $47\%$ in the
switching regime.

\subsection{An example: what learning changes}\label{sec:q-example}

Take $N=3$ managers with $\bm\lambda^V=(0.6,0.5,0.3)$,
$\bm\lambda^M=(0.2,0.3,0.4)$, $\bm\gamma=\bar\gamma\,(2,3,4)$ and a cap
$\theta_{\mathrm c}=0.3$, so that $\bar\theta=0.2$.  Then
$\bmDel=(0.4,0.2,-0.1)$: managers~$1$ and~$2$ are paid on their own return
but their risk is judged against their peers, and manager~$3$ the other way
round.  Further, $\bar\rho=1.3125$ and $\bm\rho(0)=(1.167,1.080,0.963)$.  The
full-information contract is $\bm\nu^{\mathrm{opt}}(\bar\rho)=(-0.2,-0.2,0.2)$: it
pools managers~$1$ and~$2$ and gives manager~$3$ the largest bonus the cap
allows.  By \eqref{eq:flip}, learning reverses the treatment of manager $i$
once $s$ falls below $\rho_i(0)/\bar\rho=(0.889,0.823,0.734)$.
Table~\ref{tab:example} reports the allocator's contract and what it is
worth.

\begin{table}[t]
\centering
\caption{The example, cap $\theta_{\mathrm c}=0.3$.  Values in bp of initial
wealth per manager per year of horizon, measured against no contract.
``Full-information contract, used under learning'': the value of
$\bm\nu^{\mathrm{opt}}(\bar\rho)$ in each market.}
\label{tab:example}
\small
\begin{tabular}{l cc}
\hline
 & business cycle & fixed regime\\
\hline
$s(0,p_0)$ & 0.919 & 0.867\\
$\bar\rho-\hat\rho=(1-s)\bar\rho$ & 0.107 & 0.174\\
target $\hat\rho$ & 1.206 & 1.138\\
best own shares $\bm\nu^{\mathrm{opt}}$ & $(-0.151,\,-0.2,\,0.2)$ & $(0.163,\,-0.2,\,0.2)$\\
full-information own shares $\bm\nu^{\mathrm{opt}}(\bar\rho)$ & $(-0.2,\,-0.2,\,0.2)$ & $(-0.2,\,-0.2,\,0.2)$\\
\hline
value of the best contract & 0.70 & 0.46\\
full-information contract, used under learning & 0.67 & $-0.46$\\
\hline
\end{tabular}
\end{table}

\paragraph{The best contract.}  Recall from Section~\ref{sec:learning-target}
that pooling a manager with $\Delta_i>0$ raises her risk tolerance and a bonus
lowers it.  In the
business cycle the target is $\hat\rho=1.206$, above $\rho_1(0)$ and
$\rho_2(0)$, so the best contract pools managers~$1$ and~$2$.  Manager~$3$ has
$\Delta_3<0$, so $\rho_3<1<\hat\rho$ under every contract
(Lemma~\ref{lem:B-alg}(d)), and she receives the largest bonus the cap
allows (the third case of \eqref{eq:m-opt}).  In the fixed regime $s$ is
lower, and so is the target, $\hat\rho=1.138$, which now lies below
$\rho_1(0)=1.167$: the allocator wants less risk from manager~$1$, and gives
her a bonus of $0.163$ instead of pooling her.  Managers~$2$ and~$3$ are
treated as in the business cycle.  Given the managers, the contract depends
on the market \mbox{only through $s$.}

\paragraph{What it is worth.}  The best contract is worth $0.70$ bp in the
business cycle and $0.46$ bp in the fixed regime.  These values are small,
and Proposition~\ref{prop:reach}(i) says why: with the cap $0.3$, the own
shares can move the ratios $\rho_i$ by at most $(0.056,\,0.025,\,0.011)$,
against distances $|\rho_i(0)-\hat\rho|$ to the target of up to $0.24$, so only
manager~$1$ can be brought to the target. Measured against the gain of the best rescaling, the bound
\eqref{eq:sharing-bound}, which is $4.18$ bp in the business cycle and
$2.43$ bp in the fixed regime, the best contract recovers $17\%$ and $19\%$.
Most of the shortfall comes from manager~$3$: since $\Delta_3<0$, $\rho_3$ stays
below $1$ under every contract and cannot reach the target.  The whole
inefficiency of Proposition~\ref{prop:full-ineff} is much larger, $43.1$ and
$45.7$ bp, but its part beyond rescaling ($38.9$ and $43.3$ bp) is out of
reach of every sharing contract and, as discussed after
Proposition~\ref{prop:full-ineff}, it is the precommitment value of the
managers' criteria rather than a loss the allocator ought to recover.

\paragraph{What learning changes.}  In the business cycle $s=0.919$ is above
all three thresholds, so the best contract treats every manager as the
full-information contract does, only with less pooling for manager~$1$; used
under learning, the full-information contract is worth $0.67$ bp, $96\%$ of
the best contract.  In the fixed regime $s=0.867$ is below manager~$1$'s
threshold $0.889$, and only hers: the bonus she receives is the reversal of
Proposition~\ref{prop:wedges}.  The full-information contract still pools
her, which moves $\rho_1$ away from her target, and used under learning it is
worth $-0.46$ bp, less than no contract: by
Proposition~\ref{prop:wedges}(iii) her term is negative, and it outweighs the
other two.  So in this example ignoring learning costs little when no
manager is reversed, and more than the whole gain when one is.

The same reversal appears in the business cycle at a longer horizon: with
$T=10$, $s=0.883$ is below manager~$1$'s threshold $0.889$, the best
contract gives her a small bonus there too, and the full-information contract,
used under learning, is again worth less than no contract ($-0.05$ bp).

\subsection{Would the allocator keep her contract?}\label{sec:q-commit}

By Remark~\ref{rem:time-consistency}, the allocator would revise
her contract from a later state $(t,p)$ whenever the target
$\hat\rho(t,p)=s(t,p)\bar\rho$ changes the best own shares.  We measure what
keeping the time-$0$ contract costs by
\[
\ell(t,p):=\frac{G_{t,p}\big(\bm\nu^{\mathrm{opt}}(t,p)\big)-G_{t,p}\big(\bm\nu^{\mathrm{opt}}(0,p_0)\big)}
{G_{t,p}\big(\bm\nu^{\mathrm{opt}}(t,p)\big)},
\]
where $G_{t,p}(\bm\nu)$ is the gain \eqref{eq:Phi-sharing} of own shares
$\bm\nu$ over the null contract from $(t,p)$, with $\hat\rho(t,p)$ in place
of $\hat\rho$, and $\bm\nu^{\mathrm{opt}}(t,p)$ are the best own shares
\eqref{eq:m-opt} with $\hat\rho(t,p)$ in place of $\hat\rho$; the factor $\Var_{t,p}[R_t]$ cancels.  So $\ell$ is the
fraction of the gain available from $(t,p)$ that the time-$0$ contract
gives up, and $\ell>1$ would mean that keeping it is worse than dropping
the contract altogether.  Table~\ref{tab:commit} reports $s$, the own share
of manager~$1$ and $\ell$ for the example of Section~\ref{sec:q-example}; at
every state in the table the other two own shares are $-0.2$ and $0.2$.

\begin{table}[t]
\centering
\caption{Re-optimised own share of manager~$1$ and the cost $\ell$ of
keeping the time-$0$ contract.  Time-$0$ contract: $(-0.151,-0.2,0.2)$
(business cycle), $(0.163,-0.2,0.2)$ (fixed regime).}
\label{tab:commit}
\small
\begin{tabular}{cc ccc ccc}
\hline
 & & \multicolumn{3}{c}{business cycle} & \multicolumn{3}{c}{fixed regime}\\
$t$ & $p$ & $s(t,p)$ & $\nu_1^{\mathrm{opt}}(t,p)$ & $\ell(t,p)$
 & $s(t,p)$ & $\nu_1^{\mathrm{opt}}(t,p)$ & $\ell(t,p)$\\
\hline
0.5 & 0.2 & 0.923 & $-0.170$ & 0.00 & 0.912 & $-0.122$ & 0.57\\
0.5 & 0.5 & 0.905 & $-0.089$ & 0.06 & 0.859 & $\phantom{-}0.200$ & 0.02\\
0.5 & 0.8 & 0.924 & $-0.173$ & 0.01 & 0.883 & $\phantom{-}0.040$ & 0.11\\
1.0 & 0.2 & 0.949 & $-0.200$ & 0.08 & 0.932 & $-0.200$ & 0.77\\
1.0 & 0.5 & 0.920 & $-0.156$ & 0.00 & 0.893 & $-0.022$ & 0.27\\
1.0 & 0.8 & 0.939 & $-0.200$ & 0.06 & 0.915 & $-0.138$ & 0.61\\
1.5 & 0.2 & 0.983 & $-0.200$ & 0.13 & 0.959 & $-0.200$ & 0.89\\
1.5 & 0.5 & 0.946 & $-0.200$ & 0.08 & 0.937 & $-0.200$ & 0.80\\
1.5 & 0.8 & 0.962 & $-0.200$ & 0.11 & 0.954 & $-0.200$ & 0.88\\
\hline
\end{tabular}
\end{table}

The movement is large in the fixed regime.  There the allocator would, from
most later states, move manager~$1$'s own share from a bonus back to
pooling, towards the full-information contract, and
keeping the time-$0$ contract gives up between $2\%$ and $89\%$ of the gain
available from the state, most of it near maturity, where $s(t,p)$ is close
to $1$.  In the business cycle the time-$0$ contract stays close to the
re-optimised one and gives up at most $13\%$.  In both markets the
allocator would not choose her contract again, which is the
time-inconsistency described in Remark~\ref{rem:time-consistency}(b).  The
cost $\ell$ is relative to the gain still available from $(t,p)$, which
shrinks with $\Var_{t,p}[R_t]$ as $t\uparrow T$, so large values near maturity
are large shares of small amounts.  In the units of Table~\ref{tab:example},
the gain available in the fixed regime from $(t,p)=(1.5,0.5)$ is $0.04$ bp per
manager per year of horizon, against $0.46$ bp at time $0$, and the time-$0$ contract
keeps $0.01$ bp of it; in the business cycle the corresponding numbers are
$0.07$ and $0.07$ bp.

\section{Conclusions}\label{sec:conclusion}

We placed an allocator or a fund of funds above the partial-information portfolio game of HS.
She cannot trade for the managers; she can only share their terminal wealth
through budget-balanced linear contracts.  The HS equilibrium is found inefficient for a allocator through two channels: first is through a peer externality, which exists when a manager weighs the
peer average differently in the mean and variance of her criterion,
and second is through the lack of commitment.  A sharing contract acts on the first exactly where it exists, through the share of manager's own wealth which she keeps
, and it does nothing about the second. Learning enters only
through the ratio $s\le1$, which lowers the target of the contract.

For a fund family or a fund of funds that pays its managers from a fixed
pool, the results say what linear redistribution can do and about its limits.
A rule with linear shares which is fixed in advance changes a manager's risk-taking
only through her own share, and only if peer externality exists for her. Such a rule can only rescale the equilibrium trading, and by at most the
order of the cap divided by the number of managers, and thus the gains are small. The best contract when the managers dont learn is not the same need not be the best when they do learn;  in our calibrated fixed-regime market it is worse
than no rule. The best rule is also a commitment: the allocator would revise
it later in the period, and in the fixed-regime market keeping it gives up a
large share of the (small) gain still available near maturity. It should be noted that even such a simple contract, which does not even use the information about the regime helps the allocator.

For researchers, $s\le1$ is an instance of a general fact about Gaussian
channels (Theorem~\ref{thm:KL}): when the input is bounded and independent of
the noise, the relative entropy of the noise with respect to the output is at
most the reverse one.  The proof uses a contraction theorem from optimal
transport.  We have not found this comparison in the literature on Gaussian
channels \cite{GuoShamaiVerdu2005,Verdu2010}, on Caffarelli's theorem
\cite{ChewiPooladian2023,KimMilman2012}, or on divergences between Gaussian
location mixtures, where Lee and Ma~\cite{LeeMa2026} compare the relative
entropy and the $\chi^2$-divergence with the squared Hellinger distance, not
the two directions of the relative entropy with each other.

Several questions remain open.
\begin{itemize}
\item \emph{A time inconsistent allocator.}  An allocator who wants to revise her
contract along the way would want to make the final payment depend on the path of
$s$.  Such a payment is not a sharing contract anymore, and thus its analysis would need an equilibrium notion for the allocator and for the managers
(Remark~\ref{rem:time-consistency}).
\item \emph{Informed and Non-Linear Contracts?}  Our contracts fix the own
shares at time $0$ and see only terminal wealth.  Shares that depend on the
belief could change each manager's risk-taking state by state. In a case where the allocator knows about the underlying regime when the managers do not, can make the terminal payments depend on it. Can the manager gain more in the first case and the value of information in the second may be of interest. Moreover, any sharing contract cannot reach the part of whole inefficiency that lies beyond re-scaling (Proposition~\ref{prop:full-ineff}). Can non-linear transfers recover a part of it remains open. 

\item \emph{Strict inequality for long horizons.}
Corollary~\ref{cor:s-le-1} proves $s<1$ in the fixed regime and, in the
switching regime, when $\max_j(\mu_j-r)^2(T-t)<\sigma^2$.  For longer horizons
in the switching regime it holds in every case we compute. 
% A dimension-free
% Lipschitz bound for the transport map from $\mathsf G$ to $\mathsf G*\mathsf A$ with
% larger supports would close the gap.
\item Modelling the game as an multi-objective optimisation problem for the allocator can be of interest to see what can be the changes. 
\end{itemize}

\appendix
\section{Proof of Theorem~\ref{thm:ineff}}\label{app:ineff}

\begin{rem}[A uniform equilibrium property]\label{rem:uniform-eq}
The equilibria we use satisfy more than
Definition~\ref{def:equilibrium}.  Step~3 of the proof of
Proposition~\ref{prop:eq-sharing}, applied with the null contract, shows that
there are constants $C,h_0>0$, depending only on the model, such that for every
starting state, every admissible deviation and every
$h<\min\{T-t,h_0\}$,
\[
J_i\big(t,\bmx,p;\bmpi^*\big)-J_i\big(t,\bmx,p;(\bmpi^*_{-i},\pi_i\otimes_{t+h}\pi^*_i)\big)
\ge-C\,h^2 :
\]
the quotient in \eqref{eq:equilibrium} is bounded below by $-Ch$, uniformly
over states and deviations.
\end{rem}

\paragraph{Conventions.}  In this appendix $u$ and $v$ denote running times.  We write $e(v):=e^{r(T-v)}$, so that $e(T)=1$,
$e'(v)=-r\,e(v)$ and, since $r\ge0$, $1\le e(v)\le e^{rT}$ on $[0,T]$.  On
$[0,1]$,
\begin{equation}\label{eq:A-bounds}
|\psi(p)|\le\bar\psi:=\max\{|\mu_1-r|,|\mu_2-r|\},\qquad
0\le\beta(p)\le\Theta/4,\qquad |\eta(p)|\le q_1+q_2 .
\end{equation}
The entries of $f_i$ and $h_i$ are $f_{ii}=1-\lamM_i/N$, $h_{ii}=1-\lamV_i/N$,
$f_{ik}=-\lamM_i/N$ and $h_{ik}=-\lamV_i/N$ for $k\neq i$, and
$\kappa_i=f_{ii}/(\gamma_ih_{ii})$ by \eqref{eq:kappa}.  Over the common
denominator $h_{ii}$,
\begin{equation}\label{eq:A-Ei}
\lamV_i\,\frac{f_{ii}}{h_{ii}}-\lamM_i
=\frac{\lamV_i(1-\lamM_i/N)-\lamM_i(1-\lamV_i/N)}{1-\lamV_i/N}
=\frac{\Delta_i}{1-\lamV_i/N}=E_i .
\end{equation}
Constants called $C$ depend only on the model ($N$, $T$, $r$, $\sigma$,
$\mu_1$, $\mu_2$, $q_1$, $q_2$, the $\gamma_i$, the weights, and, in the
generic game below, the matrices $\widetilde F,\widetilde H$); they never
depend on the starting point, the profile or $h$, and may change from line
to line.

\paragraph{Starting points and facts from~\cite{HuangSun2026}.}  For a
starting point $(t,\bmx,p)\in[0,T)\times\R^N\times(0,1)$, the belief is
the solution of \eqref{eq:belief_dynamics} on $[t,T]$ with $P_t=p$, the
wealth starts at $\bmx$ at time $t$, and $\E$, $\Var$ and $\Cov$ are taken
from this starting point.  We use two facts from~\cite{HuangSun2026}:
\begin{enumerate}[label=(H\arabic*)]
\item \cite[Lemmas~2 and~4]{HuangSun2026} For every
$(t,p)\in[0,T)\times(0,1)$, \eqref{eq:belief_dynamics} has a unique strong
solution on $[t,T]$ with $P_v\in(0,1)$ for all $v$, almost surely, and
$\Wh$ is an $\Filt^S$-Brownian motion.
\item \cite[Lemma~3 and Section~4.2]{HuangSun2026} In both regimes,
$c_i^0\in C^{1,2}([0,T)\times(0,1))$ and $c_i^0$ solves
\eqref{eq:cauchy-c0} there.
\end{enumerate}
Since $c_i^0=\kappa_i\bar c$ with $\kappa_i>0$, (H2) holds for $\bar c$,
with the source term $\psi^2/\sigma^2$ in place of $\kappa_i\psi^2/\sigma^2$.
Huang and Sun also show that $\partial_pc_i^0$ is bounded.  We use only the
weaker fact that the hedging term $\beta\,\partial_p\bar c$ is bounded and
continuous, which the next lemma proves directly.

\begin{lemma}[The hedging term in log-odds]\label{lem:logodds}
Let $p(x):=1/(1+e^{-x})$ be the belief with log-odds $x$, $\hat c(t,x):=\bar c(t,p(x))$ for
$x\in\R$, and $m^*:=\max\{|p^*|,|1-p^*|\}$, where
$p^*:=(r-\mu_2)/(\mu_1-\mu_2)$, so that $\psi(p)=\sigma\Theta(p-p^*)$.  On
$[0,T)\times(0,1)$,
\[
\beta(p)\,\partial_p\bar c(t,p)=\Theta\,\partial_x\hat c\Big(t,\log\frac p{1-p}\Big),
\qquad
\big|\beta\,\partial_p\bar c\big|\le\tfrac12\,\Theta^3m^*(T-t),
\]
and $\beta\,\partial_p\bar c$ is continuous.
\end{lemma}

\begin{proof}
The first identity is the chain rule, since $\frac{dp}{dx}=p(1-p)$ and
$\beta(p)=\Theta p(1-p)$.  Fix $(t,x)$, start the belief at $P_t=p(x)$ and
define $\mathbb Q$ by \eqref{eq:Q-def} over $[t,T]$; $\mathbb Q$ is
equivalent to $\Prob$ because $\psi$ is bounded.  By \eqref{eq:phi},
$\hat c(t,x)=\E^{\mathbb Q}\int_t^Tg(X_u)\,du$, where
$g(x):=\Theta^2(p(x)-p^*)^2=\psi(p(x))^2/\sigma^2$ and $X$ is the log-odds
of the belief.  By (H1) the belief stays in $(0,1)$, so $X$ does not
explode on $[t,T]$, and It\^o's formula (localised at the exit times of
$[1/n,1-1/n]$) and \eqref{eq:P-Q} give, under $\mathbb Q$,
\[
dX_u=a(X_u)\,du+\Theta\,dW^{\mathbb Q}(u),\qquad
a(x):=q_2(1+e^{-x})-q_1(1+e^{x})+\Theta^2\big(p^*-\tfrac12\big)
\]
($q_1=q_2=0$ in the fixed regime).  The drift is smooth and
$a'(x)=-q_2e^{-x}-q_1e^{x}\le0$.  Since $a$ is locally Lipschitz, the
equation has pathwise unique solutions up to explosion; hence, on any
probability space with a Brownian motion $B$, it has a unique strong
solution from every starting point up to explosion, and its law, stopped
at the exit times of $[-n,n]$, is that of $X$ under $\mathbb Q$.  So the
strong solution $X^x$ of $dX=a(X)\,du+\Theta\,dB$ with $X^x_t=x$ does not
explode on $[t,T]$ and $\hat c(t,x)=\E\int_t^Tg(X^x_u)\,du$.

Let $X^y$ be the solution from $y\neq x$, driven by the same $B$.  Let
$\Lambda(z,w):=(a(w)-a(z))/(w-z)$ for $w\neq z$ and $\Lambda(z,z):=a'(z)$;
$\Lambda$ is continuous and $\Lambda\le0$ because $a$ is $C^1$ and
nonincreasing.  Since the noise is additive, $D_u:=X^y_u-X^x_u$ is
continuously differentiable with $D'_u=\Lambda(X^x_u,X^y_u)\,D_u$, so
\[
D_u=(y-x)\exp\Big(\int_t^u\Lambda(X^x_v,X^y_v)\,dv\Big),\qquad
|D_u|\le|y-x| .
\]
Hence $|\hat c(t,y)-\hat c(t,x)|\le\E\int_t^T|g(X^y_u)-g(X^x_u)|\,du\le
(T-t)\sup|g'|\,|y-x|$.  As $y\to x$, $X^y\to X^x$ uniformly on $[t,T]$, so
$D_u/(y-x)\to\exp(\int_t^ua'(X^x_v)dv)\in(0,1]$, and dominated convergence
gives
\[
\partial_x\hat c(t,x)=\E\int_t^Tg'(X^x_u)\exp\Big(\int_t^ua'(X^x_v)\,dv\Big)du .
\]
The equation is time-homogeneous, so the right-hand side equals
\[
\E\int_0^{T-t}g'(Y^x_w)\exp\Big(\int_0^wa'(Y^x_v)\,dv\Big)dw,
\]
where $Y^x$ is the solution started from $x$ at time $0$.  Since $|Y^{x'}-Y^x|\le|x'-x|$, the
integrand is bounded by $\sup|g'|$ and continuous in $x$, and the upper
limit $T-t$ is continuous in $t$, this is continuous in $(t,x)$ by dominated
convergence.  Finally $g'(x)=2\Theta^2(p(x)-p^*)p(x)(1-p(x))$, so
$\sup|g'|\le\frac12\Theta^2m^*$, and $|\beta\,\partial_p\bar c|=\Theta|\partial_x\hat c|\le\frac12\Theta^3m^*(T-t)$.
\end{proof}

\paragraph{Wealth.}  For a profile $\bmpi$ that is admissible on $[t,T]$
(that is, from $(t,\bmx,p)$ its closed-loop wealth equation has a unique
strong solution and the holdings it produces are admissible),
with $\bmpi_u$ the holdings it produces (for a feedback profile, the
closed-loop holdings), \eqref{eq:wealth} is a linear equation with the
unique strong solution
$\bmX(v)=e^{r(v-t)}\bmx+\int_t^ve^{r(v-u)}\bmpi_u\big(\psi(P_u)\,du+\sigma\,
d\Wh(u)\big)$, and $\E|\bmX(v)|^2<\infty$ for every $v$.  By It\^o's product
rule and $e'=-re$, the terms $\mp re\bmX\,dv$ cancel and
\begin{equation}\label{eq:A-disc}
d\big(e(v)\bmX(v)\big)=e(v)\,\bmpi_v\,\big(\psi(P_v)\,dv+\sigma\,d\Wh(v)\big).
\end{equation}

\subsection{The hedging function and a generic game}

\begin{lemma}[The hedging function]\label{lem:cbar}
\begin{enumerate}[label=(\alph*)]
\item $0\le\bar c(v,q)\le\bar\psi^2(T-v)/\sigma^2$ on $[0,T]\times(0,1)$.
\item $\phi$ is bounded and continuous on $[0,T)\times(0,1)$.
\item On $[0,T)\times(0,1)$,
$\partial_v\bar c+\eta\,\partial_p\bar c+\frac{\beta^2}{2}\partial_{pp}\bar c=-\psi\,\phi$.
\item On $[0,T)\times(0,1)$, $\sigma\phi+\beta\,\partial_p\bar c=\psi/\sigma$.
\item For the belief started at $P_t=p$ and every $v\in[t,T)$, almost surely,
\begin{equation}\label{eq:c-rep}
\bar c(v,P_v)=\E\Big[\int_v^T\psi(P_u)\,\phi(u,P_u)\,du\,\Big|\,\F^S_v\Big].
\end{equation}
\end{enumerate}
\end{lemma}

\begin{proof}
(a) The integrand in \eqref{eq:phi} lies in $[0,\bar\psi^2/\sigma^2]$ by
\eqref{eq:A-bounds}; integrate over $[v,T]$.

(b) By \eqref{eq:phi} and \eqref{eq:A-bounds},
$|\phi|\le\bar\psi/\sigma^2+\sup|\beta\,\partial_p\bar c|/\sigma
\le\bar\psi/\sigma^2+\Theta^3m^*T/(2\sigma)$ by Lemma~\ref{lem:logodds}, and
$\phi$ is continuous because $\psi$ is a polynomial and $\beta\,\partial_p\bar c$
is continuous.

(c) Dividing \eqref{eq:cauchy-c0} by $\kappa_i$,
$\partial_v\bar c+(\eta-\beta\psi/\sigma)\partial_p\bar c+\frac{\beta^2}2
\partial_{pp}\bar c+\psi^2/\sigma^2=0$.  Hence the left-hand side of (c) is
\[
\frac{\beta\psi}{\sigma}\,\partial_p\bar c-\frac{\psi^2}{\sigma^2}
=-\psi\Big(\frac{\psi}{\sigma^2}-\frac\beta\sigma\,\partial_p\bar c\Big)=-\psi\,\phi .
\]

(d) Multiply the definition of $\phi$ in \eqref{eq:phi} by $\sigma$.

(e) Fix $\varepsilon\in(0,T-v)$.  By (H1), $P$ is a continuous
semimartingale with values in $(0,1)$, $dP=\eta\,du+\beta\,d\Wh$ and
$d\langle P\rangle_u=\beta(P_u)^2du$; and
$\bar c\in C^{1,2}([v,T-\varepsilon]\times(0,1))$.  It\^o's formula and (c)
give
\[
\bar c(T-\varepsilon,P_{T-\varepsilon})-\bar c(v,P_v)
=-\int_v^{T-\varepsilon}\psi\phi\,du+\int_v^{T-\varepsilon}\beta\,\partial_p\bar c\,d\Wh .
\]
The stochastic integral has a bounded integrand, so its conditional
expectation given $\F^S_v$ is zero.  Taking $\E[\,\cdot\mid\F^S_v]$,
\[
\bar c(v,P_v)=\E\big[\bar c(T-\varepsilon,P_{T-\varepsilon})\mid\F^S_v\big]
+\E\Big[\int_v^{T-\varepsilon}\psi\phi\,du\,\Big|\,\F^S_v\Big].
\]
By (a), the first term lies in $[0,\bar\psi^2\varepsilon/\sigma^2]$.  In the
second, the integrand is bounded by (b), so
$\int_v^{T-\varepsilon}\psi\phi\,du\to\int_v^T\psi\phi\,du$ pathwise, and
$|\int_v^{T-\varepsilon}\psi\phi\,du|\le C(T-v)$.  Along any sequence
$\varepsilon_n\downarrow0$, dominated convergence for conditional
expectations shows that the second term converges almost surely to the
right-hand side of \eqref{eq:c-rep}.
\end{proof}

\paragraph{A game of the same form.}  The proof of
Proposition~\ref{prop:eq-sharing} uses the same argument as the proof of
Theorem~\ref{thm:ineff}, for different weights.  We therefore state the
next four results for a generic game.  Let
$\widetilde F,\widetilde H\in\R^{N\times N}$ have rows
$\tilde f_i^\top,\tilde h_i^\top$, with $\widetilde H$ invertible and
$\tilde h_{ii}>0$ for every $i$, and put
\begin{equation}\label{eq:A-generic}
\begin{gathered}
\tilde\kappa_i:=\frac{\tilde f_{ii}}{\gamma_i\,\tilde h_{ii}},\qquad
\widetilde J_i(t,\bmx,p;\bmpi):=\E\big[\tilde f_i^\top\bmX(T)\big]
-\frac{\gamma_i}{2}\Var\big[\tilde h_i^\top\bmX(T)\big],\\
\tilde\bmpi(v,q):=e(v)^{-1}\widetilde H^{-1}
\begin{pmatrix}\tilde\kappa_1\phi(v,q)\\ \vdots\\ \tilde\kappa_N\phi(v,q)\end{pmatrix}
\quad(v<T),\qquad \tilde\bmpi(T,q):=0 .
\end{gathered}
\end{equation}
For $(\widetilde F,\widetilde H)=(F,H)$, where $F$ is the matrix with rows
$f_i^\top$: $\tilde\kappa_i=\kappa_i$, $\widetilde J_i=J_i$, and
$\tilde\bmpi=\bmpi^N$, because $d_i^0=\kappa_i\phi$ by \eqref{eq:HS-pi} and
$c_i^0=\kappa_i\bar c$.  Appendix~\ref{app:sharing} uses
$(\widetilde F,\widetilde H)=(F(I+M),H(I+M))$.

\begin{lemma}[The reference profile]\label{lem:ref}
$\tilde\bmpi$ is bounded and continuous on $[0,T)\times(0,1)$ and Markov
admissible.  For every $i$ and $(v,q)\in[0,T)\times(0,1)$,
\begin{align}
e(v)\,\tilde h_i^\top\tilde\bmpi(v,q)&=\tilde\kappa_i\,\phi(v,q),\label{eq:uN}\\
\tilde\zeta_i^0(v,q):=e(v)\,\sigma\,\tilde h_i^\top\tilde\bmpi(v,q)
+\beta(q)\,\tilde\kappa_i\,\partial_p\bar c(v,q)&=\frac{\tilde\kappa_i\,\psi(q)}{\sigma}.
\label{eq:zetaN}
\end{align}
\end{lemma}

\begin{proof}
By \eqref{eq:A-generic}, $\widetilde H\,e\tilde\bmpi=(\tilde\kappa_j\phi)_j$; its
$i$-th entry is \eqref{eq:uN}.  $\tilde\bmpi$ is bounded and continuous by
Lemma~\ref{lem:cbar}(b) and $e^{-1}\le1$.  Its holdings depend on $(v,P_v)$
only, so the wealth equation is linear with a unique strong solution, and
bounded holdings are square-integrable; so $\tilde\bmpi$ is Markov
admissible.  Finally, by \eqref{eq:uN} and Lemma~\ref{lem:cbar}(d),
$\tilde\zeta_i^0=\tilde\kappa_i(\sigma\phi+\beta\,\partial_p\bar c)
=\tilde\kappa_i\psi/\sigma$.
\end{proof}

\paragraph{The local criteria.}  For $(v,q)\in[0,T)\times(0,1)$ and a
holding vector $\bmpi\in\R^N$, let $\bm d:=\bmpi-\tilde\bmpi(v,q)$ and
\begin{align}
\tilde\zeta_i(v,q;\bmpi)&:=\tilde\zeta_i^0(v,q)+e(v)\,\sigma\,\tilde h_i^\top\bm d,
\label{eq:zeta-dev}\\
\tilde\ell_i(v,q;\bmpi)&:=e(v)\,\psi(q)\,\tilde f_i^\top\bm d-\frac{\gamma_i}{2}
\Big[\tilde\zeta_i(v,q;\bmpi)^2-\tilde\zeta_i^0(v,q)^2\Big].\label{eq:ell-def}
\end{align}
For $(\widetilde F,\widetilde H)=(F,H)$ we drop the tildes and write
$\zeta_i^N,\zeta_i,\ell_i$.  Both functions are continuous in
$(v,q,\bmpi)$, do not involve wealth, and $\tilde\ell_i=0$ at $\bm d=0$.
$\tilde\zeta_i$ is the volatility of manager $i$'s conditional mean, and
$\tilde\ell_i$ the rate at which her criterion changes, when the managers
hold $\bmpi$ for a short time (Lemma~\ref{lem:short-dev}).

\begin{lemma}[The algebra of the local criteria]\label{lem:ell}
\begin{enumerate}[label=(\alph*)]
\item For every $(v,q)$ and $\bmpi$, with $\bm d=\bmpi-\tilde\bmpi(v,q)$,
\begin{equation}\label{eq:ell-form}
\tilde\ell_i(v,q;\bmpi)=e\,\psi(q)\Big[\tilde f_i-\frac{\tilde f_{ii}}{\tilde h_{ii}}\,
\tilde h_i\Big]^\top\bm d-\frac{\gamma_i}{2}\,e^2\sigma^2\big(\tilde h_i^\top\bm d\big)^2 .
\end{equation}
\item For $(\widetilde F,\widetilde H)=(F,H)$,
\begin{equation}\label{eq:B-form}
\sum_{i=1}^N\ell_i(v,q;\bmpi)=\bm g(v,q)^\top\bm d
-\frac12\,\bm d^\top\Sigma(v)\,\bm d,
\qquad
\Sigma(v):=e(v)^2\sigma^2H^\top D_\gamma H,
\end{equation}
where $D_\gamma:=\mathrm{diag}(\gamma_1,\dots,\gamma_N)$ and
$g_k(v,q)=e(v)\,\frac{\psi(q)}{N}\sum_{i\neq k}E_i$.  $\Sigma(v)$ is
symmetric, and $\bm d^\top\Sigma(v)\bm d\ge2c\,|\bm d|^2$ with
$c:=\frac{\sigma^2}{2}\min_i\gamma_i\,\lambda_{\min}(H^\top H)>0$.
\end{enumerate}
\end{lemma}

\begin{proof}
(a) Write $w_i:=\tilde h_i^\top\bm d$.  By \eqref{eq:zeta-dev},
$\tilde\zeta_i^2-(\tilde\zeta_i^0)^2=2\tilde\zeta_i^0\,e\sigma w_i+e^2\sigma^2w_i^2$.
By \eqref{eq:zetaN} and \eqref{eq:A-generic},
$\gamma_i\tilde\zeta_i^0\sigma=\gamma_i\tilde\kappa_i\psi=\psi\,\tilde f_{ii}/\tilde h_{ii}$.
Hence $\frac{\gamma_i}2\big(\tilde\zeta_i^2-(\tilde\zeta_i^0)^2\big)
=e\psi\,\frac{\tilde f_{ii}}{\tilde h_{ii}}\,w_i+\frac{\gamma_i}2e^2\sigma^2w_i^2$,
and substituting in \eqref{eq:ell-def} gives \eqref{eq:ell-form}.

(b) Sum \eqref{eq:ell-form} over $i$.  The quadratic part is
$-\frac12e^2\sigma^2\sum_i\gamma_i(h_i^\top\bm d)^2=-\frac12\bm d^\top
\Sigma\bm d$, because $\sum_i\gamma_ih_ih_i^\top=H^\top D_\gamma H$.  The
linear part has $k$-th coefficient
$e\psi\sum_i\big[f_{ik}-\frac{f_{ii}}{h_{ii}}h_{ik}\big]$.  For $i=k$ the
bracket is $f_{kk}-f_{kk}=0$.  For $i\neq k$ it is
$-\frac{\lamM_i}{N}+\frac{f_{ii}}{h_{ii}}\frac{\lamV_i}{N}=\frac1N\big(
\lamV_i\frac{f_{ii}}{h_{ii}}-\lamM_i\big)=\frac{E_i}{N}$ by \eqref{eq:A-Ei}.  So
the coefficient is $g_k$.  Finally, $\Sigma$ is symmetric and, using $e\ge1$,
$\bm d^\top\Sigma\bm d=e^2\sigma^2\sum_i\gamma_i(h_i^\top\bm d)^2\ge
\sigma^2\min_i\gamma_i\,|H\bm d|^2\ge\sigma^2\min_i\gamma_i\,
\lambda_{\min}(H^\top H)\,|\bm d|^2$, where $\lambda_{\min}(H^\top H)>0$
because $H$ is invertible.
\end{proof}

\subsection{Short deviations}

\begin{lemma}[Short deviations]\label{lem:short-dev}
Fix $(t,\bmx,p)\in[0,T)\times\R^N\times(0,1)$, $h\in(0,T-t)$ and an
admissible deviation $\bmpi$ from $\tilde\bmpi$ at $(t,\bmx,p)$
(Definition~\ref{def:adm-dev}), and let $\bmpi^h:=\bmpi\otimes_{t+h}\tilde\bmpi$.
Let $\bmpi_v$, $v\in[t,t+h)$, be the holdings that $\bmpi^h$ produces from
$(t,\bmx,p)$ (for a feedback, the closed-loop holdings), and let
$\bm d_v:=\bmpi_v-\tilde\bmpi(v,P_v)$ for $v\in[t,t+h)$ and
\[
\mathcal E_h:=\E\int_t^{t+h}|\bm d_v|^2\,dv .
\]
Then $\mathcal E_h<\infty$ and, for every $i$,
\begin{equation}\label{eq:short-dev}
\widetilde J_i(t,\bmx,p;\bmpi^h)-\widetilde J_i(t,\bmx,p;\tilde\bmpi)
=\E\int_t^{t+h}\tilde\ell_i(v,P_v;\bmpi_v)\,dv-\frac{\gamma_i}{2}\big(
\Var \mathfrak a_i+2\Cov(\mathfrak a_i,\mathfrak b_i)\big),
\end{equation}
where
\[
\mathfrak a_i:=\int_t^{t+h}e(v)\,\psi(P_v)\,\tilde h_i^\top\bm d_v\,dv,\qquad
\mathfrak b_i:=\int_t^{t+h}\tilde\zeta_i(v,P_v;\bmpi_v)\,d\Wh(v).
\]
Moreover $\Var \mathfrak a_i\ge0$ and
\begin{equation}\label{eq:cov-bound}
\E \mathfrak a_i^2\le Ch\,\mathcal E_h,\qquad\E \mathfrak b_i^2\le C(h+\mathcal E_h),\qquad
|\Cov(\mathfrak a_i,\mathfrak b_i)|\le C\big(\sqrt h\,\mathcal E_h+h\sqrt{\mathcal E_h}\big).
\end{equation}
\end{lemma}

\begin{proof}
\emph{Step 0: the processes.}  The belief solves \eqref{eq:belief_dynamics},
which does not involve the holdings, so $P$, $\Wh$ and $\Filt^S$ are the
same under $\bmpi^h$ and under $\tilde\bmpi$.  Since $\bmpi$ is an admissible
deviation from $\tilde\bmpi$ at $(t,\bmx,p)$, the closed-loop wealth equation of
$\bmpi^h$ has from $(t,\bmx,p)$ a unique strong solution and its holdings are
admissible; this is a property of $\bmpi^h$ itself, not of $\bmpi$ in another
profile.  So $\E\int_t^{t+h}|\bmpi_v|^2dv<\infty$, and since $\tilde\bmpi$ is
bounded (Lemma~\ref{lem:ref}),
$\mathcal E_h\le2\E\int_t^{t+h}|\bmpi_v|^2dv+2h\sup|\tilde\bmpi|^2<\infty$.  Let $\bmX$ and $\bmX^0$ be the wealths under $\bmpi^h$ and
$\tilde\bmpi$, both started at $\bmx$ at time $t$; both are square-integrable.

\emph{Step 1: splitting at $t+h$.}  Integrating \eqref{eq:A-disc}, with
$e(T)=1$,
\[
\bmX(T)=e(t+h)\bmX(t+h)+\bm G,\qquad
\bm G:=\int_{t+h}^Te\,\tilde\bmpi(u,P_u)\big(\psi\,du+\sigma\,d\Wh\big),
\]
\[
e(t+h)\bmX(t+h)=e(t)\bmx+\int_t^{t+h}e\,\bmpi_v\big(\psi\,dv+\sigma\,d\Wh\big),
\]
and the same with $(\bmX^0,\tilde\bmpi)$ in place of $(\bmX,\bmpi)$.  The
vector $\bm G$ is the same under both profiles, since both use
$\tilde\bmpi$ after $t+h$.

\emph{Step 2: the mean.}  By Step~1,
$\tilde f_i^\top\bmX(T)-\tilde f_i^\top\bmX^0(T)=\int_t^{t+h}e\psi\,\tilde f_i^\top
\bm d_v\,dv+\int_t^{t+h}e\sigma\,\tilde f_i^\top\bm d_v\,d\Wh(v)$.  The
stochastic integral has a square-integrable integrand
($\E\int(e\sigma\tilde f_i^\top\bm d)^2\le C\mathcal E_h$), so it has mean
zero; the first integral is integrable by the Cauchy--Schwarz inequality.
Hence
\[
\E\big[\tilde f_i^\top\bmX(T)\big]-\E\big[\tilde f_i^\top\bmX^0(T)\big]
=\E\int_t^{t+h}e\,\psi\,\tilde f_i^\top\bm d_v\,dv .
\]

\emph{Step 3: conditioning at $t+h$.}  Let $\mathcal G:=\F^S_{t+h}$ and
$G_i:=\tilde h_i^\top\bm G$.  By \eqref{eq:uN},
$G_i=\tilde\kappa_i\int_{t+h}^T\phi\,(\psi\,du+\sigma\,d\Wh)$.  The
stochastic integral has zero conditional mean given $\mathcal G$ ($\phi$ is
bounded), and by \eqref{eq:c-rep}
$\E[G_i\mid\mathcal G]=\tilde\kappa_i\,\bar c(t+h,P_{t+h})$.  Since
$e(t+h)\tilde h_i^\top\bmX(t+h)$ is $\mathcal G$-measurable and square-integrable,
\begin{gather*}
\E\big[\tilde h_i^\top\bmX(T)\mid\mathcal G\big]=\Xi_i:=e(t+h)\tilde h_i^\top\bmX(t+h)
+\tilde\kappa_i\bar c(t+h,P_{t+h}),\\
\Var\big(\tilde h_i^\top\bmX(T)\mid\mathcal G\big)=\Var(G_i\mid\mathcal G),
\end{gather*}
and the same with $\bmX^0$, giving $\Xi_i^0$.  The conditional variance
$\Var(G_i\mid\mathcal G)$ is the same random variable under both profiles.
By the law of total variance,
\begin{equation}\label{eq:var-diff}
\Var\big[\tilde h_i^\top\bmX(T)\big]-\Var\big[\tilde h_i^\top\bmX^0(T)\big]
=\Var(\Xi_i)-\Var(\Xi_i^0).
\end{equation}

\emph{Step 4: the dynamics of $\Xi_i$.}  For $v\in[t,t+h]$ let
$\Xi_i(v):=e(v)\tilde h_i^\top\bmX(v)+\tilde\kappa_i\bar c(v,P_v)$, so that
$\Xi_i(t+h)=\Xi_i$ and $\Xi_i(t)=e(t)\tilde h_i^\top\bmx+\tilde\kappa_i\bar c(t,p)$
is a constant.  Since $t+h<T$, $\bar c\in C^{1,2}([t,t+h]\times(0,1))$; by
\eqref{eq:A-disc}, It\^o's formula and Lemma~\ref{lem:cbar}(c),
\[
d\Xi_i(v)=\big[e\psi\,\tilde h_i^\top\bmpi_v-\tilde\kappa_i\,\psi\phi\big]dv
+\big[e\sigma\,\tilde h_i^\top\bmpi_v+\beta\,\tilde\kappa_i\,\partial_p\bar c\big]d\Wh(v).
\]
By \eqref{eq:uN}, $\tilde\kappa_i\psi\phi=e\psi\,\tilde h_i^\top\tilde\bmpi$, so the
drift is $e\psi\,\tilde h_i^\top\bm d_v$.  By \eqref{eq:zetaN}, the
volatility is $\tilde\zeta_i^0+e\sigma\tilde h_i^\top\bm d_v=
\tilde\zeta_i(v,P_v;\bmpi_v)$.  Hence $\Xi_i=\Xi_i(t)+\mathfrak a_i+\mathfrak b_i$.  Under
$\tilde\bmpi$, $\bm d\equiv0$ and $\Xi_i^0=\Xi_i(t)+\mathfrak b_i^0$ with
$\mathfrak b_i^0:=\int_t^{t+h}\tilde\zeta_i^0(v,P_v)\,d\Wh(v)$.

\emph{Step 5: the variances.}  By \eqref{eq:zeta-dev},
$\tilde\zeta_i^2\le2(\tilde\zeta_i^0)^2+2e^2\sigma^2|\tilde h_i|^2|\bm d|^2$,
so $\E\int_t^{t+h}\tilde\zeta_i^2dv\le C(h+\mathcal E_h)<\infty$; by the It\^o
isometry, $\E \mathfrak b_i=0$ and $\E \mathfrak b_i^2=\E\int_t^{t+h}\tilde\zeta_i^2dv\le
C(h+\mathcal E_h)$.  Likewise $\E \mathfrak b_i^0=0$ and
$\E(\mathfrak b_i^0)^2=\E\int_t^{t+h}(\tilde\zeta_i^0)^2dv$.  By the Cauchy--Schwarz
inequality in time and \eqref{eq:A-bounds},
$\mathfrak a_i^2\le h\int_t^{t+h}e^2\psi^2|\tilde h_i|^2|\bm d_v|^2dv$, so
$\E \mathfrak a_i^2\le Ch\,\mathcal E_h$.  Constants do not affect variances, and
$\E \mathfrak b_i=0$, so
\[
\Var(\Xi_i)=\Var \mathfrak a_i+\E \mathfrak b_i^2+2\Cov(\mathfrak a_i,\mathfrak b_i),\qquad\Var(\Xi_i^0)=\E(\mathfrak b_i^0)^2,
\]
and
\[
\Var(\Xi_i)-\Var(\Xi_i^0)=\E\int_t^{t+h}\big(\tilde\zeta_i^2-(\tilde\zeta_i^0)^2\big)dv
+\Var \mathfrak a_i+2\Cov(\mathfrak a_i,\mathfrak b_i).
\]

\emph{Step 6: conclusion.}  By the definition of $\widetilde J_i$, Step~2,
\eqref{eq:var-diff} and Step~5,
\[
\widetilde J_i(\bmpi^h)-\widetilde J_i(\tilde\bmpi)=\E\int_t^{t+h}\Big[e\psi\,
\tilde f_i^\top\bm d_v-\frac{\gamma_i}{2}\big(\tilde\zeta_i^2-(\tilde\zeta_i^0)^2\big)
\Big]dv-\frac{\gamma_i}{2}\big(\Var \mathfrak a_i+2\Cov(\mathfrak a_i,\mathfrak b_i)\big),
\]
and the integrand is $\tilde\ell_i(v,P_v;\bmpi_v)$ by \eqref{eq:ell-def}.
This is \eqref{eq:short-dev}.  The first two bounds in \eqref{eq:cov-bound}
were shown in Step~5, and by the Cauchy--Schwarz inequality
$|\Cov(\mathfrak a_i,\mathfrak b_i)|\le(\E \mathfrak a_i^2)^{1/2}(\E \mathfrak b_i^2)^{1/2}\le C\sqrt{h\,\mathcal E_h}\,
(\sqrt h+\sqrt{\mathcal E_h})$, which is the third.
\end{proof}

\begin{corollary}[Short deviations with continuous holdings]\label{cor:short-dev}
In Lemma~\ref{lem:short-dev}, let the admissible deviation $\bmpi$ be
given by a bounded continuous function $\bm\xi(v,\bm y,q)$.  Then, as $h\downarrow0$,
\begin{equation}\label{eq:cont-dev}
\widetilde J_i(t,\bmx,p;\bmpi^h)-\widetilde J_i(t,\bmx,p;\tilde\bmpi)
=h\,\tilde\ell_i\big(t,p;\bm\xi(t,\bmx,p)\big)+o(h).
\end{equation}
For a constant profile $\bar{\bmpi}$, the difference
$\sum_i[\widetilde J_i(t,\bmx,p;\bar{\bmpi}\otimes_{t+h}\tilde\bmpi)-\widetilde J_i(t,\bmx,p;\tilde\bmpi)]$
is, for every $h$, the same for every $\bmx$, and divided by $h$ it converges
to $\sum_i\tilde\ell_i(t,p;\bar{\bmpi})$.  In particular, for
$(\widetilde F,\widetilde H)=(F,H)$ the limit \eqref{eq:local-gain} exists and,
with $\bm d:=\bar{\bmpi}-\bmpi^N(t,p)$,
\begin{equation}\label{eq:B-explicit}
\mathcal B_{t,p}(\bar{\bmpi})=\sum_{i=1}^N\ell_i(t,p;\bar{\bmpi})
=\bm g(t,p)^\top\bm d-\frac12\,\bm d^\top\Sigma(t)\,\bm d .
\end{equation}
\end{corollary}

\begin{proof}
\emph{The error terms.}  $\bm\xi$ and $\tilde\bmpi$ are bounded, so
$|\bm d_v|\le C$ and $\mathcal E_h\le Ch$.  By \eqref{eq:cov-bound},
$0\le\Var \mathfrak a_i\le\E \mathfrak a_i^2\le Ch^2$ and $|\Cov(\mathfrak a_i,\mathfrak b_i)|\le Ch^{3/2}$; both are
$o(h)$.

\emph{The main term.}  Let $L_v:=\tilde\ell_i\big(v,P_v;\bm\xi(v,\bmX(v),P_v)\big)$.
By \eqref{eq:ell-def}, $|L_v|\le C$, since $\bm d$, $e$, $\psi$ and
$\tilde\zeta_i^0$ are bounded.  For almost every $\omega$ the paths of $\bmX$
and $P$ are continuous, so $(v,\bmX(v),P_v)\to(t,\bmx,p)$ as $v\downarrow t$,
and, since $\bm\xi$ and $\tilde\ell_i$ are continuous,
$L_v\to L^*:=\tilde\ell_i(t,p;\bm\xi(t,\bmx,p))$.  Hence
$\frac1h\int_t^{t+h}L_v\,dv\to L^*$ almost surely, and this average is
bounded by $C$.  By dominated convergence (along any sequence
$h_n\downarrow0$), $\E\int_t^{t+h}L_v\,dv=hL^*+o(h)$.  With
\eqref{eq:short-dev}, this is \eqref{eq:cont-dev}.

\emph{Constant profiles.}  A constant profile $\bar{\bmpi}$ is bounded and
continuous, and, since $\tilde\bmpi$ is bounded and does not depend on wealth,
it is an admissible deviation from $\tilde\bmpi$ at every state
(Remark~\ref{rem:adm-dev}(b)).  Its holdings do not depend on wealth,
so $\bm d_v=\bar{\bmpi}-\tilde\bmpi(v,P_v)$, $\tilde\ell_i(v,P_v;\bar{\bmpi})$, $\mathfrak a_i$
and $\mathfrak b_i$ are functionals of the paths of $P$ and $\Wh$ alone, whose law
depends only on $(t,p)$.  By \eqref{eq:short-dev}, the difference is
therefore the same for every $\bmx$.  Summing \eqref{eq:cont-dev} over $i$,
dividing by $h$ and letting $h\downarrow0$, the limit exists and equals
$\sum_i\tilde\ell_i(t,p;\bar{\bmpi})$.  For $(\widetilde F,\widetilde H)=(F,H)$,
Lemma~\ref{lem:ell}(b) gives the second equality in \eqref{eq:B-explicit}.
\end{proof}

\paragraph{Full information.}  If the expected return is a known constant
$\mu$, there is no belief, $\Wh=W$, $\psi\equiv\mu-r$, $\beta\equiv0$,
$\bar c(v)=(\mu-r)^2(T-v)/\sigma^2$ and $\phi\equiv(\mu-r)/\sigma^2$.
Lemma~\ref{lem:cbar} then holds by direct computation:
$\bar c'(v)=-(\mu-r)^2/\sigma^2=-\psi\phi$, $\sigma\phi=\psi/\sigma$, and
$\bar c(v)=\int_v^T\psi\phi\,du$.  Lemmas~\ref{lem:ref}--\ref{lem:short-dev}
and Corollary~\ref{cor:short-dev} hold with the same proofs, with $(v,q)$
replaced by $v$, and $\tilde\bmpi=\bmpi^N$ is \eqref{eq:HS-full} when
$(\widetilde F,\widetilde H)=(F,H)$.

\subsection{Proof of Theorem~\ref{thm:ineff}}

Throughout, $(\widetilde F,\widetilde H)=(F,H)$, so $\tilde\bmpi=\bmpi^N$ and
$\widetilde J_i=J_i$.

\paragraph{Part (i)(a).}  By Corollary~\ref{cor:short-dev}, the limit
\eqref{eq:local-gain} exists at every state, and
$\bar{\bmpi}\mapsto\mathcal B_{t,p}(\bar{\bmpi})$ is the quadratic
\eqref{eq:B-explicit} in $\bm d=\bar{\bmpi}-\bmpi^N(t,p)$, concave by
Lemma~\ref{lem:ell}(b).  Its gradient in $\bar{\bmpi}$ equals its gradient in
$\bm d$, which is $\bm g(t,p)-\Sigma(t)\bm d$ since $\Sigma$ is
symmetric.  At $\bm d=0$ this is $\bm g(t,p)$, whose entries are
\eqref{eq:A4-grad} by Lemma~\ref{lem:ell}(b).  If $\bmDel=0$, every $E_i=0$
and $\bm g=0$.  Conversely, let $\psi(p)\neq0$ and $\bm g(t,p)=0$.  Since
$e(t)\psi(p)\neq0$, $\sum_{i\neq k}E_i=0$ for every $k$; with
$S_E:=\sum_iE_i$ this says $E_k=S_E$ for every $k$.  Summing over $k$ gives
$S_E=NS_E$, so $S_E=0$ because $N\ge2$; hence every $E_k=0$, and every
$\Delta_k=E_k(1-\lamV_k/N)=0$.

\paragraph{Part (i)(b).}  Let $\bmDel\neq0$ and let $(t,\bmx,p)$ be a state
with $\psi(p)\neq0$.  By (a), $\bm g:=\bm g(t,p)\neq0$, and
$\bm g^\top\Sigma(t)\bm g>0$.  Choose
\[
0<\epsilon<\frac{2|\bm g|^2}{\bm g^\top\Sigma(t)\bm g},\qquad
\bar{\bmpi}:=\bmpi^N(t,p)+\epsilon\,\bm g .
\]
By \eqref{eq:B-explicit} with $\bm d=\epsilon\bm g$,
\[
\mathcal B_{t,p}(\bar{\bmpi})=\epsilon|\bm g|^2-\frac{\epsilon^2}{2}\,\bm g^\top
\Sigma(t)\bm g=\epsilon\Big(|\bm g|^2-\frac\epsilon2\,\bm g^\top\Sigma(t)\bm g\Big)>0 .
\]
By the definition of the limit, there is $h_0>0$ such that for
$h\in(0,h_0)$
\[
\frac{\Wel(t,\bmx,p;\bar{\bmpi}\otimes_{t+h}\bmpi^N)-\Wel(t,\bmx,p;\bmpi^N)}{h}
>\frac12\,\mathcal B_{t,p}(\bar{\bmpi})>0,
\]
so holding $\bar{\bmpi}$ on $[t,t+h)$ and returning to $\bmpi^N$ strictly
raises $\Wel$.  For the constant profile $\bar{\bmpi}$, an admissible deviation from
$\bmpi^N$ at $(t,\bmx,p)$, the quotient
in \eqref{eq:planner-eq} with $\bmpi^P=\bmpi^N$ converges to
$-\mathcal B_{t,p}(\bar{\bmpi})<0$; so \eqref{eq:planner-eq} fails, and
$\bmpi^N$ is not a planner's equilibrium.

\paragraph{The consequence for $\Wel^{\mathrm{opt}}$.}  Let $\bmDel\neq0$ and $\psi(p_0)\neq0$.  Apply (b)
at the state $(0,\bmx,p_0)$ and fix $h\in(0,h_0)$.  The profile
$\bmpi:=\bar{\bmpi}\otimes_h\bmpi^N$ is given by the Borel function
$(v,\bm y,q)\mapsto\bar{\bmpi}\one_{\{v<h\}}+\bmpi^N(v,q)\one_{\{v\ge h\}}$; its
holdings do not depend on wealth and are bounded, so it is Markov
admissible.  By (b), $\Wel(0,\bmx,p_0;\bmpi)>\Wel(0,\bmx,p_0;\bmpi^N)$, and
since $\bmpi$ is admissible, $\Wel^{\mathrm{opt}}\ge\Wel(0,\bmx,p_0;\bmpi)>
\Wel(0,\bmx,p_0;\bmpi^N)$.

\paragraph{Part (i) under full information.}  By the full-information
paragraph above, the proofs of (a), (b) and of the consequence for $\Wel^{\mathrm{opt}}$ apply word for word with $\psi(p)$
replaced by $\mu-r$; the conditions $\psi(p)\neq0$ and $\psi(p_0)\neq0$
become $\mu\neq r$.

\paragraph{Part (ii)(a).}  Let $\bmDel=0$.  Then every $E_i=0$, so
$\bm g\equiv0$, and by Lemma~\ref{lem:ell}(b), for every $(v,q)$ and $\bmpi$,
\begin{equation}\label{eq:sum-ell-neg}
\sum_i\ell_i(v,q;\bmpi)=-\frac12\,\bm d^\top\Sigma(v)\bm d\le-c\,|\bm d|^2,
\qquad\bm d=\bmpi-\bmpi^N(v,q).
\end{equation}
Fix a state $(t,\bmx,p)$, an admissible deviation $\bmpi$ from $\bmpi^N$ at
$(t,\bmx,p)$ and $h\in(0,T-t)$, so that Lemma~\ref{lem:short-dev} applies with
$\tilde\bmpi=\bmpi^N$.  Summing \eqref{eq:short-dev} over $i$
and using \eqref{eq:sum-ell-neg}, $\Var \mathfrak a_i\ge0$ and \eqref{eq:cov-bound},
\[
\Wel(t,\bmx,p;\bmpi^h)-\Wel(t,\bmx,p;\bmpi^N)\le-c\,\mathcal E_h
+C_2\big(\sqrt h\,\mathcal E_h+h\sqrt{\mathcal E_h}\big),\qquad C_2:=C\sum_i\gamma_i .
\]
For $h<h_1:=\min\{T-t,c^2/(4C_2^2)\}$, $C_2\sqrt h\le c/2$, so the right-hand
side is at most $-\frac c2\mathcal E_h+C_2h\sqrt{\mathcal E_h}$.  By
$2xy\le x^2+y^2$ with $x=\sqrt{c/2}\,\sqrt{\mathcal E_h}$ and
$y=C_2h/\sqrt{2c}$, $C_2h\sqrt{\mathcal E_h}\le\frac c2\mathcal E_h+
\frac{C_2^2}{2c}h^2$.  Hence, for $h<h_1$,
\[
\frac{\Wel(t,\bmx,p;\bmpi^N)-\Wel(t,\bmx,p;\bmpi^h)}{h}\ge-\frac{C_2^2}{2c}\,h,
\]
and the $\liminf$ in \eqref{eq:planner-eq} is at least $0$.  The state and
$\bmpi$ being arbitrary, $\bmpi^N$ is a planner's equilibrium.  Under full
information the same argument applies.

\paragraph{Part (ii)(b).}  Let the expected return be a known constant
$\mu$, $\vartheta=(\mu-r)/\sigma\neq0$ and $\bmDel=0$.  Proposition~\ref{prop:full-ineff}
holds under full information, and its proof (Appendix~\ref{app:sharing}) does
not use Theorem~\ref{thm:ineff}.  With $\bmDel=0$, $a_i=b_i$ for every $i$ and
$\barlamM=\barlamV$, so $\rho_i(0)=1$ and $\bar\rho=1$; under full information
$s=1$, so $\hat\rho=1$, and $v_R=\vartheta^2T$, $\Lambda=e^{\vartheta^2T}-1$.  The first
term of \eqref{eq:full-ineff} vanishes and the second is
$\frac12\big(e^{\vartheta^2T}-1-\vartheta^2T\big)\sum_i1/\gamma_i$, which is
\eqref{eq:commit-gap}; it is positive because $e^z>1+z$ for $z=\vartheta^2T>0$.

\emph{The commitment strategy.}  Let also $r=0$, fix $i$, and write
$\gamma=\gamma_i$, $y:=h_i^\top\bmx$.  Let $\bmpi^*$ be any profile that attains
$\Wel^{\mathrm{opt}}$; one exists, and by Proposition~\ref{prop:full-ineff} and
the end of Step~4 of its proof, under $\bmpi^*$,
$Y_T:=h_i^\top\bmX(T)=y+(1+\Lambda-Z)/\gamma=\mathcal T-Z/\gamma$, with
$\mathcal T:=y+e^{\vartheta^2T}/\gamma$.  Let $Y_v:=h_i^\top\bmX(v)$ under $\bmpi^*$.  With
$r=0$, $Y_v=y+\sigma\int_0^vh_i^\top\bmpi^*_u\,dW^{\mathbb Q}(u)$, which is a
$\mathbb Q$-martingale by Step~2 of the proof of Proposition~\ref{prop:full-ineff}, so
$Y_v=\E^{\mathbb Q}[Y_T\mid\F^S_v]=\mathcal T-\E^{\mathbb Q}[Z\mid\F^S_v]/\gamma$.  Here
$Z=\mathcal Z_T$ with $\mathcal Z_v:=\exp(-\vartheta W_v-\frac12\vartheta^2v)$, and by
Bayes' rule
$\E^{\mathbb Q}[Z\mid\F^S_v]=\E[Z^2\mid\F^S_v]/\E[Z\mid\F^S_v]=\mathcal Z_v\,e^{\vartheta^2(T-v)}$.
Since $d\mathcal Z_v=-\vartheta\mathcal Z_v\,dW_v$, It\^o's formula gives
$dY_v=\frac\vartheta\gamma\mathcal Z_ve^{\vartheta^2(T-v)}(\vartheta\,dv+dW_v)
=\vartheta(\mathcal T-Y_v)(\vartheta\,dv+dW_v)$.  On the other hand
$dY_v=h_i^\top\bmpi^*_v(\mu\,dv+\sigma\,dW_v)=\sigma h_i^\top\bmpi^*_v(\vartheta\,dv+dW_v)$.
Matching the $dW$ coefficients, $h_i^\top\bmpi^*_v=\frac{\mu}{\sigma^2}(\mathcal T-Y_v)$
for $dv\otimes d\Prob$-almost every $(v,\omega)$, which is \eqref{eq:uPC}; since
$\bmpi^*$ was any optimum, this is the position at the optimum.  This completes the proof of Theorem~\ref{thm:ineff}.
\hfill$\square$

\section{Proofs for Section~\ref{sec:allocator}}\label{app:sharing}

Throughout, $e(u)=e^{r(T-u)}$, and the notation is that of
Section~\ref{sec:allocator} and Appendix~\ref{app:ineff}.  Under full
information, the convention stated in Section~\ref{sec:game-with-rule} and
the full-information paragraph of Appendix~\ref{app:ineff} are in force,
and the steps below that do not involve learning hold verbatim;
Lemma~\ref{lem:R-moments} is replaced by a direct computation (proof of
Theorem~\ref{thm:sharing}(i)), and Lemma~\ref{lem:flow},
Proposition~\ref{prop:s} and Corollary~\ref{cor:s-le-1} concern partial
information only.

\subsection{Algebra}

\begin{proof}[Proof of Lemma~\ref{lem:nondegenerate}]
(a) $I+M$ is invertible by \eqref{eq:budget}.  Since $\one^\top M=0$,
$\one^\top(I+M)=\one^\top$; multiplying on the right by $(I+M)^{-1}$ gives
the identity.
(b) $|M_{ii}|\le\bar\theta=(1-\frac1N)\theta_{\mathrm c}<1-\frac1N<
\min\{a_i,b_i\}$.
(c) $\Aop=H(I+M)$ is invertible because $H$ is (Section~\ref{sec:prelim}) and
$I+M$ is, by \eqref{eq:budget}.
The columns of $H$ sum to $1-\frac1N\sum_i\lamV_i=1-\barlamV$, so
$\one^\top H=(1-\barlamV)\one^\top$ and $\one^\top H^{-1}=\one^\top/
(1-\barlamV)$.  By (a),
$\one^\top\Aop^{-1}=\one^\top(I+M)^{-1}H^{-1}=\one^\top H^{-1}$.
(d) Let $D:=\mathrm{diag}(1+c_1,\dots,1+c_N)$ and
$\mathcal H:=\sum_j(1+c_j)^{-1}$.  Since
$\Pi_\perp\mathrm{diag}(\bm c)=\mathrm{diag}(\bm c)-\frac1N\one\bm c^\top$, we
have $I+M=D-\frac1N\one\bm c^\top$, and $D$ is invertible because
$|c_i|\le\theta_{\mathrm c}<1$.  Since $c_j/(1+c_j)=1-1/(1+c_j)$,
$1-\frac1N\bm c^\top D^{-1}\one=\frac1N\sum_j(1+c_j)^{-1}=\mathcal H/N>0$.  The matrix
determinant lemma and the Sherman--Morrison formula give
\begin{equation}\label{eq:IM-inverse}
\det(I+M)=\det D\cdot\frac{\mathcal H}{N}>0,\qquad
(I+M)^{-1}=D^{-1}+\frac{D^{-1}\one\,\bm c^\top D^{-1}}{\mathcal H}.
\end{equation}  For \eqref{eq:IM-norm} it suffices to show that
$|(I+M)\bm x|\ge \omega|\bm x|$ for every $\bm x\in\R^N$, where
$\omega:=1-\theta_{\mathrm c}$.  Let $\bm y:=(I+M)\bm x=D\bm x-\frac1N\one\,\bm c^\top\bm x$.
Since $\Pi_\perp\one=0$ and $\one^\top D\bm x-\bm c^\top\bm x=\one^\top\bm x$,
\[
|\bm y|^2=\frac{(\one^\top\bm x)^2}N+|\Pi_\perp D\bm x|^2 .
\]
Write $\bm x=a\one+\bm w$ with $a:=\one^\top\bm x/N$ and $\one^\top\bm w=0$, and
$D=\omega I+E$ with $E:=\mathrm{diag}(e_1,\dots,e_N)$, $e_j:=c_j+\theta_{\mathrm c}\in
[0,2\theta_{\mathrm c}]$.  Then $\Pi_\perp D\bm x=\omega\,\bm w+\Pi_\perp E\bm x$ and
$\bm w^\top\Pi_\perp E\bm x=\bm w^\top E\bm x=\sum_je_jx_j(x_j-a)$, so
\[
|\bm y|^2-\omega^2|\bm x|^2
=Na^2(1-\omega^2)+2\omega\sum_je_jx_j(x_j-a)+|\Pi_\perp E\bm x|^2 .
\]
Since $x_j(x_j-a)=(x_j-\frac a2)^2-\frac{a^2}4$ and $\sum_je_j\le2\theta_{\mathrm c}N
=2(1-\omega)N$, and $e_j\ge0$, the middle term is at least $-\omega a^2(1-\omega)N$, and
\[
|\bm y|^2-\omega^2|\bm x|^2\ge Na^2(1-\omega)(1+\omega)-Na^2\omega(1-\omega)=Na^2(1-\omega)\ge0 .
\]
Hence $\|(I+M)^{-1}\|\le1/\omega$ for every admissible $\bm c$.  For
$\bm c=-\theta_{\mathrm c}\one$,
$I+M=I-\theta_{\mathrm c}\Pi_\perp=\frac1N\one\one^\top+(1-\theta_{\mathrm c})\Pi_\perp$,
whose inverse is as stated and has norm $1/(1-\theta_{\mathrm c})$.
\end{proof}

\begin{rem}[The cap under a general contract]\label{rem:cap-examples}
With $N=3$, the matrix with $M_{12}=m$, $M_{32}=-m$ and all other entries $0$
gives a sharing contract $(M,0)$ for every $m\in\R$.  Here $M^2=0$, so
$(I+M)^{-1}=I-M$; the diagonal is zero, so $\bm\kappa^M=\bm\kappa$ and, by
Proposition~\ref{prop:eq-sharing}, $\bmpi^M=(I-M)\bmpi^N$: the holdings of
managers~$1$ and~$3$ move by $\mp m\,\pi^N_2$, without bound.  With $N=3$, zero
diagonal and rows $(0,1,1)$, $(c,0,-1)$, $(-c,-1,0)$, the columns of $M$ sum to
zero and $\det(I+M)=0$ for every $c$.
\end{rem}

\begin{lemma}[Identities]\label{lem:B-alg}
\begin{enumerate}[label=(\alph*)]
\item Let $F$ be the matrix with rows $f_i^\top$.  Then
$\one^\top F=(1-\barlamM)\one^\top$ and $\one^\top H=(1-\barlamV)\one^\top$;
consequently $\sum_iF_i(\bm z)=(1-\barlamM)\one^\top\bm z$ for every
$\bm z\in\R^N$.
\item $\rho_i(0)=a_i/b_i=1+E_i/N$ and $\bar\rho=1+\mathcal D/N$, with
$\mathcal D$ as in \eqref{eq:rho-full}.
\item On $(-b_i,\infty)$, which contains $[-\bar\theta,\bar\theta]$, $\rho_i$ is
continuously differentiable and
\begin{equation}\label{eq:rho-prime}
\rho_i'(\nu)=-\frac{\Delta_i}{N(b_i+\nu)^2},\qquad
\rho_i(\nu)-\rho_i(0)=-\frac{\nu\,\Delta_i}{N\,b_i\,(b_i+\nu)} .
\end{equation}
If $\Delta_i=0$, then $\rho_i\equiv1$.
\item Let $\Delta_i\neq0$.  Then $\rho_i$ is strictly decreasing if
$\Delta_i>0$ and strictly increasing if $\Delta_i<0$, and it maps
$(-b_i,\infty)$ onto $(1,\infty)$ if $\Delta_i>0$ and onto $(-\infty,1)$ if
$\Delta_i<0$.  Hence $\hat\rho$ lies in the range of $\rho_i$ if and only if
$(\hat\rho-1)\Delta_i>0$, and then $\rho_i(\nu)=\hat\rho$ has the unique
solution $\nu=\nu_i^*$ of \eqref{eq:m-star}, with
\begin{equation}\label{eq:mstar-b}
\nu_i^*+b_i=\frac{a_i-b_i}{\hat\rho-1}=\frac{\Delta_i}{N(\hat\rho-1)}>0 .
\end{equation}
\end{enumerate}
\end{lemma}

\begin{proof}
(a) The $j$-th column sum of $F$ is $\sum_if_{ij}=\sum_i\one_{\{i=j\}}-
\sum_i\lamM_i/N=1-\barlamM$, and similarly for $H$.  Then
$\sum_iF_i(\bm z)=\one^\top F\bm z=(1-\barlamM)\one^\top\bm z$.

(b) $\rho_i(0)=a_i/b_i=1+(a_i-b_i)/b_i=1+\Delta_i/(Nb_i)=1+E_i/N$, since
$a_i-b_i=\Delta_i/N$ and $E_i=\Delta_i/b_i$.  Further
$\bar\rho=1+\frac{(1-\barlamM)-(1-\barlamV)}{1-\barlamV}=1+\frac{\barlamV-\barlamM}{1-\barlamV}$,
and $\barlamV-\barlamM=\frac1N\sum_j\Delta_j$, so $\bar\rho=1+\mathcal D/N$.

(c) $b_i+\nu>0$ on $(-b_i,\infty)$, and $b_i>1-\frac1N>\bar\theta$.  By the quotient rule,
$\rho_i'(\nu)=\frac{(b_i+\nu)-(a_i+\nu)}{(b_i+\nu)^2}=\frac{b_i-a_i}{(b_i+\nu)^2}$,
and $b_i-a_i=-\Delta_i/N$.  Next,
\[
\rho_i(\nu)-\rho_i(0)=\frac{b_i(a_i+\nu)-a_i(b_i+\nu)}{b_i(b_i+\nu)}
=\frac{\nu(b_i-a_i)}{b_i(b_i+\nu)}=-\frac{\nu\,\Delta_i}{N\,b_i(b_i+\nu)} .
\]
If $\Delta_i=0$ then $a_i=b_i$ and $\rho_i(\nu)=1$.

(d) By (c), $\rho_i'$ is continuous with the constant sign $-\sgn\Delta_i\neq0$.
As $\nu\downarrow-b_i$, the numerator $a_i+\nu\to a_i-b_i=\Delta_i/N\neq0$ and
the denominator decreases to $0$, so $\rho_i(\nu)\to+\infty$ if $\Delta_i>0$
and $\to-\infty$ if $\Delta_i<0$; as $\nu\to\infty$,
$\rho_i(\nu)=(1+a_i/\nu)/(1+b_i/\nu)\to1$.  A continuous strictly monotone
function maps an open interval onto the open interval between its limits,
which gives the range.  So $\hat\rho$ is in the range if and only if
$\hat\rho>1$ when $\Delta_i>0$ and $\hat\rho<1$ when $\Delta_i<0$, that is,
if and only if $(\hat\rho-1)\Delta_i>0$.  In that case $\hat\rho\neq1$, and for
$\nu>-b_i$,
\[
\rho_i(\nu)=\hat\rho\iff a_i+\nu=\hat\rho(b_i+\nu)\iff\nu=\frac{a_i-\hat\rho b_i}{\hat\rho-1}=\nu_i^*,
\]
provided $\nu_i^*>-b_i$.  Indeed
$\nu_i^*+b_i=\frac{a_i-\hat\rho b_i+\hat\rho b_i-b_i}{\hat\rho-1}=\frac{a_i-b_i}{\hat\rho-1}
=\frac{\Delta_i}{N(\hat\rho-1)}$, which is positive because $\Delta_i$ and
$\hat\rho-1$ have the same sign.  Uniqueness follows from injectivity.
\end{proof}

\subsection{The value of a bounded flow}

\begin{lemma}[The value of a bounded flow]\label{lem:flow}
Under partial information, in the fixed or the switching regime, let
$f:[0,T)\times(0,1)\to\R$ be bounded and measurable, and let
$\mathcal U(t,p):=\E_{t,p}\big[\int_t^Tf(u,P_u)\,du\big]$.
\begin{enumerate}[label=(\alph*)]
\item For every $t\in[0,T)$, $\mathcal U(t,\cdot)$ is locally Lipschitz on $(0,1)$, and
at every $p$ at which $\partial_p\mathcal U(t,p)$ exists,
\[
\big|\beta(p)\,\partial_p\mathcal U(t,p)\big|\le2\,\|f\|_\infty\,e^{\Theta^2T/4}\sqrt{T-t}.
\]
\item If $f$ is also locally H\"older continuous, then $\mathcal U\in
C^{1,2}([0,T)\times(0,1))$ and
$\partial_t\mathcal U+\eta\,\partial_p\mathcal U+\frac12\beta^2\partial_{pp}\mathcal U+f=0$
on $[0,T)\times(0,1)$.
\end{enumerate}
\end{lemma}

\begin{proof}
Work in log-odds, as in Lemma~\ref{lem:logodds}: with $p(x)=1/(1+e^{-x})$,
let $\hat u(t,x):=\mathcal U(t,p(x))$ and $\hat f(t,x):=f(t,p(x))$.  By It\^o's
formula and \eqref{eq:belief_dynamics}, under $\Prob$ the log-odds $X$ of the
belief solves
\[
dX_u=a(X_u)\,du+\Theta\,d\Wh(u),\qquad
a(x):=q_2(1+e^{-x})-q_1(1+e^{x})+\Theta^2\big(p(x)-\tfrac12\big)
\]
($q_1=q_2=0$ in the fixed regime).  The drift is smooth and
$a'(x)=-q_2e^{-x}-q_1e^{x}+\Theta^2p(x)(1-p(x))\le K:=\Theta^2/4$.  By (H1)
the solution does not explode, and since $a$ is locally Lipschitz the
equation has pathwise unique solutions, hence unique laws.  As in
Lemma~\ref{lem:logodds}, $\beta\,\partial_p\mathcal U=\Theta\,\partial_x\hat u$.

(a) \emph{A reflection coupling.}  Fix $t$, $x<y$ and $v\in(t,T)$.  On a
probability space with a Brownian motion $B$, let $Y$ solve
$dY=a(Y)\,du+\Theta\,dB$ from $y$ at time $t$, let $Y'$ solve
$dY'=a(Y')\,du-\Theta\,dB$ from $x$ up to
$\tau:=\inf\{u\ge t:Y'_u=Y_u\}$, and let $Y':=Y$ after $\tau$.  Then $Y'$
solves $dY'=a(Y')\,du+\Theta\,dB'$ with the Brownian motion
$B':=\int(1-2\cdot1_{\{u<\tau\}})\,dB$, so $Y$ and $Y'$ have the laws of $X$
started at $y$ and at $x$~\cite{LindvallRogers1986}.  On $[t,\tau)$,
$Z:=Y-Y'>0$ solves $dZ=(a(Y)-a(Y'))\,du+2\Theta\,dB$ with
$a(Y)-a(Y')\le KZ$.  Let $\tilde Z$ solve $d\tilde Z=K\tilde Z\,du+2\Theta\,dB$,
$\tilde Z_t=y-x$.  The difference $Z-\tilde Z$ has no martingale part and
derivative at most $K(Z-\tilde Z)$, and it vanishes at $t$, so $Z\le\tilde Z$
on $[t,\tau)$ and $\tau\le\tilde\tau:=\inf\{u\ge t:\tilde Z_u=0\}$.  The process
$e^{-K(u-t)}\tilde Z_u=(y-x)+2\Theta\int_t^ue^{-K(w-t)}\,dB_w$ is a Brownian motion
run with the clock $\varrho(u)=4\Theta^2\int_0^{u-t}e^{-2Kw}\,dw\ge4\Theta^2(u-t)e^{-2K(u-t)}$,
so by the reflection principle
\[
\Prob[\tau>v]\le\Prob[\tilde\tau>v]=\Prob\big[|N(0,\varrho(v))|<y-x\big]
\le\frac{(y-x)\,e^{K(v-t)}}{\Theta\sqrt{2\pi(v-t)}} .
\]
Since $Y=Y'$ after $\tau$,
$|\E\hat f(v,X^{t,y}_v)-\E\hat f(v,X^{t,x}_v)|=|\E[\hat f(v,Y_v)-\hat f(v,Y'_v)]|\le2\|f\|_\infty\Prob[\tau>v]$.
Integrating over $v\in(t,T)$,
\[
|\hat u(t,y)-\hat u(t,x)|\le(y-x)\,\frac{2\|f\|_\infty}{\Theta\sqrt{2\pi}}
\int_0^{T-t}\frac{e^{Kw}}{\sqrt w}\,dw\le(y-x)\,\frac{4\|f\|_\infty}{\Theta\sqrt{2\pi}}\,e^{K(T-t)}\sqrt{T-t},
\]
so $\hat u(t,\cdot)$ is Lipschitz on $\R$, and (a) follows from
$\beta\partial_p\mathcal U=\Theta\partial_x\hat u$ and $4/\sqrt{2\pi}<2$.

(b) \emph{Interior regularity.}  Extend $f$ to $[-1,T)\times(0,1)$ by
$f(t,p):=f(0,p)$ for $t<0$; this changes neither the hypotheses nor $\mathcal U$ on
$[0,T)$, and (a) holds on $[-1,T)$ with $T+1$ in place of $T$.  First, $\hat u$ is continuous: by~(a) it is
Lipschitz in $x$ with a constant $L$ uniform in $t$, and for $s<t$ the Markov
property and time-homogeneity give
$|\hat u(s,x)-\hat u(t,x)|\le\|f\|_\infty(t-s)+\E\min\{L|X^{0,x}_{t-s}-x|,\,2\|f\|_\infty(T+1)\}$,
which tends to $0$ as $t-s\to0$.  Fix $t_0<t_1<T$ and $R>0$, and let
$Q:=(t_0,t_1)\times(-R,R)$.  The operator $\partial_t+\frac12\Theta^2\partial_{xx}+a\,\partial_x$
is uniformly parabolic on $\bar Q$ with smooth coefficients, and $\hat f$ is
H\"older continuous on $\bar Q$, so by~\cite[Chapter~3]{Friedman1964} the
equation $\partial_tw+\frac12\Theta^2\partial_{xx}w+a\,\partial_xw+\hat f=0$ in $Q$ with
$w=\hat u$ on the parabolic boundary $\{t_1\}\times[-R,R]\cup[t_0,t_1)\times\{\pm R\}$
has a solution $w\in C^{1,2}(Q)\cap C(\bar Q)$.  For $(t,x)\in Q$ let $\tau_Q$
be the first time $u\ge t$ at which $(u,X^{t,x}_u)$ leaves $Q$.  It\^o's formula on
shrinking cylinders and the continuity of $w$ on $\bar Q$ give
$w(t,x)=\E[\int_t^{\tau_Q}\hat f(u,X_u)\,du+w(\tau_Q,X_{\tau_Q})]$, and the strong
Markov property gives the same identity for $\hat u$.  Since $w=\hat u$ at
$(\tau_Q,X_{\tau_Q})$, $w=\hat u$ on $Q$.  As $Q$ is arbitrary,
$\hat u\in C^{1,2}([0,T)\times\R)$ solves the equation, and changing variables
back to $p$ gives~(b).
\end{proof}

\subsection{Proof of Proposition~\ref{prop:eq-sharing}}

\emph{Step 1: the game under the contract is a game of the same form.}  Let
$\widetilde F:=F(I+M)$ and $\widetilde H:=H(I+M)=\Aop$, whose rows are
$\tilde f_i^\top$ and $\tilde h_i^\top$ by \eqref{eq:hat-coeffs}.  By
Lemma~\ref{lem:nondegenerate}(c), $\widetilde H$ is invertible; by the computation
after \eqref{eq:hat-coeffs} and Lemma~\ref{lem:nondegenerate}(b),
$\tilde h_{ii}=b_i+M_{ii}>0$ and $\tilde f_{ii}=a_i+M_{ii}$.
So the generic game of Appendix~\ref{app:ineff} applies, with
$\tilde\kappa_i=\tilde f_{ii}/(\gamma_i\tilde h_{ii})=\kappa_i^M$ by
\eqref{eq:kappaM}, and
\[
\tilde\bmpi=e^{-1}\Aop^{-1}\big(\kappa_j^M\phi\big)_j=e^{-1}(I+M)^{-1}H^{-1}\bmd^M=\bmpi^M .
\]
For every profile $\bmpi$ and state,
$F_i(\widetilde\bmX(T))=\tilde f_i^\top\bmX(T)+f_i^\top\bm\delta$ and
$H_i(\widetilde\bmX(T))=\tilde h_i^\top\bmX(T)+h_i^\top\bm\delta$, and a constant
does not change a variance, so
\begin{equation}\label{eq:JM-generic}
J_i^{M,\bm\delta}(t,\bmx,p;\bmpi)=\widetilde J_i(t,\bmx,p;\bmpi)+f_i^\top\bm\delta .
\end{equation}
The constant $f_i^\top\bm\delta$ cancels in the quotient \eqref{eq:equilibrium}.

\emph{Step 2: a deviation by one manager.}  Fix $i$, a state $(t,\bmx,p)$,
an admissible deviation $\pi_i$ of manager $i$ from $\bmpi^M$ at $(t,\bmx,p)$
and $h\in(0,T-t)$.  By definition (Definition~\ref{def:adm-dev}), the mixed
profile $(\bmpi^M_{-i},\pi_i\otimes_{t+h}\pi^M_i)$, in which $\pi_i$ trades
against the equilibrium feedbacks $\bmpi^M_{-i}$, has from $(t,\bmx,p)$ a
unique strong solution with admissible holdings.  So
$(\bmpi^M_{-i},\pi_i)$ is an admissible deviation from $\bmpi^M$ at
$(t,\bmx,p)$, and $(\bmpi^M_{-i},\pi_i\otimes_{t+h}\pi^M_i)$ is the profile
$\bmpi^h$ of Lemma~\ref{lem:short-dev} with $\tilde\bmpi=\bmpi^M$ and
$\bmpi=(\bmpi^M_{-i},\pi_i)$.  Its deviation is
$\bm d_u=d_{i,u}e_i$ with $d_{i,u}:=\pi_{i,u}-\pi^M_i(u,P_u)$.  The
$i$-th entry of the bracket in \eqref{eq:ell-form} is
$\tilde f_{ii}-\frac{\tilde f_{ii}}{\tilde h_{ii}}\tilde h_{ii}=0$, so, using $e\ge1$,
\[
\tilde\ell_i(u,P_u;\bmpi_u)=-\frac{\gamma_i}{2}\,e^2\sigma^2\tilde h_{ii}^2\,
d_{i,u}^2\le-\mathfrak c_i\,|\bm d_u|^2,\qquad \mathfrak c_i:=\frac{\gamma_i\sigma^2\tilde h_{ii}^2}{2}>0 .
\]

\emph{Step 3: the equilibrium inequality.}  By \eqref{eq:JM-generic},
\eqref{eq:short-dev}, $\Var\mathfrak a_i\ge0$ and \eqref{eq:cov-bound},
\[
J_i^{M,\bm\delta}(t,\bmx,p;\bmpi^h)-J_i^{M,\bm\delta}(t,\bmx,p;\bmpi^M)
\le-\mathfrak c_i\,\mathcal E_h+\gamma_iC\big(\sqrt h\,\mathcal E_h+h\sqrt{\mathcal E_h}\big).
\]
For $h<\min\{T-t,\mathfrak c_i^2/(4\gamma_i^2C^2)\}$, $\gamma_iC\sqrt h\le \mathfrak c_i/2$, and by
$2xy\le x^2+y^2$ with $x=\sqrt{\mathfrak c_i/2}\,\sqrt{\mathcal E_h}$ and
$y=\gamma_iCh/\sqrt{2\mathfrak c_i}$, the right-hand side is at most
$\frac{\gamma_i^2C^2}{2\mathfrak c_i}h^2$.  Dividing by $h$ and letting $h\downarrow0$, the
$\liminf$ in \eqref{eq:equilibrium} is at least $0$.

\emph{Step 4: the remaining claims.}  $\bmpi^M$ is Markov admissible by
Lemma~\ref{lem:ref}.  The formula \eqref{eq:pi-M} does not contain
$\bm\delta$.  At $M=0$, $\kappa_i^0=a_i/(\gamma_ib_i)=\kappa_i$ and
$d_i^0=\kappa_i\phi$, so $\bmpi^0=\bmpi^N$ by \eqref{eq:HS-pi}.

\emph{Step 5: uniqueness.}  Let $\bmpi$ be as in~(i) and fix $i$.  Let
$y_i:=e^{r(T-t)}\tilde h_i^\top\bmpi$ and
\[
\mathcal U_i(t,p):=\E_{t,p}\Big[\int_t^Ty_i(u,P_u)\,\psi(P_u)\,du\Big],
\]
and write
$\tilde a:=\tilde f_{ii}$, $\tilde b:=\tilde h_{ii}>0$, $\kappa:=\kappa_i^M=\tilde a/(\gamma_i\tilde b)$
and $dG_u:=\psi(P_u)\,du+\sigma\,d\Wh(u)$.

(a) \emph{The equation for $\mathcal U_i$.}  The function $y_i\psi$ is bounded
and locally H\"older continuous on $[0,T)\times(0,1)$, because $\bmpi$ is and
$\psi$ and $e$ are smooth.  By Lemma~\ref{lem:flow}, $\mathcal U_i\in
C^{1,2}([0,T)\times(0,1))$, $\beta\partial_p\mathcal U_i$ is bounded, and
\begin{equation}\label{eq:g-pde}
\partial_t\mathcal U_i+\eta\,\partial_p\mathcal U_i+\tfrac12\beta^2\partial_{pp}\mathcal U_i+y_i\psi=0\qquad
\text{on }[0,T)\times(0,1).
\end{equation}

(b) \emph{First-order condition.}  Fix a state $(t,\bmx,p)$, $\varpi\in\R$ and
$h\in(0,T-t)$, and let manager $i$ hold $\varpi$ on $[t,t+h)$; this constant
deviation is admissible (Remark~\ref{rem:adm-dev}(b)), because $\bmpi$ is bounded
and does not depend on wealth.  Since $\bmpi$ does not
depend on wealth and the belief does not depend on the holdings, no other
holding changes, and by \eqref{eq:A-disc} $\bmX(T)$ changes by
$e_i\int_t^{t+h}e\,w\,dG$, where $w_u:=\varpi-\pi_i(u,P_u)$.  Let
$\mathfrak d:=\tilde b\int_t^{t+h}e\,w\,dG$.  Under $\bmpi$,
$H_i(\widetilde\bmX(T))$ is a constant plus $\int_t^Ty_i\,dG$, so
\[
J_i^{M,\bm\delta}(\bmpi)-J_i^{M,\bm\delta}(\text{deviation})
=-\tilde a\,\E\!\int_t^{t+h}e\,w\,\psi\,du+\gamma_i\Cov\Big(\int_t^Ty_i\,dG,\mathfrak d\Big)
+\frac{\gamma_i}2\Var \mathfrak d,
\]
all at $(t,\bmx,p)$.  By the Markov property
$\E[\int_{t+h}^Ty_i\,dG\mid\F^S_{t+h}]=\mathcal U_i(t+h,P_{t+h})$, and by It\^o's formula and
\eqref{eq:g-pde}, $\mathcal U_i(t+h,P_{t+h})=\mathcal U_i(t,p)-\int_t^{t+h}y_i\psi\,du+\int_t^{t+h}\beta\partial_p\mathcal U_i\,d\Wh$.
Since $\mathfrak d$ is $\F^S_{t+h}$-measurable, the $du$-terms cancel and
\begin{align*}
\Cov\Big(\int_t^Ty_i\,dG,\mathfrak d\Big)&=\Cov\Big(\int_t^{t+h}(\sigma y_i+\beta\partial_p\mathcal U_i)\,d\Wh,\,\mathfrak d\Big)\\
&=\tilde b\,\E\!\int_t^{t+h}e\,w\,\sigma(\sigma y_i+\beta\partial_p\mathcal U_i)\,du+O(h^{3/2}),
\end{align*}
the remainder being a covariance with $\tilde b\int_t^{t+h}e\,w\,\psi\,du$, bounded
by Cauchy--Schwarz since all integrands are bounded.  In the same way
$\Var \mathfrak d=\tilde b^2\E\int_t^{t+h}e^2w^2\sigma^2du+O(h^{3/2})$.  The integrands are
bounded and continuous, and $P$ is continuous, so dividing by $h$ and
letting $h\downarrow0$, with $\bar w:=\varpi-\pi_i(t,p)$,
\[
\lim_{h\downarrow0}\frac1h\big[\cdots\big]
=\tilde b\,e(t)\,\bar w\Big[-\frac{\tilde a}{\tilde b}\,\psi(p)
+\gamma_i\sigma\big(\sigma y_i+\beta\partial_p\mathcal U_i\big)(t,p)\Big]
+\frac{\gamma_i}2\,\tilde b^2\sigma^2e(t)^2\,\bar w^2 .
\]
As $\varpi$ ranges over $\R$, so does $\bar w$, and a quadratic $c\bar w^2+a\bar w$ with
$c>0$ is non-negative on $\R$ only if $a=0$.  So, at every $(t,p)$,
\begin{equation}\label{eq:foc-unique}
y_i=\kappa\,\frac{\psi}{\sigma^2}-\frac{\beta}{\sigma}\,\partial_p\mathcal U_i .
\end{equation}

(c) \emph{Identification.}  By \eqref{eq:foc-unique}, \eqref{eq:g-pde} becomes
$\partial_t\mathcal U_i+(\eta-\beta\psi/\sigma)\partial_p\mathcal U_i+\frac12\beta^2\partial_{pp}\mathcal U_i
+\kappa\psi^2/\sigma^2=0$.  Fix $(t,p)$ and $\varepsilon\in(0,T-t)$.  Under $\mathbb Q$ the
belief follows \eqref{eq:P-Q}, so It\^o's formula gives
$\mathcal U_i(t,p)=\E^{\mathbb Q}_{t,p}[\mathcal U_i(T-\varepsilon,P_{T-\varepsilon})]
+\kappa\,\E^{\mathbb Q}_{t,p}\int_t^{T-\varepsilon}\psi^2/\sigma^2\,du$, the stochastic
integral being a $\mathbb Q$-martingale because $\beta\partial_p\mathcal U_i$ is bounded.
Since $|\mathcal U_i(v,q)|\le\sup|y_i\psi|\,(T-v)$, letting $\varepsilon\downarrow0$ gives
$\mathcal U_i=\kappa\bar c$ by \eqref{eq:phi}, and by \eqref{eq:foc-unique} and
\eqref{eq:phi}, $y_i=\kappa_i^M\phi$.  This holds for every $i$, so
$e\,\Aop\bmpi=(\kappa_j^M\phi)_j$ and $\bmpi=\bmpi^M$ by Step~1.

Under full information there is no belief, $\mathcal U_i(t)=\int_t^Ty_i(u)(\mu-r)\,du$ is
continuously differentiable, $\beta=0$, and~(b) applies verbatim with
$\mathcal U_i(t+h)=\mathcal U_i(t)-\int_t^{t+h}y_i(\mu-r)\,du$; it gives
$y_i=\kappa_i^M(\mu-r)/\sigma^2$, so $\bmpi=\bmpi^M$.  \hfill$\square$

\subsection{Proof of Lemma~\ref{lem:R-moments}}

Fix $(t,p)\in[0,T)\times(0,1)$.

\emph{Step 1: It\^o on $[t,T-\varepsilon]$.}  Fix $\varepsilon\in(0,T-t)$.  As
in the proof of Lemma~\ref{lem:cbar}(e), It\^o's formula and
Lemma~\ref{lem:cbar}(c) give
\[
\bar c(T-\varepsilon,P_{T-\varepsilon})-\bar c(t,p)
=-\int_t^{T-\varepsilon}\psi\phi\,du+\int_t^{T-\varepsilon}\beta\,\partial_p\bar c\,d\Wh .
\]
Solve for $\int\psi\phi\,du$, add $\int_t^{T-\varepsilon}\sigma\phi\,d\Wh$ to both
sides, and use $\sigma\phi+\beta\,\partial_p\bar c=\psi/\sigma$
(Lemma~\ref{lem:cbar}(d)):
\begin{equation}\label{eq:R-eps}
\int_t^{T-\varepsilon}\phi\,(\psi\,du+\sigma\,d\Wh)=\bar c(t,p)
-\bar c(T-\varepsilon,P_{T-\varepsilon})+\int_t^{T-\varepsilon}\frac{\psi(P_u)}{\sigma}\,d\Wh(u)
\qquad\text{a.s.}
\end{equation}

\emph{Step 2: $\varepsilon\downarrow0$.}  Let $\bar\phi:=\sup|\phi|$.  The
left-hand side of \eqref{eq:R-eps} differs from $R_t$ by
$\int_{T-\varepsilon}^T\phi\psi\,du+\sigma\int_{T-\varepsilon}^T\phi\,d\Wh$; the first
term is bounded by $\bar\phi\bar\psi\varepsilon$, and by the It\^o isometry the
second has second moment at most $\sigma^2\bar\phi^2\varepsilon$.  So the
left-hand side converges to $R_t$ in $L^2$.  On the right,
$0\le\bar c(T-\varepsilon,\cdot)\le\bar\psi^2\varepsilon/\sigma^2$ by
Lemma~\ref{lem:cbar}(a), and by the It\^o isometry the last integral
converges in $L^2$ to $\int_t^T\psi/\sigma\,d\Wh$.  Limits in $L^2$ are unique
up to null sets, which gives \eqref{eq:R-rep}.

\emph{Step 3: the moments.}  $\bar c(t,p)$ is a constant and $\psi/\sigma$ is
bounded, so by the It\^o isometry
$\E_{t,p}[R_t]=\bar c(t,p)$ and
$\Var_{t,p}[R_t]=\E_{t,p}\big(\int_t^T\frac\psi\sigma\,d\Wh\big)^2=
\E_{t,p}\int_t^T\frac{\psi(P_u)^2}{\sigma^2}\,du$.  With the definition of
$\bar c$ in \eqref{eq:phi}, this is \eqref{eq:R-moments} apart from the strict
positivity.

\emph{Step 4: positivity.}  $\psi$ is affine with slope $\mu_1-\mu_2>0$, so
it vanishes at exactly one point $p^*:=(r-\mu_2)/(\mu_1-\mu_2)$.  If
$p^*\notin(0,1)$, then $\psi(P_u)\neq0$ for every $u$, because $P_u\in(0,1)$.
If $p^*\in(0,1)$, the occupation-times formula for the continuous
semimartingale $P$~\cite[Chapter~VI, Corollary~1.6]{RevuzYor1999}, applied
to the indicator of $\{p^*\}$, gives
\[
\int_t^T\one_{\{P_u=p^*\}}\,\beta(P_u)^2\,du=\int_t^T\one_{\{p^*\}}(P_u)\,
d\langle P\rangle_u=\int_{\R}\one_{\{p^*\}}(a)\,\big(L^a_T-L^a_t\big)\,da=0,
\]
where $L^a$ is the local time of $P$ at $a$.  Since $\beta(p^*)^2=
\Theta^2(p^*)^2(1-p^*)^2>0$, the set $\{u\in[t,T]:P_u=p^*\}$ has Lebesgue
measure zero almost surely.  In both cases $\psi(P_u)^2>0$ for almost every
$u\in[t,T]$, so $\int_t^T\psi(P_u)^2\,du>0$ almost surely, and its expectation
is positive.

\emph{Step 5: the ratio.}  At $(t,p)=(0,p_0)$, $R_0=R$, so
$m_R=\E^{\mathbb Q}\int_0^T\psi^2/\sigma^2\,du$ and
$v_R=\E\int_0^T\psi^2/\sigma^2\,du>0$.  Dividing, the factor $1/\sigma^2$
cancels, which gives \eqref{eq:s-ratio}.  \hfill$\square$

\subsection{Proof of Proposition~\ref{prop:s}}

\emph{(i)}  On the price filtration from $(t,p)$,
$\frac{d\mathbb Q}{d\Prob}=\exp\big(-\int_t^T\frac{\psi}{\sigma}\,d\Wh-\frac12\int_t^T
\frac{\psi^2}{\sigma^2}du\big)$, with $\psi=\psi(P_u)$ bounded.

Under $\Prob$, $\Wh$ is a Brownian motion, so
\[
\mathrm{KL}(\mathbb P_{t,p}\|\mathbb Q_{t,p})
=\E_{t,p}\Big[\int_t^T\frac\psi\sigma\,d\Wh+\frac12\int_t^T\frac{\psi^2}{\sigma^2}du\Big]
=\frac12\E_{t,p}\int_t^T\frac{\psi^2}{\sigma^2}du .
\]
Under $\mathbb Q$, $W^{\mathbb Q}=\Wh+\int\psi/\sigma\,du$ is a Brownian motion, so
\[
\mathrm{KL}(\mathbb Q_{t,p}\|\mathbb P_{t,p})
=\E^{\mathbb Q}_{t,p}\Big[-\int_t^T\frac\psi\sigma\,dW^{\mathbb Q}+\int_t^T\frac{\psi^2}{\sigma^2}du
-\frac12\int_t^T\frac{\psi^2}{\sigma^2}du\Big]
=\frac12\E^{\mathbb Q}_{t,p}\int_t^T\frac{\psi^2}{\sigma^2}du .
\]
The ratio of the two is \eqref{eq:s-tp}.

\emph{(ii)}  Write $\psi(q)/\sigma=\Theta(q-p^*)$ and $\beta(q)=\Theta q(1-q)$.  The
numerator and the denominator of \eqref{eq:s-tp}, divided by $\sigma^2$,
are $\E^{\mathbb Q}_{t,p}\int_t^T\Theta^2(P_u-p^*)^2du$ and
$\E_{t,p}\int_t^T\Theta^2(P_u-p^*)^2du$.  By \eqref{eq:belief_dynamics} and
\eqref{eq:P-Q}, the belief has volatility $\Theta P(1-P)$, with drift $\eta$
under $\Prob$ and $\eta-\Theta^2P(1-P)(P-p^*)$ under $\mathbb Q$.  Change the time
variable to $\tau=\Theta^2(u-t)$.  The belief then has volatility $P(1-P)$,
drifts $\eta/\Theta^2$ and $\eta/\Theta^2-P(1-P)(P-p^*)$, and running reward
$(P-p^*)^2\,d\tau$, over the horizon $\Theta^2(T-t)$.  Here $\eta/\Theta^2$ is $0$
in the fixed regime and $q_2/\Theta^2-(q_1+q_2)P/\Theta^2$ in the switching regime.

\emph{(iii)}  Let $f:=\psi^2/\sigma^2$, and let $\mathcal L_{\Prob}$ and
$\mathcal L_{\mathbb Q}$ be the generators of the belief under $\Prob$ and $\mathbb Q$.
Their coefficients are polynomials, so $f$, $\mathcal Lf$ and $\mathcal L^2f$ are
polynomials, bounded on $[0,1]$.  Since the belief stays in $(0,1)$, Dynkin's
formula applied twice gives, with remainder bounded by
$\frac12(u-t)^2\sup_{[0,1]}|\mathcal L^2_{\Prob}f|$,
$\E_{t,p}f(P_u)=f(p)+(u-t)\mathcal L_{\Prob}f(p)+O((u-t)^2)$, uniformly in $p$; the
same holds under $\mathbb Q$.  Integrating over $u\in[t,T]$, with $h:=T-t$,
\[
\E^{\mathbb Q}_{t,p}\!\int_t^Tf=hf(p)+\tfrac{h^2}{2}\mathcal L_{\mathbb Q}f(p)+O(h^3),\qquad
\E_{t,p}\!\int_t^Tf=hf(p)+\tfrac{h^2}{2}\mathcal L_{\Prob}f(p)+O(h^3),
\]
uniformly in $p$.  We have $\mathcal L_{\mathbb Q}-\mathcal L_{\Prob}=-\frac{\beta\psi}{\sigma}\partial_p$
and $\partial_pf=2(\mu_1-\mu_2)\psi/\sigma^2$, so
$(\mathcal L_{\mathbb Q}-\mathcal L_{\Prob})f=-2(\mu_1-\mu_2)\beta\psi^2/\sigma^3=-2\Theta^2p(1-p)f$.
Write $\mathcal N_h$ and $\mathcal D_h$ for the two integrals, so that
$s=\mathcal N_h/\mathcal D_h$.  Since $\mathcal D_h=hf(p)+O(h^2)$,
\[
\mathcal N_h-\mathcal D_h+\Theta^2p(1-p)h\,\mathcal D_h
=-\Theta^2p(1-p)h^2f(p)+\Theta^2p(1-p)h\big(hf(p)+O(h^2)\big)+O(h^3)=O(h^3),
\]
uniformly in $p$.  Next, since $\psi(q)/\sigma=\Theta(q-p^*)$,
$\mathcal L_{\Prob}f=2\Theta^2\eta\,(p-p^*)+\Theta^2\beta^2\ge-2\Theta\bar\eta\,|\psi(p)|/\sigma$,
with $\bar\eta:=\sup_{[0,1]}|\eta|$ ($\bar\eta=0$ in the fixed regime), so
$\mathcal D_h\ge hf(p)\big(1-C_1h/|\psi(p)|-C_1h^2/\psi(p)^2\big)$ for a constant
$C_1$ that depends only on the model.  Fix $\varepsilon_\psi>0$ and let
$|\psi(p)|\ge\varepsilon_\psi$, so that $f(p)\ge\varepsilon_\psi^2/\sigma^2$.  There is
$c>0$, depending only on the model, such that $\mathcal D_h\ge hf(p)/2$ for
$h\le c\,\varepsilon_\psi$, and then
\[
\big|s-1+\Theta^2p(1-p)h\big|
=\frac{\big|\mathcal N_h-\mathcal D_h+\Theta^2p(1-p)h\,\mathcal D_h\big|}{\mathcal D_h}
\le\frac{C_2h^3}{hf(p)/2}\le\frac{2C_2\sigma^2}{\varepsilon_\psi^2}\,h^2 .
\]
For $h>c\,\varepsilon_\psi$ we use $0\le s\le1$, which is
Corollary~\ref{cor:s-le-1}, proved below without using this part: then
$|s-1+\Theta^2p(1-p)h|\le1+\Theta^2h/4$, while $1\le h^2/(c\,\varepsilon_\psi)^2$
and $h\le h^2/(c\,\varepsilon_\psi)$.  In both cases
$|s-1+\Theta^2p(1-p)h|\le C(\varepsilon_\psi)\,h^2$ on
$\{|\psi|\ge\varepsilon_\psi\}$, with $C(\varepsilon_\psi)$ of order
$\varepsilon_\psi^{-2}$ as $\varepsilon_\psi\to0$, which is \eqref{eq:s-near-T}.

\emph{(iv)}  Let $x=\log\frac P{1-P}$.  In the fixed regime, It\^o's formula
gives $dx=\Theta^2(P-\frac12)\,du+\Theta\,d\Wh$ under $\Prob$ and
$dx=\Theta^2(p^*-\frac12)\,du+\Theta\,dW^{\mathbb Q}$ under $\mathbb Q$.  So under $\mathbb Q$,
$x$ is a Brownian motion with constant drift.

Under $\mathbb Q$:
\begin{itemize}
\item if $p^*<\frac12$, then $x_u\to-\infty$ and $P_u\to0$ almost surely, so
$\psi(P_u)^2\to(\mu_2-r)^2$;
\item if $p^*>\frac12$, then $\psi(P_u)^2\to(\mu_1-r)^2$;
\item if $p^*=\frac12$, then $|x_u|\to\infty$ in probability, and both limits
equal $(\mu_1-\mu_2)^2/4$.
\end{itemize}
Since $p^*<\frac12$ exactly when $(\mu_2-r)^2<(\mu_1-r)^2$, in each case
$\E^{\mathbb Q}\psi(P_u)^2\to\min\{(\mu_1-r)^2,(\mu_2-r)^2\}$.

Under $\Prob$, $P_u=\Prob[\mu=\mu_1\mid\F^S_u]$ is a bounded martingale; in
the fixed regime $\mu$ is $\F^S_\infty$-measurable, because
$\log S(u)/u\to\mu-\sigma^2/2$, so $P_u\to\one_{\{\mu=\mu_1\}}$ almost surely, so $\E\psi(P_u)^2\to p(\mu_1-r)^2+(1-p)(\mu_2-r)^2$.

Both functions of $u$ are bounded, so their averages over $[t,T]$ converge
to the same limits as $T\to\infty$.  The ratio of the limits is
\eqref{eq:s-long}, which is at most $1$ because a minimum is at most an
average.  \hfill$\square$

\subsection{Proof of Theorem~\ref{thm:KL} and Corollary~\ref{cor:s-le-1}}

We prove part~(i) of the theorem, then a bound used for strictness, then
part~(ii), and finally the corollary.  In this subsection
$\mathsf P\otimes\mathsf Q$ denotes the product of two laws, not the
concatenation of profiles of Section~\ref{sec:wealth}.

\paragraph{Proof of Theorem~\ref{thm:KL}(i).}  Write $\mathsf g$ for the
density of $\mathsf G$.  For the mixture, let $\mathsf A$ be supported in the
closed ball of radius $\mathsf a$.  The density of $\mathsf G*\mathsf A$ at $y$ is
$\int\mathsf g(y-z)\,\mathsf A(dz)=\mathsf g(y)\,e^{\Upsilon(y)}$, with
\[
\Upsilon(y):=\log\int e^{\langle y,z\rangle-|z|^2/2}\,\mathsf A(dz),
\]
so $\mathsf G*\mathsf A=e^{\Upsilon}\mathsf G$.  Since $\mathsf A$ has compact support,
$\Upsilon$ is smooth, $\nabla\Upsilon(y)$ is the mean and $\nabla^2\Upsilon(y)\succeq0$
the covariance of the law proportional to
$e^{\langle y,z\rangle-|z|^2/2}\mathsf A(dz)$, which is supported in the same
ball.  So $\Upsilon$ is convex and $|\nabla\Upsilon|\le\mathsf a$, and $\nabla^2\Upsilon\equiv0$
if and only if these tilted laws, equivalently $\mathsf A$, are point masses.

Hence the statement for mixtures follows from the general one, which we now
prove.  Let $\mathsf a:=\sup|\nabla\Upsilon|$.  It suffices to treat $n\ge3$.  If $n\le2$, let $m:=3-n$, let
$\mathsf G_m$ be the standard normal law on $\R^m$, and replace $\mathsf G$ and
$\mathsf P$ by $\mathsf G\otimes\mathsf G_m$ and $\mathsf P\otimes\mathsf G_m$.  The new
log-likelihood ratio $(y,y')\mapsto\Upsilon(y)$ is smooth and convex, has
gradient bounded by $\mathsf a$, and is affine if and only if $\Upsilon$ is,
and both relative entropies are unchanged by the chain rule for relative
entropy.  So let $n\ge3$, and write $\mathsf p=\mathsf g\,e^{\Upsilon}$ for the density of $\mathsf P$.  Since
$\Upsilon$ is $\mathsf a$-Lipschitz, $|\Upsilon(y)|\le|\Upsilon(0)|+\mathsf a|y|$.  Hence
$\mathrm{KL}(\mathsf P\|\mathsf G)=\E_{\mathsf P}\Upsilon$ and
$\mathrm{KL}(\mathsf G\|\mathsf P)=-\E_{\mathsf G}\Upsilon$ are finite, and
\[
\mathcal D_{\mathrm{KL}}:=\mathrm{KL}(\mathsf P\|\mathsf G)-\mathrm{KL}(\mathsf G\|\mathsf P)
=\E_{\mathsf P}\Upsilon+\E_{\mathsf G}\Upsilon .
\]

Write $\mathsf p=e^{-V}$ and $\mathsf g=e^{-V_0}$.  Then $\nabla^2V=I-\nabla^2\Upsilon\preceq I$
and $\nabla^2V_0=I$.  We use Caffarelli's contraction
theorem~\cite{Caffarelli2000} in the form of~\cite[Theorem~1]{ChewiPooladian2023}:
if $\mu=e^{-V}$ and $\nu=e^{-W}$ are probability densities on $\R^n$ with
$V,W$ smooth, $\nabla^2V\preceq\beta_{\mathrm C} I$ and $\nabla^2W\succeq\alpha_{\mathrm C} I$ for constants
$\alpha_{\mathrm C},\beta_{\mathrm C}>0$, then the optimal transport map from $\mu$ to $\nu$ is
$\sqrt{\beta_{\mathrm C}/\alpha_{\mathrm C}}$-Lipschitz.  The source need not be log-concave; here the
source is $\mathsf P$ with $\beta_{\mathrm C}=1$, which is not log-concave in general, and
the target is $\mathsf G$ with $\alpha_{\mathrm C}=1$ (see also~\cite{Valdimarsson2007}, and
\cite{KimMilman2012} for a generalisation).  So the optimal transport map
$\mathcal S=\nabla\varphi$ that pushes $\mathsf P$ to $\mathsf G$ is $1$-Lipschitz.  For the
regularity of $\varphi$ we use~\cite[Theorem~1.1, case (2-a)]{CorderoErausquinFigalli2019},
which extends Caffarelli's regularity theory~\cite{Caffarelli1992} to
unbounded domains.  Case~(2-a) is stated for $n\ge3$ (case~(1) of that
theorem covers $n=2$, and $n=1$ is not covered); we reduced to $n\ge3$ above
so as to use a single case.  It says: if the source and target densities
are defined on $X=\R^n$ and on an open convex $Y$, and are bounded away from
$0$ and $\infty$ on bounded sets, then the Brenier map is a homeomorphism of
$\R^n$ onto $Y$ (part~(i)); if moreover they are of class
$C^{k,\beta}_{\mathrm{loc}}$, it is a $C^{k+1,\beta}_{\mathrm{loc}}$ diffeomorphism
(part~(ii)).  Here $X=Y=\R^n$, and
both densities are smooth, positive and bounded away from $0$ and $\infty$ on
bounded sets, so $\nabla\varphi$ is a smooth diffeomorphism of $\R^n$; hence
$\varphi\in C^\infty(\R^n)$, $\nabla^2\varphi$ is invertible, $\varphi$ is strictly convex, and $\varphi$ solves $\det\nabla^2\varphi=\mathsf p/(\mathsf g\circ\nabla\varphi)$
pointwise; in particular $\det\nabla^2\varphi>0$, and with
$0\preceq\nabla^2\varphi\preceq I$ this gives $0\prec\nabla^2\varphi\preceq I$.  The map
$\mathcal S=\nabla\varphi$ is injective because $\varphi$ is strictly convex, and onto:
its range is $\mathrm{dom}\,\partial\varphi^*$, and since $(\nabla\varphi)_\#\mathsf P=\mathsf G$, the
convex set $\mathrm{dom}\,\varphi^*$ has Lebesgue-null complement, so its interior
is $\R^n$ and $\mathrm{dom}\,\partial\varphi^*=\R^n$.  So the inverse map
$\mathcal T:=\mathcal S^{-1}=\nabla\varphi^*$ is smooth by the inverse function theorem,
pushes $\mathsf G$ to $\mathsf P$, and has
$D\mathcal T(x)=[\nabla^2\varphi(\mathcal T(x))]^{-1}\succeq I$.  Let
$\mathsf h_1(x),\dots,\mathsf h_n(x)\ge1$ be its eigenvalues.  The Monge--Amp\`ere equation
$\mathsf g(x)=\mathsf p(\mathcal T(x))\det D\mathcal T(x)$ reads
\begin{equation}\label{eq:MA}
\Upsilon(\mathcal T(x))=\tfrac12|\mathcal T(x)|^2-\tfrac12|x|^2-\log\det D\mathcal T(x).
\end{equation}
By convexity,
$\Upsilon(x)\ge\Upsilon(\mathcal T(x))+\langle\nabla\Upsilon(\mathcal T(x)),x-\mathcal T(x)\rangle$.  Let
$X\sim\mathsf G$, so that $\mathcal T(X)\sim\mathsf P$ and $\mathcal S(\mathcal T(X))=X$.  Then
\[
\mathcal D_{\mathrm{KL}}=\E\big[\Upsilon(\mathcal T(X))+\Upsilon(X)\big]
\ge\E\big[2\Upsilon(\mathcal T(X))+\langle\nabla\Upsilon(\mathcal T(X)),X-\mathcal T(X)\rangle\big].
\]
Since $\nabla\Upsilon(y)=y+\nabla\log\mathsf p(y)$,
\[
\E\langle\nabla\Upsilon(\mathcal T(X)),X-\mathcal T(X)\rangle
=\E\langle\mathcal T(X),X\rangle-\E|\mathcal T(X)|^2
+\E_{\mathsf P}\big\langle\nabla\log\mathsf p(Y),\mathcal S(Y)-Y\big\rangle .
\]
Two integrations by parts give
\begin{equation}\label{eq:ibp-two}
\E\langle\mathcal T(X),X\rangle=\E\,\mathrm{tr}\,D\mathcal T(X),\qquad
\E_{\mathsf P}\big\langle\nabla\log\mathsf p,\mathcal S-\mathrm{id}\big\rangle
=-\E_{\mathsf P}\big[\mathrm{tr}\,D\mathcal S-n\big]
=n-\E\,\mathrm{tr}\,D\mathcal T(X)^{-1},
\end{equation}
the last because $D\mathcal S(\mathcal T(x))=D\mathcal T(x)^{-1}$.  By \eqref{eq:MA} and
$\E|X|^2=n$, $2\E\Upsilon(\mathcal T(X))=\E|\mathcal T(X)|^2-n-2\E\log\det D\mathcal T(X)$.
Adding up,
\[
\mathcal D_{\mathrm{KL}}\ge\E\big[\mathrm{tr}\,D\mathcal T(X)-\mathrm{tr}\,D\mathcal T(X)^{-1}
-2\log\det D\mathcal T(X)\big]
=\E\sum_{k=1}^n\mathsf w\big(\mathsf h_k(X)\big),
\]
where $\mathsf w(h):=h-h^{-1}-2\log h$.
Since $\mathsf w(1)=0$ and $\mathsf w'(h)=(1-h^{-1})^2$, $\mathsf w>0$ on $(1,\infty)$, and
$\mathcal D_{\mathrm{KL}}\ge0$.  If $\mathcal D_{\mathrm{KL}}=0$, then $D\mathcal T=I$ almost everywhere, so $\mathcal T$
is a translation by some $b$, $\mathsf P=N(b,I)$, and
$\Upsilon(y)=\langle b,y\rangle-|b|^2/2$ is affine.  Conversely, an affine $\Upsilon$
with $\int e^{\Upsilon}d\mathsf G=1$ has this form, and then both relative
entropies equal $|b|^2/2$.

It remains to justify the integrals.  $\E|\mathcal T(X)|^2=\E_{\mathsf P}|Y|^2<\infty$,
$\Upsilon$ grows at most linearly, $\log\det D\mathcal T(X)$ is integrable by
\eqref{eq:MA}, and $0<\mathrm{tr}\,D\mathcal T^{-1}\le n$.  For the first identity
in \eqref{eq:ibp-two}, apply the divergence theorem to $\mathsf g\,\nabla\varphi^*$ on the
ball $B_\rho$:
$\int_{B_\rho}\Delta\varphi^*\mathsf g=\int_{B_\rho}\langle x,\nabla\varphi^*\rangle \mathsf g
+\int_{\partial B_\rho}\langle\nabla\varphi^*,x/\rho\rangle \mathsf g\,d\sigma$.  Since
$\int_0^\infty\!\int_{\partial B_\rho}|\nabla\varphi^*|\mathsf g\,d\sigma\,d\rho=\E|\mathcal T(X)|<\infty$,
the boundary term vanishes along a sequence $\rho_j\to\infty$; on the left
$\Delta\varphi^*\ge0$ and monotone convergence applies, on the right dominated
convergence.  The second identity is the same argument for the field
$\mathsf p\,(\mathcal S-\mathrm{id})$, using $|\mathcal S(y)-y|\le|\mathcal S(0)|+2|y|$,
$|\nabla\log\mathsf p(y)|\le|y|+\mathsf a$, $0\preceq D\mathcal S\preceq I$ and the Gaussian
tails of $\mathsf P$.  \hfill$\square$

\begin{rem}[A one-dimensional proof]\label{rem:one-dim}
For $n=1$, which is all the fixed regime needs, the proof needs neither
the regularity theory nor Caffarelli's theorem.  Let $F_{\mathsf G}$ and
$F_{\mathsf P}$ be the distribution functions of $\mathsf G$ and $\mathsf P$.  They are
smooth with positive derivatives $\mathsf g$ and $\mathsf p$, so the monotone
rearrangement $\mathcal T:=F_{\mathsf P}^{-1}\circ F_{\mathsf G}$ is a smooth increasing
bijection of $\R$ that pushes $\mathsf G$ to $\mathsf P$, with
$\mathcal T'(x)=\mathsf g(x)/\mathsf p(\mathcal T(x))$; this is \eqref{eq:MA} for $n=1$.  To
show $\mathcal T'\ge1$, let
\[
\iota_{\mathsf P}(u):=\mathsf p\big(F_{\mathsf P}^{-1}(u)\big),\qquad
\iota_{\mathsf G}(u):=\mathsf g\big(F_{\mathsf G}^{-1}(u)\big),\qquad u\in(0,1),
\]
so that $\mathcal T'(x)=\iota_{\mathsf G}(u)/\iota_{\mathsf P}(u)$ with $u=F_{\mathsf G}(x)$.  With
$\mathsf p=e^{-V}$ and $y=F_{\mathsf P}^{-1}(u)$, the chain rule gives
$\iota_{\mathsf P}'(u)=-V'(y)$ and $\iota_{\mathsf P}''(u)=-V''(y)/\iota_{\mathsf P}(u)$, and
$V''=1-\Upsilon''\le1$; for $\mathsf G$ the same computation gives
$\iota_{\mathsf G}''=-1/\iota_{\mathsf G}$.  Both functions tend to $0$ as $u\to0$ and
$u\to1$, because $\mathsf p(y)\le e^{|\Upsilon(0)|+\mathsf a|y|}\mathsf g(y)$.  If
$\iota_{\mathsf P}-\iota_{\mathsf G}$ were positive somewhere, it would therefore attain a
positive maximum at some $u_0\in(0,1)$, where
$\iota_{\mathsf P}''(u_0)\le\iota_{\mathsf G}''(u_0)$.  But
$\iota_{\mathsf P}(u_0)>\iota_{\mathsf G}(u_0)>0$, so
\[
\iota_{\mathsf P}''(u_0)\ge-\frac1{\iota_{\mathsf P}(u_0)}>-\frac1{\iota_{\mathsf G}(u_0)}
=\iota_{\mathsf G}''(u_0),
\]
a contradiction.  Hence $\iota_{\mathsf P}\le\iota_{\mathsf G}$ and $\mathcal T'\ge1$, which
is Caffarelli's theorem for $n=1$.

The rest of the proof is unchanged, with $\mathsf h_1=\mathcal T'$, and the two
integrations by parts in \eqref{eq:ibp-two} become elementary.  For the
first, since $\mathcal T'\ge0$, Tonelli's theorem applied on $\{x>0\}$ and on
$\{x<0\}$ gives $\E\,\mathcal T'(X)=\E[X(\mathcal T(X)-\mathcal T(0))]=\E[X\mathcal T(X)]$,
which is finite because $\E\,\mathcal T(X)^2=\E_{\mathsf P}Y^2$.  For the second,
$\mathcal S=\mathcal T^{-1}$ has $0<\mathcal S'\le1$, so $|\mathcal S(y)-y|\le|\mathcal S(0)|+2|y|$;
with $|\mathsf p'(y)|=\mathsf p(y)|V'(y)|\le\mathsf p(y)(|y|+\mathsf a)$ every integral is
finite and the boundary terms $\mathsf p(y)(\mathcal S(y)-y)$ vanish at $\pm\infty$.  So
$\mathrm{KL}(\mathsf P\|\mathsf G)-\mathrm{KL}(\mathsf G\|\mathsf P)\ge\E\,\mathsf w(\mathcal T'(X))\ge0$, and
equality forces $\mathcal T'\equiv1$, that is, $\mathsf P=N(b,1)$ for some $b$.
\end{rem}

This proves Theorem~\ref{thm:KL}(i).  For the second strictness condition of
part~(ii) we need a bound that does not depend on $n$.

\begin{lemma}\label{lem:gauss-mix-strict}
Let $\mathsf A$ be a law on $\R^n$ supported in the closed ball of radius
$\mathsf a<1$, let $\mathsf P:=\mathsf G*\mathsf A$, and let $\mathsf u\in\R^n$ be a unit vector.
With $\mathsf L:=(1-\mathsf a^2)^{-1/2}$, $\mathsf w$ as in the proof of
Theorem~\ref{thm:KL}(i) and $Z\sim\mathsf A$,
\[
\mathrm{KL}(\mathsf P\|\mathsf G)-\mathrm{KL}(\mathsf G\|\mathsf P)\;\ge\;
\mathsf w\Big(1+\frac{\Var\langle\mathsf u,Z\rangle}{\mathsf L+1}\Big).
\]
\end{lemma}

The bound is not sharp, and it degenerates as $\mathsf a\to1$, because $\mathsf L$ does;
we use it only for strictness.

\emph{Proof.}  As in the proof of Theorem~\ref{thm:KL}(i) we may take
$n\ge3$: for $n\le2$, $\mathsf P\otimes\mathsf G_{3-n}=\mathsf G_3*(\mathsf A\otimes\delta_0)$, the
law $\mathsf A\otimes\delta_0$ is supported in the same ball, the relative
entropies are unchanged, and $\Var\langle(\mathsf u,0),(Z,0)\rangle=\Var\langle\mathsf u,Z\rangle$.
Here $-\log\mathsf p(y)=\frac12|y|^2-\Upsilon(y)+\mathrm{const}$, and
$\nabla^2\Upsilon(y)$ is the covariance of a law supported in the ball of radius
$\mathsf a$, so $\nabla^2\Upsilon\preceq\mathsf a^2I$ and $-\nabla^2\log\mathsf p\succeq(1-\mathsf a^2)I$.
By~\cite[Theorem~1]{ChewiPooladian2023}, with source $\mathsf G$ and target $\mathsf P$,
the optimal transport map from $\mathsf G$ to $\mathsf P$, which is the map $\mathcal T$
of the proof of Theorem~\ref{thm:KL}(i) by uniqueness of the Brenier map,
is $\mathsf L$-Lipschitz.  So the eigenvalues of $D\mathcal T$ satisfy
$1\le\mathsf h_k\le \mathsf L$.  Let $f(x):=\langle\mathsf u,\mathcal T(x)\rangle$, a Lipschitz function
with $\nabla f=D\mathcal T\,\mathsf u$.  Since $\mathsf P$ is the law of $X'+Z$ with $X'\sim\mathsf G$
independent of $Z$, the Gaussian Poincar\'e inequality gives
\[
1+v:=1+\Var\langle\mathsf u,Z\rangle=\Var_{\mathsf G}f\le\E|D\mathcal T(X)\mathsf u|^2\le\E\,\mathsf h_{\max}(X)^2 ,
\]
where $\mathsf h_{\max}$ is the largest eigenvalue.  With
$\mathsf d:=\mathsf h_{\max}-1\in[0,\mathsf L-1]$, $\mathsf h_{\max}^2-1=\mathsf d(2+\mathsf d)\le(\mathsf L+1)\mathsf d$, so
$\E\,\mathsf d\ge v/(\mathsf L+1)$.  By the proof of Theorem~\ref{thm:KL}(i) and $\mathsf w\ge0$
on $[1,\infty)$, the difference of the relative entropies is at least
$\E\,\mathsf w(\mathsf h_{\max})$.  On $[1,\infty)$, $\mathsf w$ is increasing and convex,
since $\mathsf w''(h)=2(h-1)/h^3$, so Jensen's inequality gives
$\E\,\mathsf w(\mathsf h_{\max})\ge\mathsf w(1+\E\,\mathsf d)\ge\mathsf w(1+v/(\mathsf L+1))$.  \hfill$\square$

\paragraph{Proof of Theorem~\ref{thm:KL}(ii).}  \emph{Step 1: finiteness.}
Regard $\vartheta$ as a random element of $L^2[0,\tau]$, with law $\nu$; then
$\|\vartheta\|_{L^2}\le K\sqrt\tau$.  For a fixed $f\in L^2[0,\tau]$, the law of
$\int_0^\cdot f(w)\,dw+B$ has density $\exp\big(\int_0^\tau f\,dy-\frac12\|f\|_{L^2}^2\big)$
with respect to $\mathsf W$ (Cameron--Martin), so both relative entropies
between the two laws equal $\frac12\|f\|_{L^2}^2$.  Since $\vartheta$ is
independent of $B$, the law of $(\vartheta,Y)$ has first marginal $\nu$ and,
given $\vartheta=f$, conditional law the law of $\int_0^\cdot f\,dw+B$, while
$\nu\otimes\mathsf W$ has first marginal $\nu$ and conditional law $\mathsf W$.  The
chain rule for relative entropy therefore gives
$\mathrm{KL}\big(\mathrm{law}(\vartheta,Y)\,\|\,\nu\otimes\mathsf W\big)
=\frac12\E\|\vartheta\|_{L^2}^2\le\frac12K^2\tau$, and the same bound with the two
laws exchanged.  Relative entropy does not increase under the projection
$(f,y)\mapsto y$, so $\mathrm{KL}(\mathsf P_\vartheta\|\mathsf W)$ and
$\mathrm{KL}(\mathsf W\|\mathsf P_\vartheta)$ are at most $\frac12K^2\tau$.  In particular
$\mathsf P_\vartheta$ and $\mathsf W$ are equivalent.

\emph{Step 2: finite-dimensional projections.}  Let $\mathsf e_0:=\tau^{-1/2}$
and $\mathsf e_k(v):=(2/\tau)^{1/2}\cos(k\pi v/\tau)$ for $k\ge1$, an orthonormal
basis of $L^2[0,\tau]$.  For a continuous path $\omega$ with $\omega(0)=0$ let
$I_k(\omega):=\mathsf e_k(\tau)\omega(\tau)-\int_0^\tau\omega(v)\,\mathsf e_k'(v)\,dv$.  This is
defined path by path, and for a continuous semimartingale it equals the
stochastic integral $\int_0^\tau\mathsf e_k\,d\omega$ almost surely, by integration by
parts.  Let $\Pi_n:=(I_0,\dots,I_{n-1})$ and $\mathcal G_n:=\sigma(\Pi_n)$.  Under
$\mathsf W$, $\Pi_n$ has the standard normal law $\mathsf G_n$ on $\R^n$, by the
isometry of Wiener integrals.  Write $A_v:=\int_0^v\vartheta_w\,dw$, so that
$Y=A+B$.  Since $A$ is absolutely continuous, $I_k(A)=\langle\mathsf e_k,\vartheta\rangle_{L^2}$
by integration by parts, so
$I_k(Y)=I_k(B)+\langle\mathsf e_k,\vartheta\rangle_{L^2}$, where
$\Pi_n(B)\sim\mathsf G_n$ is independent of
$\zeta_n:=(\langle\mathsf e_k,\vartheta\rangle_{L^2})_{k<n}$.  So
$\mathsf P_\vartheta\circ\Pi_n^{-1}=\mathsf G_n*\mathsf A_n$, where $\mathsf A_n$ is the
law of $\zeta_n$, and $|\zeta_n|\le\|\vartheta\|_{L^2}\le K\sqrt\tau$ by Bessel's
inequality.  For each $v$, $Y_v=\sum_k\langle\one_{[0,v]},\mathsf e_k\rangle I_k(Y)$ in
$L^2(\mathsf W)$, so every $Y_v$ is measurable with respect to
$\mathcal G_\infty:=\bigvee_n\mathcal G_n$ up to $\mathsf W$-null sets, which are
$\mathsf P_\vartheta$-null sets too by Step~1.  Hence both relative entropies may
be computed on $\mathcal G_\infty$.

Let $L:=d\mathsf P_\vartheta/d\mathsf W$ and $L_n:=\E_{\mathsf W}[L\,|\,\mathcal G_n]$, the
density on $\mathcal G_n$.  With $\chi(x):=x\log x\ge-1/e$, conditional Jensen
gives $\E_{\mathsf W}\chi(L_n)\le\E_{\mathsf W}\chi(L_{n+1})\le\E_{\mathsf W}\chi(L)$, and
$L_n\to L$ almost surely by martingale convergence, so Fatou's lemma gives
$\E_{\mathsf W}\chi(L_n)\uparrow\E_{\mathsf W}\chi(L)$.  That is,
$\mathrm{KL}(\mathsf G_n*\mathsf A_n\|\mathsf G_n)\uparrow\mathrm{KL}(\mathsf P_\vartheta\|\mathsf W)$,
and in the same way, with the roles of the two measures exchanged,
$\mathrm{KL}(\mathsf G_n\|\mathsf G_n*\mathsf A_n)\uparrow\mathrm{KL}(\mathsf W\|\mathsf P_\vartheta)$.
Each $\mathsf A_n$ is supported in the closed ball of radius $K\sqrt\tau$, so
part~(i) gives
$\mathrm{KL}(\mathsf G_n\|\mathsf G_n*\mathsf A_n)\le\mathrm{KL}(\mathsf G_n*\mathsf A_n\|\mathsf G_n)$ for
every $n$, and the inequality passes to the limits.

\emph{Step 3: strictness.}  If $\vartheta_v=\vartheta_0$ for every $v$, then
$\langle\mathsf e_k,\vartheta\rangle_{L^2}=\vartheta_0\int_0^\tau\mathsf e_k(v)\,dv=0$ for
$k\ge1$, and $\mathsf A_n$ is the law of $(\vartheta_0\sqrt\tau,0,\dots,0)$.  Then
$\mathsf G_n*\mathsf A_n=(\mathsf G_1*\mathsf A_1)\otimes\mathsf G_{n-1}$, both relative entropies
on $\mathcal G_n$ equal their values for $n=1$, and so do their limits.  Since
$\vartheta_0$ is not almost surely constant, $\mathsf A_1$ is not a point mass, and
the inequality is strict by the equality case of part~(i).

Let now $K^2\tau<1$, and let $\int_0^\tau\vartheta_w\,dw$ not be almost surely
constant.  Each $\mathsf A_n$ is supported in the ball of radius $K\sqrt\tau<1$,
and its first coordinate is $\zeta_0=\tau^{-1/2}\int_0^\tau\vartheta_w\,dw$, whose
law does not depend on $n$ and whose variance $v$ is positive.  By
Lemma~\ref{lem:gauss-mix-strict} with $\mathsf u$ the first coordinate vector, the
difference of the relative entropies on $\mathcal G_n$ is at least
$\mathsf w(1+v/(\mathsf L+1))>0$ for every $n$, with $\mathsf L=(1-K^2\tau)^{-1/2}$, and so
is its limit, the difference of the relative entropies of the path laws.
When $K^2\tau\ge1$ this argument gives no bound uniform in $n$, and since the
difference of the two relative entropies need not be monotone in $n$, the
strict inequality of part~(i) for each $n$ does not by itself pass to the
limit.  \hfill$\square$

\paragraph{Proof of Corollary~\ref{cor:s-le-1}.}  By \eqref{eq:s-tp} and
\eqref{eq:s-KL}, the three statements are equivalent.  We show
$\mathrm{KL}(\mathbb Q_{t,p}\|\mathbb P_{t,p})\le\mathrm{KL}(\mathbb P_{t,p}\|\mathbb Q_{t,p})$.

Fix $(t,p)$ and let $\tau:=T-t$.  For
$v\in[0,\tau]$ let $Y_v:=\big[\log(S(t+v)/S(t))-(r-\sigma^2/2)v\big]/\sigma$.  The
map from the price path on $[t,T]$ to $Y$ is, given $S(t)$, a measurable
bijection of path spaces with a measurable inverse, so relative entropy is
the same for the laws of the two paths.  The relative entropies computed in
the proof of Proposition~\ref{prop:s}(i) are those of these path laws:
given $P_t=p$, the belief on $[t,T]$ is the strong solution of
$dP=\eta(P)\,du+\frac{\beta(P)}{\sigma}\big(\frac{dS}{S}-\hat\mu(P)\,du\big)$, an
equation driven by the observed price, so $P_u$, $\Wh(u)-\Wh(t)$ and the
density $d\mathbb Q/d\Prob$ on $[t,T]$ are measurable functionals of
$(S(u)/S(t))_{u\in[t,T]}$.  We keep the notation $\mathbb P_{t,p}$
and $\mathbb Q_{t,p}$ for the laws of $Y$.  Under $\mathbb Q$, by \eqref{eq:Q-def} and
Lemma~\ref{lem:filter}, $dS/S=r\,du+\sigma\,dW^{\mathbb Q}$, so $Y$ is a standard
Brownian motion.  Under $\Prob$, by \eqref{eq:stock},
\[
Y_v=A_v+B_v,\qquad A_v:=\int_0^v\vartheta_{t+w}\,dw,\quad
\vartheta_u:=\frac{\mu(u)-r}{\sigma},\quad B_v:=W(t+v)-W(t).
\]
Given $\mathcal F^S_t$ with $P_t=p$, the regime $(\mu(t+w))_{w\ge0}$ is a Markov
chain (constant in the fixed regime) started from the law $(p,1-p)$, and $B$
is a Brownian motion independent of it, because $\mu$ is independent of $W$
and $B$ is independent of $\mathcal F^{\mu,S}_t$.  So $\mathbb P_{t,p}$ is the law of
$A+B$ with $A$ and $B$ independent, and $|\vartheta|\le K_\vartheta:=\max_j|\mu_j-r|/\sigma$.

So $\mathbb Q_{t,p}$ is the Wiener measure on $C([0,\tau])$, and $\mathbb P_{t,p}$ is
the law of the output of the channel of Theorem~\ref{thm:KL}(ii) with signal
$\vartheta_{t+\cdot}$ and $K=K_\vartheta$.  Theorem~\ref{thm:KL}(ii) gives the
inequality.  In the fixed regime, given $P_t=p$, the signal
$\vartheta_{t+v}=(\mu-r)/\sigma$ does not change over time and equals
$\vartheta_1:=(\mu_1-r)/\sigma$ with probability $p$ and
$\vartheta_2:=(\mu_2-r)/\sigma\neq\vartheta_1$ with probability $1-p$; since
$p\in(0,1)$, it is not almost surely constant, and the inequality is strict.
In the switching regime, $K_\vartheta^2\tau<1$ is the condition
$\max_j(\mu_j-r)^2(T-t)/\sigma^2<1$.  With positive probability the chain
stays in regime~$1$ on $[t,T]$, and with positive probability in regime~$2$,
so $\int_0^\tau\vartheta_{t+w}\,dw$ takes the two values $\vartheta_1\tau\neq\vartheta_2\tau$
with positive probability and is not almost surely constant; under that
condition the inequality is therefore strict.  \hfill$\square$

\subsection{The value of a profile of rescaled trading}

\begin{proposition}[A value formula]\label{prop:value}
Let $(M,\bm\delta)\in\mathcal C$, $\bm k\in\R^N$, and let $\bmpi$ be the
profile
\begin{equation}\label{eq:profile-k}
\bmpi(t,p):=e(t)^{-1}\Aop^{-1}\big(k_1\phi(t,p),\dots,k_N\phi(t,p)\big)^\top,
\qquad\text{that is,}\qquad e\,\Aop\,\bmpi=(k_j\phi)_{j=1}^N .
\end{equation}
Let $\bmX$ be its wealth from $(0,\bmx,p_0)$ and
$\widetilde\bmX(T)=(I+M)\bmX(T)+\bm\delta$.  Then:
\begin{enumerate}[label=(\alph*)]
\item $\bmpi$ is bounded, continuous and Markov admissible;
\item $\tilde h_i^\top\bmX(T)=e^{rT}\tilde h_i^\top\bmx+k_iR$ for every $i$;
\item $\one^\top\bmX(T)=e^{rT}\one^\top\bmx+\frac{\sum_jk_j}{1-\barlamV}\,R$;
\item $\sum_i\E\big[F_i(\widetilde\bmX(T))\big]=(1-\barlamM)e^{rT}\one^\top\bmx
+\bar\rho\,m_R\sum_jk_j$;
\item $\Var\big[H_i(\widetilde\bmX(T))\big]=k_i^2v_R$ for every $i$;
\item consequently,
\begin{equation}\label{eq:value-k}
\begin{split}
\sum_{i=1}^N\Big\{\E\big[F_i(\widetilde\bmX(T))\big]-\frac{\gamma_i}{2}
\Var\big[H_i(\widetilde\bmX(T))\big]\Big\}
&=V(\bm k)\\
&:=(1-\barlamM)e^{rT}\one^\top\bmx+\sum_{i=1}^N\Big[\bar\rho\,m_R\,k_i
-\frac{\gamma_i}{2}\,v_R\,k_i^2\Big],
\end{split}
\end{equation}
whose right-hand side depends neither on $M$ nor on $\bm\delta$;
\item if $v_R>0$, then for every real $\rho$,
\begin{equation}\label{eq:value-rho}
\bar\rho\,m_R\,\frac{\rho}{\gamma_i}-\frac{\gamma_i}{2}\,v_R\Big(\frac{\rho}{\gamma_i}\Big)^2
=\frac{v_R}{2\gamma_i}\Big[\hat\rho^2-\big(\rho-\hat\rho\big)^2\Big].
\end{equation}
\end{enumerate}
\end{proposition}

\begin{proof}
(a) The inverse $\Aop^{-1}$ exists by Lemma~\ref{lem:nondegenerate}(c),
$e^{-1}\le1$, and $\phi$ is bounded and continuous by
Lemma~\ref{lem:cbar}(b).  The holdings
depend on $(t,P_t)$ only, so the wealth equation is linear with a unique
strong solution and the holdings are square-integrable.

(b) Integrating \eqref{eq:A-disc} from $(0,\bmx,p_0)$, with $e(T)=1$,
$\bmX(T)=e^{rT}\bmx+\int_0^Te\,\bmpi\,(\psi\,du+\sigma\,d\Wh)$.  The $i$-th row of
$\Aop$ is $\tilde h_i^\top$, so $\tilde h_i^\top e\bmpi=(\Aop e\bmpi)_i=k_i\phi$, and
\[
\tilde h_i^\top\bmX(T)=e^{rT}\tilde h_i^\top\bmx+k_i\int_0^T\phi\,(\psi\,du+\sigma\,
d\Wh)=e^{rT}\tilde h_i^\top\bmx+k_iR .
\]

(c) By \eqref{eq:profile-k} and Lemma~\ref{lem:nondegenerate}(c),
$\one^\top e\bmpi=\one^\top\Aop^{-1}(k_j\phi)_j=\frac{\sum_jk_j}{1-\barlamV}\,\phi$;
multiply the formula for $\bmX(T)$ in (b) by $\one^\top$.

(d) By Lemma~\ref{lem:B-alg}(a),
$\sum_iF_i(\widetilde\bmX(T))=(1-\barlamM)\one^\top\widetilde\bmX(T)$, and by
budget balance \eqref{eq:budget},
$\one^\top\widetilde\bmX(T)=\one^\top\bmX(T)+\one^\top M\bmX(T)+\one^\top\bm\delta
=\one^\top\bmX(T)$.  Taking expectations in (c) gives
\[
\sum_i\E\big[F_i(\widetilde\bmX(T))\big]
=(1-\barlamM)\Big(e^{rT}\one^\top\bmx+\frac{\sum_jk_j}{1-\barlamV}\,m_R\Big),
\]
and $\frac{1-\barlamM}{1-\barlamV}=\bar\rho$.

(e) $H_i(\widetilde\bmX(T))=h_i^\top(I+M)\bmX(T)+h_i^\top\bm\delta=
\tilde h_i^\top\bmX(T)+h_i^\top\bm\delta=k_iR+\big(e^{rT}\tilde h_i^\top\bmx+h_i^\top\bm\delta\big)$
by (b), a constant plus $k_iR$; its variance is $k_i^2v_R$.

(f) Combine (d) and (e).

(g) If $v_R>0$, then $\hat\rho\,v_R=s\bar\rho\,v_R=\bar\rho\,m_R$, so the left-hand
side of \eqref{eq:value-rho} is
$\hat\rho v_R\frac{\rho}{\gamma_i}-\frac{v_R\rho^2}{2\gamma_i}=\frac{v_R}{2\gamma_i}
(2\hat\rho\rho-\rho^2)=\frac{v_R}{2\gamma_i}\big[\hat\rho^2-(\rho-\hat\rho)^2\big]$.
\end{proof}

\begin{lemma}[The two profiles]\label{lem:two}
\begin{enumerate}[label=(\alph*)]
\item For $(M,\bm\delta)\in\mathcal C$, $\bmpi^M$ is the profile
\eqref{eq:profile-k} with $\bm k=\bm\kappa^M:=(\kappa_1^M,\dots,\kappa_N^M)$, and
$\gamma_i\kappa_i^M=\rho_i(M_{ii})$; hence $\Phi(M,\bm\delta)=V(\bm\kappa^M)$.
\item For $\bm k\in\R^N$, $\bmpi^{[\bm k]}$ is the profile \eqref{eq:profile-k}
for the null contract; hence $\Wel(0,\bmx,p_0;\bmpi^{[\bm k]})=V(\bm k)$.
\item $\Phi(0,0)=\Wel(0,\bmx,p_0;\bmpi^N)=V(\bm\kappa)$.
\end{enumerate}
\end{lemma}

\begin{proof}
(a) $\bmpi^M=e^{-1}(I+M)^{-1}H^{-1}(\kappa_j^M\phi)_j=e^{-1}\Aop^{-1}(\kappa_j^M\phi)_j$,
and $\gamma_i\kappa_i^M=(a_i+M_{ii})/(b_i+M_{ii})=\rho_i(M_{ii})$ by
\eqref{eq:kappaM}.  By \eqref{eq:Phi} and \eqref{eq:Ji-m}, $\Phi(M,\bm\delta)$ is
the left-hand side of \eqref{eq:value-k} for $\bmpi=\bmpi^M$.
(b) With $M=0$, $\Aop=H$ and \eqref{eq:profile-k} is \eqref{eq:rescaled}; with
$(M,\bm\delta)=(0,0)$, $\widetilde\bmX(T)=\bmX(T)$ and the left-hand side of
\eqref{eq:value-k} is $\sum_iJ_i(0,\bmx,p_0;\bmpi^{[\bm k]})$.
(c) At $M=0$, $\kappa_i^0=\kappa_i$, and $\bmpi^0=\bmpi^N=\bmpi^{[\bm\kappa]}$ since
$d_i^0=\kappa_i\phi$; under the null contract $J_i^{0,0}=J_i$.
\end{proof}

\subsection{Proof of Theorem~\ref{thm:sharing}}

\paragraph{Part (i).}  Under partial information this is
Lemma~\ref{lem:R-moments} at $(t,p)=(0,p_0)$.  Under full information,
$\phi\equiv(\mu-r)/\sigma^2$ and $\Wh=W$, so
$R=\frac{(\mu-r)^2T}{\sigma^2}+\frac{\mu-r}{\sigma}W(T)$.  Since $W(T)$ has
mean $0$ and variance $T$, $m_R=v_R=(\mu-r)^2T/\sigma^2$, $s=1$, and $v_R>0$
because $\mu\neq r$.

\paragraph{Part (ii).}  Let $v_R>0$.  By Lemma~\ref{lem:two}(a),
\eqref{eq:value-k} and \eqref{eq:value-rho} with $\rho=\rho_i(M_{ii})$,
\[
\Phi(M,\bm\delta)=(1-\barlamM)e^{rT}\one^\top\bmx+\sum_{i=1}^N\frac{v_R}{2\gamma_i}
\Big[\hat\rho^2-\big(\rho_i(M_{ii})-\hat\rho\big)^2\Big].
\]
The null contract has $M_{ii}=0$ for every $i$.  Subtracting its value, the
constant and the terms $\frac{v_R}{2\gamma_i}\hat\rho^2$ cancel, which gives
\eqref{eq:Phi-sharing}.  Its right-hand side involves the contract only
through $M_{11},\dots,M_{NN}$.

\paragraph{Part (iii).}  By Lemma~\ref{lem:two}(a),(b),
$\Phi(M,\bm\delta)=V(\bm\kappa^M)=\Wel(0,\bmx,p_0;\bmpi^{[\bm\kappa^M]})$, and the
supremum in \eqref{eq:sharing-bound} is $\sup_{\bm k}V(\bm k)$.  Each summand
$q(k_i):=\bar\rho m_Rk_i-\frac{\gamma_iv_R}{2}k_i^2$ depends on $k_i$ alone, and
\[
q(k_i)=-\frac{\gamma_iv_R}{2}\Big(k_i-\frac{\bar\rho m_R}{\gamma_iv_R}\Big)^2
+\frac{(\bar\rho m_R)^2}{2\gamma_iv_R}.
\]
So $q(k_i)\le\frac{(\bar\rho m_R)^2}{2\gamma_iv_R}=\frac{v_R\hat\rho^2}{2\gamma_i}$,
with equality if and only if $k_i=\frac{\bar\rho m_R}{\gamma_iv_R}=\frac{\hat\rho}{\gamma_i}$.
Hence $\sup_{\bm k}V(\bm k)=(1-\barlamM)e^{rT}\one^\top\bmx+\sum_i\frac{v_R}{2\gamma_i}
\hat\rho^2$, attained exactly when $k_i=\hat\rho/\gamma_i$ for every $i$.
Subtracting $\Phi(0,0)$ in the form of part~(ii) leaves
$\frac{v_R}{2}\sum_i(\rho_i(0)-\hat\rho)^2/\gamma_i$.  Since $\bm\kappa^M\in\R^N$,
$\Phi(M,\bm\delta)=V(\bm\kappa^M)\le\sup_{\bm k}V(\bm k)$.

\subsection{Proof of Theorem~\ref{thm:sharing}(iv)--(v)}

\paragraph{Part (iv).}  Write $z_i:=\hat\rho-\rho_i(0)$ and, for a contract,
$x_i:=\rho_i(M_{ii})-\rho_i(0)$.  Then $\rho_i(M_{ii})-\hat\rho=x_i-z_i$, and the
$i$-th bracket of \eqref{eq:Phi-sharing} is
\begin{equation}\label{eq:bracket}
z_i^2-(x_i-z_i)^2=x_i\,(2z_i-x_i).
\end{equation}

\emph{If.}  Let $\Delta_i\neq0$ and $z_i\neq0$, and
$\varsigma_i=\sgn\big(\Delta_i(\rho_i(0)-\hat\rho)\big)=-\sgn(\Delta_i)\sgn(z_i)$.
For $0<\epsilon\le\bar\theta$, the vector $\bm c$ with
$c_i=\frac N{N-1}\epsilon\varsigma_i$ and $c_j=0$ ($j\neq i$) has
$|c_i|\le\theta_{\mathrm c}$, so by Example~\ref{ex:bonus-levy} the contract
$(\Pi_\perp\mathrm{diag}(\bm c),0)$ is in $\mathcal C$, with
$M_{ii}=(1-\frac1N)c_i=\epsilon\varsigma_i$ and $M_{jj}=0$ for $j\neq i$.  For
$j\neq i$, $x_j=0$ and the $j$-th bracket vanishes.  By \eqref{eq:rho-prime},
\[
x_i=-\frac{\epsilon\varsigma_i\Delta_i}{Nb_i(b_i+\epsilon\varsigma_i)},
\]
with a positive denominator ($b_i>1-\frac1N>\bar\theta\ge\epsilon$).  So
$\sgn x_i=-\varsigma_i\sgn\Delta_i=\sgn z_i$, and
\[
0<|x_i|\le\frac{\epsilon|\Delta_i|}{Nb_i(b_i-\epsilon)}<|z_i|
\quad\text{whenever}\quad
\epsilon<\frac{Nb_i^2|z_i|}{|\Delta_i|+Nb_i|z_i|},
\]
because $\epsilon|\Delta_i|<Nb_i(b_i-\epsilon)|z_i|$ is equivalent to
$\epsilon(|\Delta_i|+Nb_i|z_i|)<Nb_i^2|z_i|$.  Since $x_i$ and $z_i$ have the same
sign and $|x_i|<|z_i|$, \eqref{eq:bracket} gives
$x_i(2z_i-x_i)=|x_i|(2|z_i|-|x_i|)>0$, so
\[
\Phi(M,0)-\Phi(0,0)=\frac{v_R}{2\gamma_i}\,|x_i|\,\big(2|z_i|-|x_i|\big)>0
\qquad\text{for every }\epsilon\in(0,\epsilon_i^*),
\]
with $\epsilon_i^*$ as in the statement, since $|z_i|=|\rho_i(0)-\hat\rho|$.

\emph{Only if.}  Suppose every $i$ with $\Delta_i\neq0$ has $\rho_i(0)=\hat\rho$,
and take any contract.  If $\Delta_i=0$, $\rho_i\equiv1$ by
Lemma~\ref{lem:B-alg}(c), so $\rho_i(M_{ii})=\rho_i(0)$ and the $i$-th bracket
of \eqref{eq:Phi-sharing} is $0$.  If $\Delta_i\neq0$, the bracket is
$-(\rho_i(M_{ii})-\hat\rho)^2\le0$.  Hence $\Phi(M,\bm\delta)\le\Phi(0,0)$.

\paragraph{Part (v).}  By Theorem~\ref{thm:sharing}(i), $s=1$, so $\hat\rho=\bar\rho=1+\mathcal D/N$,
and $\rho_i(0)=1+E_i/N$ (Lemma~\ref{lem:B-alg}(b)); subtracting gives
\eqref{eq:rho-full}.  So, by part~(iv), some contract helps if and only if
some $i$ has $\Delta_i\neq0$ and $E_i\neq\mathcal D$.

Let $\bmDel\neq0$, let $\mathcal M:=\{i:\Delta_i\neq0\}\neq\emptyset$, and suppose no
contract helps.  Then $E_i=\mathcal D$ for every $i\in \mathcal M$.  Since $E_i\neq0$
for $i\in \mathcal M$, $\mathcal D\neq0$, and $\Delta_i=E_ib_i=\mathcal D\,b_i$ for
$i\in \mathcal M$.  Summing over $\mathcal M$ and using $\Delta_j=0$ for $j\notin \mathcal M$,
\[
\mathcal D\sum_{i\in \mathcal M}b_i=\sum_{i\in \mathcal M}\Delta_i=\sum_{j=1}^N\Delta_j=\mathcal D\,(1-\barlamV),
\]
so $\sum_{i\in \mathcal M}b_i=1-\barlamV\le1$.  Every $b_i>1-\frac1N\ge\frac12$, so $\mathcal M$
cannot have two elements: $\mathcal M=\{i\}$ for one $i$, and $b_i=1-\barlamV$, i.e.
$1-\lamV_i/N=1-\frac1N\sum_j\lamV_j$, i.e. $\sum_{j\neq i}\lamV_j=0$.  Hence
$\lamV_j=0$ for $j\neq i$, and, since $\Delta_j=0$ for $j\notin \mathcal M$, also
$\lamM_j=0$.  Conversely, if $\lamM_j=\lamV_j=0$ for all $j\neq i$ (so that
$\Delta_i\neq0$), then $1-\barlamV=1-\lamV_i/N=b_i$ and $\sum_j\Delta_j=\Delta_i$,
so $\mathcal D=\Delta_i/b_i=E_i$; the only mismatched manager has
$E_i=\mathcal D$, and no contract helps.  \hfill$\square$

\subsection{Proof of Corollary~\ref{cor:pareto}}

\begin{proof}
Since $\one^\top\bm\delta=0$, $f_i^\top\bm\delta=\delta_i-\lamM_i\bar\delta=\delta_i$,
and the constant $h_i^\top\bm\delta$ does not change a variance; the profile
$\bmpi^M$ does not depend on $\bm\delta$.  Hence, for every budget-balanced
$\bm\delta$, $J_i^{M,\bm\delta}(0,\bmx,p_0;\bmpi^M)=\bar J_i^{M}+\delta_i$, and
summing, $\Phi(M,\bm\delta)=\Phi(M,0)=\sum_i\bar J_i^M$.  So
$\sum_i\delta_i'=\Phi(0,0)-\Phi(M,0)+G=0$, $(M,\bm\delta')\in\mathcal C$, and
$J_i^{M,\bm\delta'}=\bar J_i^{M}+\delta_i'=J_i^{N}+G/N$.  By
Proposition~\ref{prop:eq-sharing}, $\bmpi^M$ is an equilibrium under
$(M,\bm\delta')$.
\end{proof}

\subsection{Proof of Theorem~\ref{thm:best-sharing}}

Throughout, $v_R>0$.  For each $i$ let
$q_i(\nu):=|\rho_i(\nu)-\hat\rho|$ on $(-b_i,\infty)$; note that
$[-\bar\theta,\bar\theta]\subset(-b_i,\infty)$ because $\bar\theta<1-\frac1N<b_i$.

\begin{lemma}[The one-dimensional problem]\label{lem:oned}
If $\Delta_i=0$, $q_i$ is constant.  If $\Delta_i\neq0$, $q_i$ has a unique
minimiser on $[-\bar\theta,\bar\theta]$, namely $\nu_i^{\mathrm{opt}}$ of
\eqref{eq:m-opt}.
\end{lemma}

\begin{proof}
If $\Delta_i=0$, $\rho_i\equiv1$ and $q_i\equiv|1-\hat\rho|$.  Let $\Delta_i\neq0$.

\emph{Case $(\hat\rho-1)\Delta_i>0$.}  By Lemma~\ref{lem:B-alg}(d),
$\rho_i(\nu_i^*)=\hat\rho$ and $\rho_i$ is strictly monotone.  Then $q_i$ is
strictly decreasing on $(-b_i,\nu_i^*]$ and strictly increasing on
$[\nu_i^*,\infty)$: if, say, $\rho_i$ is decreasing, then for
$\nu<\nu'\le\nu_i^*$, $\rho_i(\nu)>\rho_i(\nu')\ge\hat\rho$, so
$q_i(\nu)=\rho_i(\nu)-\hat\rho>\rho_i(\nu')-\hat\rho=q_i(\nu')$; and for
$\nu_i^*\le\nu<\nu'$, $\hat\rho\ge\rho_i(\nu)>\rho_i(\nu')$, so $q_i(\nu)<q_i(\nu')$.
The increasing case is the same with the inequalities between the values of
$\rho_i$ reversed.  On $[-\bar\theta,\bar\theta]$ the unique minimiser is
therefore $\nu_i^*$ if $|\nu_i^*|\le\bar\theta$, $\bar\theta$ if
$\nu_i^*>\bar\theta$ (where $q_i$ is decreasing on the whole interval), and
$-\bar\theta$ if $\nu_i^*<-\bar\theta$; that is,
$\min\{\bar\theta,\max\{-\bar\theta,\nu_i^*\}\}=\nu_i^{\mathrm{opt}}$.

\emph{Case $(\hat\rho-1)\Delta_i\le0$.}  If $\Delta_i>0$, then $\hat\rho\le1$, and
by Lemma~\ref{lem:B-alg}(d) $\rho_i>1\ge\hat\rho$ with $\rho_i$ strictly
decreasing, so $q_i=\rho_i-\hat\rho$ is strictly decreasing.  If $\Delta_i<0$,
then $\hat\rho\ge1$, $\rho_i<1\le\hat\rho$ with $\rho_i$ strictly increasing, so
$q_i=\hat\rho-\rho_i$ is strictly decreasing.  Either way the unique minimiser
is $\bar\theta=\nu_i^{\mathrm{opt}}$.
\end{proof}

\begin{lemma}[Feasible own shares]\label{lem:box}
$\{(M_{11},\dots,M_{NN}):(M,\bm\delta)\in\mathcal C\}=[-\bar\theta,\bar\theta]^N$,
and every point of the box is the diagonal of a bonus-and-levy contract.
\end{lemma}

\begin{proof}
The inclusion ``$\subseteq$'' is part of \eqref{eq:budget}.  Conversely,
given $\bm d\in[-\bar\theta,\bar\theta]^N$, let $\bm c:=\frac N{N-1}\bm d$, so
$|c_j|\le\theta_{\mathrm c}$, and $M:=\Pi_\perp\mathrm{diag}(\bm c)$.  Then
$M_{kj}=(\one_{\{k=j\}}-\frac1N)c_j$, so $M_{jj}=(1-\frac1N)c_j=d_j$ and
$\sum_kM_{kj}=0$.  By Lemma~\ref{lem:nondegenerate}(d), $I+M$ is
invertible.  So $(M,0)\in\mathcal C$.
\end{proof}

By \eqref{eq:Phi-sharing}, for every $(M,\bm\delta)\in\mathcal C$,
\begin{equation}\label{eq:Phi-q}
\Phi(M,\bm\delta)=\Phi(0,0)+\frac{v_R}{2}\sum_i\frac{(\rho_i(0)-\hat\rho)^2}{\gamma_i}
-\frac{v_R}{2}\,\mathcal Q(M),\qquad
\mathcal Q(M):=\sum_{i=1}^N\frac{q_i(M_{ii})^2}{\gamma_i},
\end{equation}
so maximising $\Phi$ over $\mathcal C$ is minimising $\mathcal Q$.

\paragraph{Parts (i) and (ii).}  $\mathcal Q$ depends on $M$ only through its
diagonal, which by Lemma~\ref{lem:box} ranges over exactly
$[-\bar\theta,\bar\theta]^N$.  The sum is separable and each $\gamma_i>0$, so
$\min\mathcal Q=\sum_i\frac1{\gamma_i}\min_{[-\bar\theta,\bar\theta]}q_i^2$, and,
as $q_i\ge0$, $q_i^2$ and $q_i$ have the same minimisers.  By
Lemma~\ref{lem:oned}, for $\Delta_i\neq0$ the unique minimiser is
$\nu_i^{\mathrm{opt}}$, and for $\Delta_i=0$ every point is a minimiser.  Since
$|c_i^{\mathrm{opt}}|=\frac N{N-1}|\nu_i^{\mathrm{opt}}|\le\theta_{\mathrm c}$, the
bonus-and-levy contract with $\bm c^{\mathrm{opt}}$ is in $\mathcal C$, with
diagonal $(1-\frac1N)\bm c^{\mathrm{opt}}=\bm\nu^{\mathrm{opt}}$, and minimises
$\mathcal Q$: this is (i).  A contract minimises $\mathcal Q$ if and only if
every term $\frac1{\gamma_i}q_i(M_{ii})^2$, which is at least its minimum, equals
it; that is, if and only if $M_{ii}=\nu_i^{\mathrm{opt}}$ for every $i$ with
$\Delta_i\neq0$.  The off-diagonal entries and $\bm\delta$ do not enter
$\mathcal Q$.  This is (ii).

\subsection{Proof of Theorem~\ref{thm:best-sharing}(iii)--(v)}

\paragraph{Part (iii).}  By \eqref{eq:Phi-q}, a contract attains
\eqref{eq:sharing-bound} if and only if $\mathcal Q(M)=0$, i.e. if and only if
$\rho_i(M_{ii})=\hat\rho$ for every $i$.  For the diagonal $\bm\nu^{\mathrm{opt}}$:
if $\Delta_i=0$, $\rho_i\equiv1=\rho_i(0)$ and the condition is
$\rho_i(0)=\hat\rho$; if $\Delta_i\neq0$, by Lemma~\ref{lem:B-alg}(d)
$\rho_i(\nu)=\hat\rho$ has a solution only if $(\hat\rho-1)\Delta_i>0$, and then
only $\nu_i^*$, so the condition is $(\hat\rho-1)\Delta_i>0$ and
$\nu_i^{\mathrm{opt}}=\nu_i^*$, i.e. $|\nu_i^*|\le\bar\theta$.  For $\Delta_i\neq0$
the first alternative of the statement implies the second ($\rho_i(0)=\hat\rho$
puts $\hat\rho$ in the range of $\rho_i$, so $(\hat\rho-1)\Delta_i>0$ and
$\nu_i^*=0$), so the two descriptions agree.

\paragraph{Part (iv).}  By Theorem~\ref{thm:sharing}(i), $s=1$, so
$\hat\rho=\bar\rho=1+\mathcal D/N$ (Lemma~\ref{lem:B-alg}(b)).  Since
$\hat\rho-1=\frac{\sum_j\Delta_j}{N(1-\barlamV)}$ and $N(1-\barlamV)>0$,
$(\hat\rho-1)\Delta_i>0$ if and only if $\Delta_i\sum_j\Delta_j>0$.  Writing
$a_i=b_i\rho_i(0)$,
\[
\nu_i^*=b_i\,\frac{\rho_i(0)-\hat\rho}{\hat\rho-1}=b_i\,\frac{(E_i-\mathcal D)/N}{\mathcal D/N}
=b_i\Big(\frac{E_i}{\mathcal D}-1\Big).
\]
With $\phi\equiv(\mu-r)/\sigma^2$, \eqref{eq:rescaled} gives
$e\,\bmpi^{[\bm k]}=\frac{\mu-r}{\sigma^2}H^{-1}\bm k$, a constant; conversely,
every constant $\bm v$ equals $e\,\bmpi^{[\bm k]}$ for
$\bm k=\frac{\sigma^2}{\mu-r}H\bm v$.  Inserting $v_R=(\mu-r)^2T/\sigma^2$ and
\eqref{eq:rho-full} in \eqref{eq:sharing-bound} gives \eqref{eq:gap-closed}.

\emph{Non-attainment.}  Let $\bmDel\neq0$ and suppose a contract attains the
bound, so $\rho_i(M_{ii})=\hat\rho$ for every $i$.  If some $\Delta_j=0$, then
$\rho_j\equiv1$ forces $\hat\rho=1$, which is outside the range of $\rho_i$
for any $i$ with $\Delta_i\neq0$ (Lemma~\ref{lem:B-alg}(d)); such an $i$ exists,
a contradiction.  So every $\Delta_i\neq0$, $\hat\rho$ is in the range of every
$\rho_i$, $\hat\rho\neq1$ (so $\mathcal D\neq0$), and $M_{ii}=\nu_i^*$ for every
$i$.  By \eqref{eq:mstar-b} and $\hat\rho-1=\mathcal D/N$,
$\nu_i^*+b_i=\Delta_i/\mathcal D=\Delta_i(1-\barlamV)/\sum_j\Delta_j$; summing,
$\sum_i(\nu_i^*+b_i)=1-\barlamV$, and $\sum_ib_i=N-\barlamV$, so
$\sum_iM_{ii}=\sum_i\nu_i^*=-(N-1)$.  But
$|\sum_iM_{ii}|\le N\bar\theta=(N-1)\theta_{\mathrm c}<N-1$.  The bound is
therefore out of reach for every cap $\theta_{\mathrm c}<1$.  For a
bonus-and-levy contract, $\sum_iM_{ii}=-(N-1)$ would require
$\sum_ic_i=-N$, that is, full pooling, at which $I+M$ is singular.

\emph{Same-sign mismatches.}  Let all $\Delta_j$ have the same sign, $\bmDel\neq0$
and $\Delta_i\neq0$.  Then $\Delta_i\sum_j\Delta_j>0$, so $\nu_i^*$ is defined, and
\[
\frac{E_i}{\mathcal D}=\frac{\Delta_i}{\sum_j\Delta_j}\cdot\frac{1-\barlamV}{b_i}.
\]
The first factor lies in $(0,1]$, because $|\sum_j\Delta_j|=\sum_j|\Delta_j|\ge
|\Delta_i|>0$; the second lies in $(0,1]$, because
$b_i-(1-\barlamV)=\frac1N\sum_{j\neq i}\lamV_j\ge0$.  So $E_i/\mathcal D\in(0,1]$ and
$\nu_i^*\in(-b_i,0]$.  Equality $E_i/\mathcal D=1$ needs both factors equal to
$1$: $\Delta_j=0$ and $\lamV_j=0$ for $j\neq i$, the case excluded in
Theorem~\ref{thm:sharing}(v).  Otherwise $\nu_i^*<0$, and
$\nu_i^{\mathrm{opt}}=\max\{-\bar\theta,\nu_i^*\}<0$.

\paragraph{Part (v).}  With identical weights and $\Delta:=\lamV-\lamM\neq0$:
$\barlamV=\lamV$, $b_i=1-\lamV/N$, $E_i=\Delta/b_i$, $\sum_j\Delta_j=N\Delta$ and
$\mathcal D=N\Delta/(1-\lamV)$.  So $\Delta_i\sum_j\Delta_j=N\Delta^2>0$ and, by
part~(iv),
\[
\nu_i^*=b_i\Big(\frac{1-\lamV}{N\,b_i}-1\Big)=\frac{1-\lamV}{N}-1+\frac{\lamV}{N}
=-\Big(1-\frac1N\Big).
\]
Since $\theta_{\mathrm c}<1$, $\bar\theta<1-\frac1N$, so $\nu_i^*<-\bar\theta$,
$\nu_i^{\mathrm{opt}}=-\bar\theta$ and $c_i^{\mathrm{opt}}=-\theta_{\mathrm c}$ for every $i$.
The bonus-and-levy contract is $M=-\theta_{\mathrm c}\Pi_\perp$, and
$\widetilde X_i(T)=X_i(T)-\theta_{\mathrm c}(X_i(T)-\bar X(T))$ because
$(\Pi_\perp\bmX)_i=X_i-\bar X$.  \hfill$\square$

\subsection{Proof of Proposition~\ref{prop:wedges}}

\emph{Part (i).}  By Lemma~\ref{lem:B-alg}(b),
$\rho_i(0)=1+E_i/N$ and $\bar\rho=1+\mathcal D/N$.  Hence
$\rho_i(0)-s\bar\rho=(\rho_i(0)-\bar\rho)+(1-s)\bar\rho=(E_i-\mathcal D)/N+(1-s)\bar\rho$.
Under full information $s=1$ (Theorem~\ref{thm:sharing}(i)).

\emph{Part (ii).}  Let $\Delta_i\neq0$.

\emph{Case $(\hat\rho-1)\Delta_i>0$.}  By \eqref{eq:m-star},
$\nu_i^*=b_i\,(\rho_i(0)-\hat\rho)/(\hat\rho-1)$, because $a_i=b_i\rho_i(0)$.
Its sign is that of $(\rho_i(0)-\hat\rho)(\hat\rho-1)$, which is that of
$\Delta_i(\rho_i(0)-\hat\rho)$, since $\hat\rho-1$ has the sign of $\Delta_i$.
Clipping to $[-\bar\theta,\bar\theta]$ preserves the sign and zero.

\emph{Case $(\hat\rho-1)\Delta_i\le0$.}  Here $\nu_i^{\mathrm{opt}}=\bar\theta>0$.
If $\Delta_i>0$, then $\hat\rho\le1<\rho_i(0)$ by Lemma~\ref{lem:B-alg}(d).  If
$\Delta_i<0$, then $\rho_i(0)<1\le\hat\rho$.  In both cases
$\Delta_i(\rho_i(0)-\hat\rho)>0$, and $\rho_i(0)\neq\hat\rho$.

\emph{Reversal.}  The two cases above use $\hat\rho$ only as a number, so
they apply with $\bar\rho$ in its place: $\nu_i^{\mathrm{opt}}(\bar\rho)$ has the
sign of $\Delta_i(\rho_i(0)-\bar\rho)$, and $\nu_i^{\mathrm{opt}}$ that of
$\Delta_i(\rho_i(0)-s\bar\rho)$.  They are strictly
opposite if and only if $\rho_i(0)-\bar\rho$ and $\rho_i(0)-s\bar\rho$ are
non-zero and of opposite signs.  Since $\bar\rho>0$ and $s<1$, we have
$s\bar\rho<\bar\rho$, so this means $s\bar\rho<\rho_i(0)<\bar\rho$, which is
\eqref{eq:flip}.  Then $\rho_i(0)-\bar\rho<0$, so $\nu_i^{\mathrm{opt}}(\bar\rho)$ has
the sign of $-\Delta_i$, and $\nu_i^{\mathrm{opt}}$ the sign of $\Delta_i$.

\emph{Same-sign mismatches.}  Let all $\Delta_j$ have the same sign, and let
$\Delta_i\neq0$.  As in the proof of Theorem~\ref{thm:best-sharing}(iv),
$E_i/\mathcal D\in(0,1]$ (that computation uses only the weights).  Hence
$\rho_i(0)-\bar\rho=\mathcal D(E_i/\mathcal D-1)/N$ has the sign opposite to
$\mathcal D$, or is zero.
\begin{itemize}
\item If all $\Delta_j\le0$, then $\mathcal D<0$ and $\rho_i(0)\ge\bar\rho>s\bar\rho$
for $s<1$.  Since $\Delta_i<0$, $\Delta_i(\rho_i(0)-s\bar\rho)<0$ and
$\nu_i^{\mathrm{opt}}<0$.
\item If all $\Delta_j\ge0$, then $\mathcal D>0$ and $\rho_i(0)\le\bar\rho$.  For
$\Delta_i>0$, the sign of $\nu_i^{\mathrm{opt}}$ is that of
$\rho_i(0)-s\bar\rho$, which is negative if $s>\rho_i(0)/\bar\rho$ and positive
if $s<\rho_i(0)/\bar\rho$.
\end{itemize}
The same computation shows that $\rho_i(0)\le\bar\rho$ for every $i$ with
$\Delta_i\neq0$ when all $\Delta_j\ge0$.  For $i$ with $\Delta_i=0$,
$\rho_i(0)=1\le\bar\rho$, because $\barlamV\ge\barlamM$.

\emph{Part (iii).}  First, own shares move $\rho_i$ towards the target and not past it.
Let $\varkappa\in\R$, let $i$ have $\Delta_i\neq0$, and let
$\nu:=\nu_i^{\mathrm{opt}}(\varkappa)$.  Lemma~\ref{lem:oned} uses $\hat\rho$ only
as a number, so $\nu$ minimises $|\rho_i(\cdot)-\varkappa|$ over
$[-\bar\theta,\bar\theta]$, which contains $0$; hence
$|\rho_i(\nu)-\varkappa|\le|\rho_i(0)-\varkappa|$.  If $\rho_i(\nu)$ and $\rho_i(0)$
lay strictly on opposite sides of $\varkappa$, then, $\rho_i$ being continuous,
some $\nu'$ strictly between $0$ and $\nu$, hence in $[-\bar\theta,\bar\theta]$,
would have $\rho_i(\nu')=\varkappa\neq\rho_i(\nu)$, contradicting the minimality
of $\nu$.  So $\rho_i(\nu)$ lies in the closed interval between $\rho_i(0)$ and
$\varkappa$.  If moreover $\rho_i(0)\neq\varkappa$, then by
part~(ii), whose proof uses $\hat\rho$ only as a
number, $\nu$ has the sign of $\Delta_i(\rho_i(0)-\varkappa)\neq0$, and since
$\rho_i$ is strictly monotone (Lemma~\ref{lem:B-alg}(d)), $\rho_i(\nu)\neq\rho_i(0)$.
If $\Delta_i=0$, then $\rho_i\equiv1$ (Lemma~\ref{lem:B-alg}(c)), and
$x_i=0$ for every contract.

Next, by \eqref{eq:Phi-sharing} and \eqref{eq:bracket}, for every contract,
$\Phi(M,\bm\delta)-\Phi(0,0)=\frac{v_R}2\sum_ix_i(2z_i-x_i)/\gamma_i$ with
$x_i=\rho_i(M_{ii})-\rho_i(0)$ and $z_i=\hat\rho-\rho_i(0)=s\bar\rho-\rho_i(0)$.
For the full-information contract, the first step with $\varkappa=\bar\rho$
shows that
$\rho_i(M_{ii})$ lies between $\rho_i(0)$ and $\bar\rho$.  Since $\bar\rho>0$
and $s\le1$ (Theorem~\ref{thm:sharing}(i) and
Corollary~\ref{cor:s-le-1}), $s\bar\rho\le\bar\rho$.  Let $x_i\neq0$; then
$\rho_i(0)\neq\bar\rho$.
\begin{itemize}
\item If $\rho_i(0)>\bar\rho$, then $\bar\rho-\rho_i(0)\le x_i<0$ and
$z_i\le\bar\rho-\rho_i(0)\le x_i$, so $x_i$ and $z_i$ are negative with
$|x_i|\le|z_i|$, and $x_i(2z_i-x_i)=|x_i|(2|z_i|-|x_i|)>0$.
\item If $s\bar\rho<\rho_i(0)<\bar\rho$, then $x_i>0>z_i$, so
$x_i(2z_i-x_i)<0$.
\item If $\rho_i(0)\le s\bar\rho$, then $\rho_i(0)<\bar\rho$, so $x_i>0$ and
$z_i\ge0$, and $x_i(2z_i-x_i)<0$ if and only if $x_i>2z_i$, that is,
$\rho_i(M_{ii})-s\bar\rho>s\bar\rho-\rho_i(0)$.
\end{itemize}

Finally, let $\bmDel\neq0$ and let every $i$ with $\Delta_i\neq0$ satisfy
\eqref{eq:flip}.  Then $s<1$, and every such $i$ has
$s\bar\rho<\rho_i(0)<\bar\rho$, so $\rho_i(0)\notin\{s\bar\rho,\bar\rho\}$.  For the
full-information contract, the first step with $\varkappa=\bar\rho$ gives
$x_i\neq0$ for every $i$ with $\Delta_i\neq0$, and $x_i=0$ for the others.  By
the case analysis above every non-zero term is negative, and there is at
least one because $\bmDel\neq0$; so $\Phi(M,\bm\delta)<\Phi(0,0)$.  For the best
contract, some $i$ has $\Delta_i\neq0$ and $\rho_i(0)\neq\hat\rho$, so by
Theorem~\ref{thm:sharing}(iv) some contract has $\Phi>\Phi(0,0)$, and by
Theorem~\ref{thm:best-sharing}(ii) the best contract maximises $\Phi$; so its
value exceeds $\Phi(0,0)$.  \hfill$\square$

\subsection{Proof of Proposition~\ref{prop:reach}}

\paragraph{Proposition~\ref{prop:reach}(i).}  By \eqref{eq:rho-prime},
$\rho_i(\nu)-\rho_i(0)=-\nu\Delta_i/(Nb_i(b_i+\nu))$.  For $|\nu|\le\bar\theta$,
$b_i+\nu\ge b_i-\bar\theta>0$, because $b_i>1-\frac1N>\bar\theta$.  This gives
the first inequality in \eqref{eq:reach}.  For the second, $|\Delta_i|<1$,
$b_i>1-\frac1N$, $b_i-\bar\theta>(1-\frac1N)(1-\theta_{\mathrm c})$ and
$\bar\theta=(1-\frac1N)\theta_{\mathrm c}$, so
$\bar\xi_i<\theta_{\mathrm c}/(N(1-\frac1N)(1-\theta_{\mathrm c}))\le2\theta_{\mathrm c}/(N(1-\theta_{\mathrm c}))$.

For the recovery bound, write $x_i:=\rho_i(M_{ii})-\rho_i(0)$ and
$z_i:=\hat\rho-\rho_i(0)$, as in the proof of Theorem~\ref{thm:sharing}(iv).
By \eqref{eq:Phi-sharing} and \eqref{eq:bracket},
$\Phi(M,\bm\delta)-\Phi(0,0)=\frac{v_R}{2}\sum_ix_i(2z_i-x_i)/\gamma_i$.  We
bound each term.
Since $-x_i^2\le0$, each term satisfies $x_i(2z_i-x_i)\le2|x_i||z_i|$.  By
the Cauchy--Schwarz inequality and \eqref{eq:reach},
\[
\Phi(M,\bm\delta)-\Phi(0,0)\le\frac{v_R}{2}\sum_i\frac{2|x_i||z_i|}{\gamma_i}
\le\frac{v_R}{2}\cdot2\Big(\sum_i\frac{x_i^2}{\gamma_i}\Big)^{1/2}\Big(\sum_i\frac{z_i^2}{\gamma_i}\Big)^{1/2}
\le\frac{v_R}{2}\cdot2\Big(\sum_i\frac{\bar\xi_i^2}{\gamma_i}\Big)^{1/2}\mathcal V^{1/2},
\]
which is \eqref{eq:recovery-bound}.  If $|z_i|\ge\underline g$ for every $i$, then
$\mathcal V\ge\underline g^2\sum_i1/\gamma_i$, while
$\sum_i\bar\xi_i^2/\gamma_i\le(2\theta_{\mathrm c}/(N(1-\theta_{\mathrm c})))^2\sum_i1/\gamma_i$;
dividing gives the last claim of~(i).

\paragraph{Proposition~\ref{prop:reach}(ii).}  With $\lamM_j=\lamV_j=0$ for
$j\neq i$, we have $\barlamM=\lamM_i/N$ and $\barlamV=\lamV_i/N$.  So
$\bar\rho=a_i/b_i=\rho_i(0)$ and $\rho_i(0)-\hat\rho=(1-s)\rho_i(0)$, which
is non-zero if and only if $s\neq1$, since $\rho_i(0)>0$.  Manager $i$ is
the only one with $\Delta_i\neq0$.  By Theorem~\ref{thm:sharing}(iv), some
contract helps if and only if $s\neq1$.  By
Theorem~\ref{thm:best-sharing}(ii), the maximisers are exactly the contracts
with $M_{ii}=\nu_i^{\mathrm{opt}}$.  We show that $\nu_i^{\mathrm{opt}}$ has the sign of
$\Delta_i(\rho_i(0)-\hat\rho)$, which here is that of
$\Delta_i(1-s)\rho_i(0)$, hence of $\Delta_i(1-s)$.  If
$(\hat\rho-1)\Delta_i>0$, then $\nu_i^*=b_i\,(\rho_i(0)-\hat\rho)/(\hat\rho-1)$ by
\eqref{eq:m-star}, because $a_i=b_i\rho_i(0)$; its sign is that of
$\Delta_i(\rho_i(0)-\hat\rho)$, because $\hat\rho-1$ has the sign of $\Delta_i$, and
clipping to $[-\bar\theta,\bar\theta]$ preserves it.  If
$(\hat\rho-1)\Delta_i\le0$, then $\nu_i^{\mathrm{opt}}=\bar\theta>0$, and
$\Delta_i(\rho_i(0)-\hat\rho)>0$: for $\Delta_i>0$, $\hat\rho\le1<\rho_i(0)$, and
for $\Delta_i<0$, $\rho_i(0)<1\le\hat\rho$, by Lemma~\ref{lem:B-alg}(d).
\hfill$\square$

\subsection{Proof of Proposition~\ref{prop:full-ineff}}

Write $\bar\psi:=\max(|\mu_1-r|,|\mu_2-r|)$ (or $|\mu-r|$ under full
information), $\alpha:=1-\barlamM$, $\Gamma:=\mathrm{diag}(\gamma_i)$ and
$A:=H^\top\Gamma H$, which is positive definite because $H$ is invertible.
Let $W^{\mathbb Q}$ be the $\mathbb Q$-Brownian motion of \eqref{eq:P-Q},
$dW^{\mathbb Q}=d\Wh+\psi(P_u)/\sigma\,du$.

\emph{Step 1 (moments of $Z$).}  For $k\in\N$,
$Z^{\pm k}=\mathcal E_T\big(\mp k\int\psi/\sigma\,d\Wh\big)
\exp\big(\frac{k^2\mp k}{2}\int_0^T\psi^2/\sigma^2\,du\big)$, where
$\mathcal E$ is the stochastic exponential.  Since $|\psi|\le\bar\psi$, the
second factor is at most $e^{(k^2+k)\bar\psi^2T/(2\sigma^2)}$ and, by Novikov's
condition, the first has expectation $1$.  So $\E[Z^k]<\infty$ and
$\E[Z^{-k}]<\infty$ for every $k\in\N$; in particular $\Lambda=\E[Z^2]-1<\infty$.

\emph{Step 2 (every gain has zero cost).}  Let $\bmpi$ be admissible,
$\varphi_j(u):=e^{r(T-u)}\pi_j(u)$ and
$G_j(t):=\int_0^t\varphi_j(\psi\,du+\sigma\,d\Wh)=\sigma\int_0^t\varphi_j\,dW^{\mathbb Q}$,
so that $X_j(T)=e^{rT}x_j+G_j(T)$ by \eqref{eq:wealth}.  By the
Burkholder--Davis--Gundy and Cauchy--Schwarz inequalities and
$\E\int_0^T\pi_j^2<\infty$, $\E[\sup_{t\le T}G_j(t)^2]<\infty$.  Hence
$\E^{\mathbb Q}[\sup_t|G_j(t)|]\le\E[Z^2]^{1/2}\E[\sup_tG_j(t)^2]^{1/2}<\infty$,
so the $\mathbb Q$-local martingale $G_j$ is a $\mathbb Q$-martingale and
\begin{equation}\label{eq:zero-cost}
\E[ZG_j(T)]=\E^{\mathbb Q}[G_j(T)]=0,\qquad j=1,\dots,N .
\end{equation}

\emph{Step 3 (upper bound).}  Write $\bm G:=\bm G(T)$ and
$\bm Y:=\bm G-\E[\bm G]$.  Since $\sum_if_i=\alpha \one$, and the variance of
$h_i^\top\bmX(T)$ is that of $h_i^\top\bm G$,
\[
\Wel(0,\bmx,p_0;\bmpi)=\alpha \,e^{rT}\one^\top\bmx+\alpha \,\one^\top\E[\bm G]
-\tfrac12\E\big[\bm Y^\top A\bm Y\big].
\]
By \eqref{eq:zero-cost} and $\E[Z]=1$,
$\E[\bm G]=\E[(1-Z)\bm G]=-\E[(Z-1)\bm Y]$.  Let
$\bm y^*:=-\alpha \,A^{-1}\one\,(Z-1)$.  Expanding the square,
\[
\alpha \,\one^\top\E[\bm G]-\tfrac12\E\big[\bm Y^\top A\bm Y\big]
=\tfrac12\alpha ^2\,\one^\top A^{-1}\one\,\Lambda
-\tfrac12\E\big[(\bm Y-\bm y^*)^\top A(\bm Y-\bm y^*)\big]
\le\tfrac12\alpha ^2\,\one^\top A^{-1}\one\,\Lambda .
\]
Since $A$ is positive definite, equality holds if and only if
$\bm Y=\bm y^*$ almost surely.  Since $H^\top\one=(1-\barlamV)\one$, $H^{-\top}\one=\one/(1-\barlamV)$ and
$\one^\top A^{-1}\one=\sum_i\gamma_i^{-1}/(1-\barlamV)^2$, so that
\begin{equation}\label{eq:Wopt-value}
\Wel(0,\bmx,p_0;\bmpi)\le \alpha \,e^{rT}\one^\top\bmx+\frac{\bar\rho^{\,2}\Lambda}{2}\sum_{i=1}^N\frac1{\gamma_i}
\end{equation}
for every admissible $\bmpi$.

\emph{Step 4 (attainment).}  Under $\mathbb Q$ the stock is a geometric
Brownian motion driven by $W^{\mathbb Q}$, so $\Filt^S$ is the filtration
generated by $W^{\mathbb Q}$.  By Step~1, $\E^{\mathbb Q}[Z^2]=\E[Z^3]<\infty$,
and the martingale representation theorem gives a progressively measurable
$\chi$ with $\E^{\mathbb Q}\int_0^T(\chi)^2<\infty$ and
$\E^{\mathbb Q}[Z\,|\,\F^S_t]=1+\Lambda+\int_0^t\chi\,dW^{\mathbb Q}$.  Let
$\bm w:=\alpha \,A^{-1}\one$ and $\pi_j(u):=-e^{-r(T-u)}w_j\chi(u)/\sigma$.
This profile is $\Filt^S$-progressively measurable, and it is admissible:
by H\"older's inequality,
\[
\E\int_0^T(\chi)^2=\E^{\mathbb Q}\big[Z^{-1}\int_0^T(\chi)^2\big]
\le\E^{\mathbb Q}[Z^{-2}]^{1/2}\,\E^{\mathbb Q}\Big[\Big(\int_0^T\chi^2\Big)^2\Big]^{1/2},
\]
and by
the Burkholder--Davis--Gundy and Doob inequalities,
$\E^{\mathbb Q}\big[\big(\int_0^T\chi^2\big)^2\big]\le C\,\E^{\mathbb Q}[(Z-1-\Lambda)^4]$;
both factors are finite by Step~1 (note $\E^{\mathbb Q}Z^4=\E Z^5$).  Its gains are $\bm G=-\bm w\,(Z-1-\Lambda)=\bm w(1+\Lambda-Z)$, so
$\bm Y=\bm y^*$ and \eqref{eq:Wopt-value} holds with equality.  Moreover
$H\bm w=\alpha \,\Gamma^{-1}H^{-\top}\one=\bar\rho\,\Gamma^{-1}\one$, which is
\eqref{eq:opt-position}.
Conversely, let $\bmpi$ be any admissible profile that attains
$\Wel^{\mathrm{opt}}$.  By Step~3, $\bm Y=\bm y^*=\bm w(1-Z)$ almost surely, and
then $\E[\bm G]=-\E[(Z-1)\bm Y]=\bm w\,\E[(Z-1)^2]=\bm w\Lambda$, so
$\bm G=\bm w(1+\Lambda-Z)$: \eqref{eq:opt-position} holds at every optimum.
Since $G_j(T)=\sigma\int_0^T\varphi_j\,dW^{\mathbb Q}$, and the integrand of a
square-integrable $\mathbb Q$-martingale is unique, the optimal holdings are
unique $du\otimes d\Prob$-almost everywhere.

\emph{Step 5 (the gap).}  By Proposition~\ref{prop:value} with $M=0$,
$\bm\delta=0$ and $\bm k=\bm\kappa$, and \eqref{eq:value-rho} with
$\rho=\rho_i(0)=\gamma_i\kappa_i$,
$\Wel(0,\bmx,p_0;\bmpi^N)=\alpha \,e^{rT}\one^\top\bmx+\sum_i\frac{v_R}{2\gamma_i}
\big[\hat\rho^2-(\rho_i(0)-\hat\rho)^2\big]$.  Subtracting this from the
right-hand side of \eqref{eq:Wopt-value} and using
$v_R\hat\rho^2=\bar\rho^{\,2}s^2v_R$ gives \eqref{eq:full-ineff}.  The same
computation with $\bm k=\hat\rho/\bm\gamma$ shows that the rescaled profile
of Theorem~\ref{thm:sharing}(iii) has value
$\alpha \,e^{rT}\one^\top\bmx+\frac{\bar\rho^2s^2v_R}{2}\sum_i1/\gamma_i$.

\emph{Step 6 ($s^2v_R<\Lambda$).}  By Lemma~\ref{lem:R-moments},
$R=\bar c(0,p_0)+\int_0^T\frac{\psi}{\sigma}\,d\Wh$ with $\bar c(0,p_0)=m_R$.  Under
$\mathbb Q$, $\Wh=W^{\mathbb Q}-\int\frac\psi\sigma\,du$, so
$\E^{\mathbb Q}R=m_R-\E^{\mathbb Q}\int_0^T\frac{\psi^2}{\sigma^2}du=0$ by
\eqref{eq:phi}; hence $\E[ZR]=0$ and $\Cov(Z,R)=-m_R$.  By the
Cauchy--Schwarz inequality, $m_R^2\le\Lambda v_R$, that is,
$s^2v_R\le\Lambda$, with equality only if $R-m_R=c\,(Z-1)$ almost surely for a
constant $c$, and then $c=-m_R/\Lambda\neq0$: here $m_R>0$ by Step~4 of the proof of
Lemma~\ref{lem:R-moments}, which applies under $\mathbb Q\sim\Prob$, and hence
$\Lambda>0$ by $m_R^2\le\Lambda v_R$.
Taking $\E[\,\cdot\mid\F^S_t]$, with $Z_t:=\E[Z\mid\F^S_t]$ and
$dZ_t=-Z_t\frac{\psi}{\sigma}\,d\Wh$, this would give
$\int_0^t\frac\psi\sigma\,d\Wh=-c\int_0^tZ_u\frac\psi\sigma\,d\Wh$ for every $t$, so
$\int_0^T(1+cZ_u)^2\frac{\psi(P_u)^2}{\sigma^2}\,du=0$ almost surely.  Since
$\psi(P_u)\neq0$ for almost every $u$ (Step~4 of the proof of
Lemma~\ref{lem:R-moments}; under full information $\psi\equiv\mu-r\neq0$), this
gives $1+cZ_u=0$ for almost every $u$, almost surely.  Since $Z$ is continuous,
$1+cZ_u=0$ for every $u$, and at $u=0$, where $Z_0=1$, this gives $c=-1$; so
$Z_u=1$ for every $u$, hence
$\langle Z\rangle_T=\int_0^TZ_u^2\frac{\psi^2}{\sigma^2}\,du=0$, which contradicts
$\int_0^T\psi(P_u)^2du>0$.  So $s^2v_R<\Lambda$.  Under full
information $\E[Z^2]=e^{\vartheta^2T}$, and $s=1$, $v_R=\vartheta^2T$ by
Theorem~\ref{thm:sharing}(i).  \hfill$\square$

\section{Numerical methods}\label{app:numerics}

All numbers, tables and figures in Section~\ref{sec:quant}, and the
numerical example in Section~\ref{sec:s}, are produced by the code listed in
the code availability statement; this appendix documents the methods.

\paragraph{Scaled variables.}  By Proposition~\ref{prop:s}(ii) we work in
scaled time $\tau=\Theta^2t$ and in the log-odds $x=\log\frac p{1-p}$, with
$\tilde q_k=q_k/\Theta^2$ and $p(x)=1/(1+e^{-x})$.  Then
$\psi(p)^2/\sigma^2\,dt=(p(x)-p^*)^2\,d\tau$, and the belief has unit
volatility in $x$, with drift
\[
b_{\Prob}(x)=\tilde q_2(1+e^{-x})-\tilde q_1(1+e^{x})+p(x)-\tfrac12,\qquad
b_{\mathbb Q}(x)=\tilde q_2(1+e^{-x})-\tilde q_1(1+e^{x})+p^*-\tfrac12
\]
under $\Prob$ and under $\mathbb Q$.  A uniform grid in $x$ resolves beliefs
exponentially close to $0$ and $1$, which matter at long horizons.

\paragraph{Moments of $R$.}  With $h=\Theta^2(T-t)$ the remaining
scaled horizon, $m(h,x)=\E^{\mathbb Q}\int(p(X)-p^*)^2d\tau$ and
$v(h,x)=\E\int(p(X)-p^*)^2d\tau$ solve
\[
\partial_hf=b\,\partial_xf+\tfrac12\partial_{xx}f+(p(x)-p^*)^2,\qquad f(0,\cdot)=0,
\]
with $b=b_{\mathbb Q}$ and $b=b_{\Prob}$ respectively; $s=m/v$.  We solve on
a bounded interval of $x$ with homogeneous Neumann conditions (the solution
is flat in $x$ where the belief is almost certain), by Crank--Nicolson time
stepping started with implicit Euler steps (Rannacher smoothing).  The
switching drift grows like $e^{|x|}$, so we use central differences where
the cell P\'eclet number is at most one and first-order upwinding elsewhere.
The grid and the number of steps are set in the code.  We check the solver
against the exact formulas of the fixed regime below and against a Monte
Carlo simulation (Table~\ref{tab:mc}).  The Nash trading at
$(0,p_0)$ is $\phi=\psi/\sigma^2-(\Theta/\sigma)\,\partial_xm$, by
\eqref{eq:HS-pi} and $\partial_p=\partial_x/(p(1-p))$.

\paragraph{The variance of the state-price density.}  $\E[Z^2]=\E^{\mathbb
Q}[Z]$ solves the linear equation
\[
\partial_hu=\big(b_{\mathbb Q}+p^*-p(x)\big)\partial_xu+\tfrac12\partial_{xx}u+(p(x)-p^*)^2u,\qquad u(0,\cdot)=1,
\]
the Feynman--Kac representation of
$\E[Z^2]=\E^{\widetilde{\mathbb Q}}\big[\exp\int(p(X)-p^*)^2d\tau\big]$ under
the measure $\widetilde{\mathbb Q}$ under which the innovation has drift
$-2\psi/\sigma$; then $\Lambda=u(\Theta^2T,x_0)-1$.  We use the same grid and
scheme, rescaling $u$ by its maximum at each step.

\paragraph{Exact formulas in the fixed regime.}  In the fixed regime the
log-odds after scaled time $u$ is $x_0+u/2+B_u$ in the high regime,
$x_0-u/2+B_u$ in the low regime and $x_0+(p^*-\frac12)u+B_u$ under
$\mathbb Q$, with $B$ a standard Brownian motion.  Hence, with
$\mathsf z\sim N(0,1)$ and $\mathsf h:=\Theta^2T$,
\begin{align*}
m_R&=\int_0^{\mathsf h}\E\big[(p(x_0+(p^*-\tfrac12)u+\sqrt u\,\mathsf z)-p^*)^2\big]du,\\
v_R&=\int_0^{\mathsf h}\sum_\pm w_\pm\,\E\big[(p(x_0\pm\tfrac u2+\sqrt u\,\mathsf z)-p^*)^2\big]du,
\end{align*}
with $w_+=p_0$, $w_-=1-p_0$, and, since
$d\Prob/d\mathbb Q=p_0L_1+(1-p_0)L_2$ on $\F^S_T$ with
$L_1=e^{(1-p^*)\sqrt{\mathsf h}\,\mathsf z-(1-p^*)^2\mathsf h/2}$ and
$L_2=e^{-p^*\sqrt{\mathsf h}\,\mathsf z-p^{*2}\mathsf h/2}$, where now $\mathsf z\sim N(0,1)$
under $\mathbb Q$ is a separate variable,
\[
\Lambda=\E^{\mathbb Q}\Big[\frac1{p_0L_1+(1-p_0)L_2}\Big]-1 .
\]
We evaluate the expectations by Gauss--Hermite quadrature and the time
integrals by Gauss--Legendre quadrature.  In the fixed market of
Section~\ref{sec:quant} they give $m_R=0.24714$, $v_R=0.28493$ and
$\Lambda=0.23942$; the solver gives $0.2471$, $0.2849$ and $0.2394$.  Over
the fixed-regime sweep the solver agrees with the exact $s$ to
$6\times10^{-4}$.

\paragraph{Monte Carlo validation.}  We simulate on a grid of step
$\Delta t$ the regime exactly, the price increment exactly given the regime,
and the belief by exact prediction with the transition matrix of the chain
followed by Bayes' rule.  This is the exact filter of an observer who sees
prices at the grid times, and it converges to the filter of
Lemma~\ref{lem:filter} as $\Delta t\to0$.  We simulate under $\Prob$ for $v_R$ and under $\mathbb Q$
(where the excess drift is zero) for $m_R$ and for
$\E[Z^2]=\E^{\mathbb Q}[Z]$, with $Z$ accumulated along the path.
Table~\ref{tab:mc} compares the results with the solver.  All differences
are within about two standard errors, the order of the time-discretisation
bias of the simulated filter.

\begin{table}[h]
\centering
\caption{Monte Carlo checks of the solver (standard errors in
parentheses).  Fixed: $10^5$ paths, $\Delta t=10^{-3}$; business cycle:
$2\times10^4$ paths, $\Delta t=5\times10^{-4}$.}
\label{tab:mc}
\small
\begin{tabular}{l cc cc cc}
\hline
 & \multicolumn{2}{c}{$m_R$} & \multicolumn{2}{c}{$v_R$} & \multicolumn{2}{c}{$1+\Lambda$}\\
market & solver & Monte Carlo & solver & Monte Carlo & solver & Monte Carlo\\
\hline
fixed & 0.2471 & 0.2476 (0.0003) & 0.2849 & 0.2843 (0.0003) & 1.2394 & 1.2376 (0.0015)\\
business cycle & 0.2519 & 0.2522 (0.0004) & 0.2742 & 0.2746 (0.0003) & 1.2597 & 1.2564 (0.0038)\\
\hline
\end{tabular}
\end{table}

\section*{Acknowledgments}
The authors thank Dr. Joydeep Dutta for helpful discussions.  Funding:
Indian Institute of Technology Kanpur, Uttar Pradesh, India.

\section*{Declarations}
\begin{itemize}
\item[$\bullet$] Conflict of interest: The authors declare no conflict of interest.
\item[$\bullet$] Data availability: no data are used; the numerical
illustration uses calibrated parameters only.
\item[$\bullet$] Code availability: The code that produces every number,
table and figure of Section~\ref{sec:quant} and Appendix~\ref{app:numerics}, and the numerical example in Section~\ref{sec:s}
(Python, with a README that says which script produces each of them) is
publicly available at
\url{https://github.com/adiityaa1106/Inefficiency-Redistribution-MV}.
\end{itemize}

\section*{Declaration of Generative AI Use}
During the preparation of this manuscript, the authors used Claude (Opus 5.5,
Anthropic) in order to discuss the results, proof checks, write and check the numerical code, formatting the draft.  After
using this tool, the authors reviewed and edited the content as needed and
take full responsibility for the content of the publication.

\bibliographystyle{plain}
\bibliography{ref}

\end{document}